\documentclass[11pt]{llncs}
\usepackage{amssymb, amsmath, latexsym}
\usepackage{enumerate}
\usepackage{amsmath}
\usepackage{verbatim}
\usepackage{enumerate}
\usepackage{framed,xspace}
\usepackage{epsfig}
\usepackage{setspace}
\usepackage{bbm}
\usepackage{dsfont}
\usepackage{graphicx}
\usepackage{ifthen}
\usepackage{xcolor}
\usepackage{stix}
\usepackage[T1]{fontenc}
\usepackage{nicefrac}
\usepackage{physics}
\usepackage{enumitem}
\usepackage[bibliography=common]{apxproof}
\usepackage{breakcites}
\usepackage{mathtools}
\usepackage{microtype}
\usepackage{fullpage}

\newcommand{\eps}{\varepsilon}
\newcommand{\epsA}{\varepsilon_{secA}}
\newcommand{\epsB}{\varepsilon_{secB}}
\newcommand{\epsC}{\varepsilon_{corr}}
\newcommand{\deltaA}{\delta_{secA}}
\newcommand{\deltaB}{\delta_{secB}}
\newcommand{\deltaC}{\delta_{corr}}

\newcommand{\mX}{\mathcal X}
\newcommand{\mY}{\mathcal Y}
\newcommand{\mF}{\mathcal F}
\newcommand{\mA}{\mathcal A}
\newcommand{\mB}{\mathcal B}

\newcommand{\mS}{\mathcal S}

\newcommand{\mE}{\mathcal E}
\newcommand{\mC}{\mathcal C}

\newcommand{\mT}{\mathcal T}

\def\01{\{0,1\}}

\newcommand{\RabinOT}[2]{{({#1})\textsf{-RabinOT}^{#2}}}

\newcommand*{\sbin}{\{0,1\}}

\DeclareMathOperator{\dis}{D}
\DeclareMathOperator{\advantage}{Adv}
\newcommand{\adv}[4]{{\advantage^{#4}(#1|#2)_{#3}}}

\newcommand{\proj}[1]{|#1\rangle\langle#1|}

\DeclareMathOperator{\outop}{out}

\newcommand{\id}{{\mathbbm{1}}}

\newcommand{\vecstate}[1]{\ket{#1}\bra{#1}}

\newcommand{\h}{\ensuremath{\mathcal{H}}}
\newcommand{\hi}[1]{\ensuremath{\mathcal{H}_{\textnormal{#1}}}}
\newcommand{\hA}{\hi{A}}
\newcommand{\hX}{\hi{X}}
\newcommand{\hAB}{\hi{AB}}
\newcommand{\hB}{\hi{B}}

\newcommand{\hR}{\hi{R}}

\newcommand{\idx}[2]{{#1}_{#2}}
\newcommand{\rhot}{\ensuremath{\tilde{\rho}}}

\newcommand{\rhoA}{\ensuremath{\idx{\rho}{A}}}
\newcommand{\rhoB}{\ensuremath{\idx{\rho}{B}}}

\newcommand{\rhoAB}{\ensuremath{\idx{\rho}{AB}}}

\newcommand{\kron}{\otimes}
\newcommand{\ptrace}[2]{\ensuremath{\ptr{#1} (#2)}}
\newcommand{\idi}[1]{\ensuremath{\mathds{1}_{\textnormal{\tiny #1}}}}
\newcommand{\idA}{\idi{A}}
\newcommand{\idB}{\idi{B}}

\newcommand{\ptr}[1]{\operatorname{tr}_{\textnormal{#1}}}
\newcommand{\ptrs}[1]{\operatorname{tr}_{#1}}
\DeclareMathOperator{\diag}{diag}

\newcommand{\posops}[1]{\ensuremath{\mathcal{P}(#1)}}

\newcommand{\states}[1]{\ensuremath{\mathcal{S}(#1)}}

\newcounter{protoCount}
\newcounter{protoList}
\newsavebox{\tmpbox}
\newlength{\protobox}

\newcounter{prot}
\newenvironment{prot}[1]{
\par\addvspace{\medskipamount}
\noindent\begin{minipage}{\linewidth}
\begin{framed}
\refstepcounter{prot}
\noindent \textbf{Protocol~\arabic{prot}:}\ {\texttt{#1}}\par
\ttfamily\raggedright
}{
\end{framed}
\end{minipage}
\par\addvspace{\medskipamount}
}

\usepackage{tikz}
\usetikzlibrary{circuits.logic.US}
\usetikzlibrary{positioning,shapes.callouts}
\usetikzlibrary{arrows,decorations.pathreplacing}
\usetikzlibrary{decorations.markings}
\usetikzlibrary{decorations.pathmorphing,patterns}
\usetikzlibrary{backgrounds,fit,decorations.pathreplacing,calc}
\usetikzlibrary{overlay-beamer-styles}
\usetikzlibrary{shapes.geometric}
\usetikzlibrary{shapes}
\usepackage{hyperref}

\spnewtheorem{condition}{Condition}{\bfseries}{}

\newtheoremrep{theorem}{Theorem}
\newtheoremrep{lemma}{Lemma}
\newtheoremrep{corollary}{Corollary}
\newtheoremrep{proposition}{Proposition}
\newtheoremrep{fact}{Fact}

\title{Quantum Advantage for All-or-nothing Oblivious Transfer}

\begin{document}
\raggedbottom
\author{Esther Hänggi\inst{1} \and Severin Winkler\inst{2}}
\institute{Lucerne School of Computer Science and Information Technology, Lucerne University of Applied Sciences and Arts, Rotkreuz, Switzerland \and Ergon Informatik AG, Merkurstrasse 43, CH-8032, Switzerland}

\maketitle

\begin{abstract}
All-or-nothing (Rabin) oblivious transfer lets a sender transmit a bit $x$ that the receiver obtains with probability $p$, while the sender does not learn whether it arrived. We prove that this primitive cannot be implemented with unconditional security, even approximately, and that for perfectly correct protocols at $p=\tfrac12$ quantum protocols nevertheless outperform all classical ones. Classically, perfect correctness forces a dichotomy: one party can cheat with certainty. A sharp trade-off $2\epsA+\epsB\geq\tfrac12$ between the receiver's and the sender's guessing advantages holds even against semi-honest parties and degrades explicitly with the correctness error. A known quantum protocol achieves $2\epsA+\epsB=(2\sqrt2-1)/4<\tfrac12$ against malicious adversaries, and balancing it with trivial protocols yields a curve of advantages below the classical frontier that meets it only at the two classical endpoints. Our quantum impossibility bound is non-asymptotic, tolerates correctness and security errors, and holds already against \emph{purified} adversaries, who follow the protocol coherently and only choose a different final measurement. It transfers to guessing-based and to stand-alone simulation definitions. At perfect correctness and $p=\tfrac12$, explicit protocols attain the bound's conditional information measures within the purified model, so stronger guessing bounds must go beyond these measures; the optimal guessing trade-off remains open. In the malicious model, for perfectly correct protocols at $p=\tfrac12$ with finitely many messages, a product bound $(\tfrac12+\epsB)(\tfrac14+\epsA)\geq\tfrac14$ raises the known lower bound on the cheating advantage from $1.097$ to $(1+\sqrt7)/3\approx1.215$. Finally, in perfectly correct protocols a purified sender learns the receipt event with certainty whenever the receiver has no guessing advantage.
\end{abstract}

\section{Introduction}
Quantum communication changes what can be achieved in information-theoretic two-party cryptography. Some primitives become possible with unconditional security, most prominently key distribution~\cite{bb84,ekert,Renner2005} and weak coin flipping, which admits quantum protocols with arbitrarily small bias~\cite{Mochon07,doi:10.1137/14096387X,10.1145/3313276.3316306}. Others remain impossible, but with a quantitative quantum advantage: classically, any protocol for strong coin flipping, bit commitment or oblivious transfer allows one of the two parties to cheat with certainty~\cite{CKS13,haenggiwullschleger11}, whereas quantum protocols achieve cheating probabilities bounded away from one, for strong coin flipping optimally $1/\sqrt2$~\cite{Kitaev,chailloux2009optimal}, for bit commitment~\cite{Mayers97,LoChau97,SpeRud01}, and for one-out-of-two oblivious transfer~\cite{Lo97,CKS13}. This paper asks where all-or-nothing oblivious transfer falls in this landscape and shows that it belongs to the second class: unconditional security is impossible, even approximately, but quantum protocols are strictly more secure than all classical ones.

\begin{figure}[htb]
\centering
\begin{tikzpicture}[>=stealth, line width=0.8pt, every node/.style={inner sep=2pt, outer sep=1pt}]
  \draw[rounded corners=6pt] (-1.7,-0.9) rectangle (1.7,0.9);
  \node at (0,0) {\large$\RabinOT{p}{}$};
  \node[anchor=south] at (-4.0,1.15) {\textbf{Sender}};
  \node[anchor=south] at (4.6,1.15) {\textbf{Receiver}};
  \draw[->] (-3.6,0.45) -- (-1.7,0.45) node[pos=0.5, above] {$x\in\{0,1\}$};
  \draw[->, dashed] (-1.7,-0.45) -- (-3.6,-0.45) node[pos=0.5, below] {\footnotesize no output};
  \draw (1.7,0) -- (2.5,0);
  \draw[->, rounded corners=4pt] (2.5,0) -- (3.1,0.65) -- (4.4,0.65);
  \draw[->, rounded corners=4pt] (2.5,0) -- (3.1,-0.65) -- (4.4,-0.65);
  \node[above] at (3.75,0.65) {\footnotesize prob.\ $p$};
  \node[below] at (3.75,-0.65) {\footnotesize prob.\ $1-p$};
  \node[anchor=west] at (4.45,0.65) {$x$};
  \node[anchor=west] at (4.45,-0.65) {$\perp$ (erasure)};
\end{tikzpicture}
\caption{The ideal functionality $\RabinOT{p}{}$. The sender inputs a bit $x$ and receives no output; in particular, she does not learn whether $x$ arrived. The receiver obtains $x$ with probability $p$ and the erasure symbol $\perp$ with probability $1-p$. In the notation of Definition~\ref{def:classical-correctness}, his output is $(C,Y)=(1,x)$ or $(0,0)$, respectively.}
\label{fig:rabin-ot}
\end{figure}
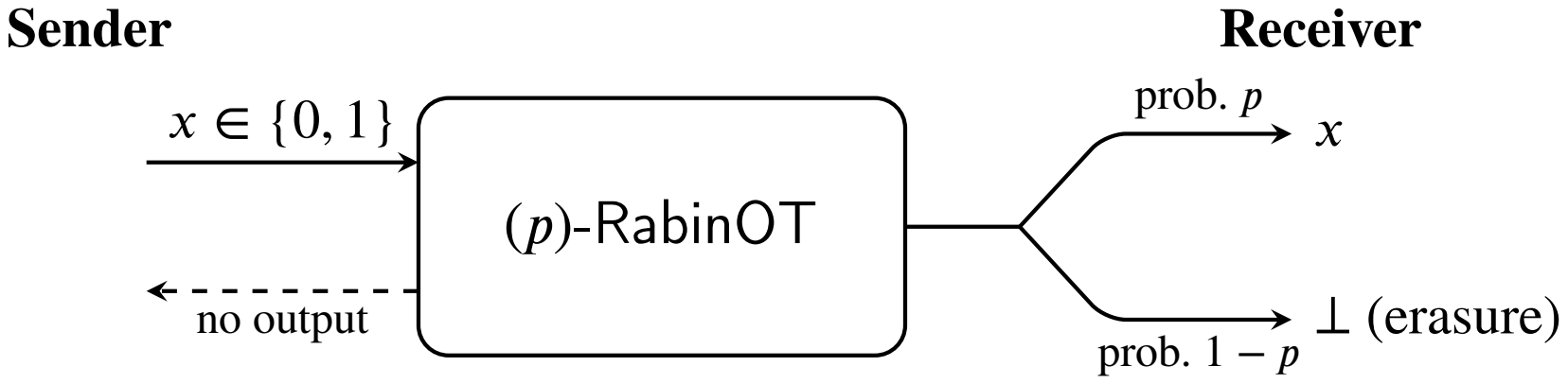

Rabin~\cite{Rabin81} introduced the original form of oblivious transfer (OT), denoted $\RabinOT{p}{}$, where the sender has a message bit $x$ that the receiver receives with probability $p$, while the sender does not learn whether the message has arrived or not (Figure~\ref{fig:rabin-ot}). This primitive is also known in the literature as all-or-nothing oblivious transfer. Wiesner~\cite{wiesner} described ``A means for transmitting two messages either but not both of which may be received''. This corresponds to another form of OT, called one-out-of-two oblivious transfer~\cite{EvGoLe85}. Here, the sender has two input bits $x_0$ and $x_1$. The receiver gives as input a choice bit
$c$ and receives $x_c$ without learning $x_{1-c}$. The sender receives no information on the choice bit $c$. The two variants differ in nature. One-out-of-two oblivious transfer is a deterministic functionality, a special case of secure function evaluation in which both parties hold an input and one of them receives the function value. All-or-nothing oblivious transfer is a randomized primitive without a choice input: it is a trusted erasure channel. Like other non-trivial noisy channels~\cite{CreKil88,Crepea97,CrMoWo04}, it allows the implementation of one-out-of-two oblivious transfer~\cite{Crepeau87}, and hence of any two-party computation~\cite{Kilian88}, from many instances with an arbitrarily small error. In this sense the two variants are equivalent in the classical setting, but the reduction consumes many instances and does not transfer security statements about a single instance from one variant to the other.

\paragraph{Impossibility results.} It is known that one-out-of-two oblivious transfer cannot be securely realized by any quantum protocol if the two parties only have access to noiseless communication channels: this was shown in~\cite{Lo97} for perfectly secure protocols, and constant lower bounds on the cheating probabilities of \emph{any} quantum protocol for one-out-of-two oblivious transfer were proven in~\cite{CKS13} (see also~\cite{bcs12} for general two-sided classical functions). By the reduction of~\cite{Crepeau87}, such error-tolerant impossibility results rule out \emph{composable} all-or-nothing oblivious transfer, but not a single instance. Direct impossibility results for all-or-nothing oblivious transfer were given in~\cite{rudolph2002laws} and~\cite{Colbec07} for the special case of \emph{perfectly secure} protocols, i.e., protocols where the correctness and the security conditions hold without any error. Salvail, Schaffner and Sot\'akov\'a~\cite{SSS09,SSS14} prove a constant entropic leakage for strictly correct quantum implementations of all-or-nothing oblivious transfer against purified adversaries. Their strict correctness condition also constrains residual workspace information. A constant lower bound for quantum protocols implementing a variant of all-or-nothing oblivious transfer in the framework of secure function evaluation was given by Osborn and Sikora~\cite{OsSi22}.

\paragraph{Protocols and attacks.} Protocols for quantum all-or-nothing oblivious transfer with limited security have been presented in~\cite{Cheong2010,Bansal2025} and analyzed in~\cite{Stroh24}. Stroh et al.~\cite{Stroh24} also compare the two-pure-state protocol they analyze, proposed by Cheong, Hsieh and Koshiba~\cite{Cheong2010}, with classical protocols. In both this quantum protocol and the classical protocols they consider, the sender can cheat perfectly unless the receiver statistically tests the frequencies of his outcomes, so the comparison concerns the tested variants. The quantum protocol outperforms a specific family of classical protocols, in which the sender transmits the bit only with some probability and the receiver attempts to read it only with some probability, for erasure probabilities strictly between $0$ and $5/13$, i.e., receipt probabilities strictly between $8/13$ and $1$ in our convention. Among the classical constructions without a third party that they consider, they show this family to perform at least as well as the alternatives, under a criterion that weighs both parties' cheating probabilities. Our separation is complementary and stronger: the classical bound of Lemma~\ref{lem:classical-semi-honest-perfect} holds for \emph{every} classical protocol, already against semi-honest adversaries, and the quantum witness at $p=\tfrac12$ retains its advantage against fully malicious adversaries (Section~\ref{sec:separation}). Improved protocols, together with a constant lower bound on the cheating advantage of any quantum protocol in the malicious model, have recently been given by Andersson, Bansal, Peat, Sikora and Wu~\cite{ABPSW25}. Our tightness result builds on one of their protocols. Furthermore, a quantum Rabin OT protocol claimed to be unconditionally secure was proposed in~\cite{He2006}. An attack on it has been presented in~\cite{Peat2024}.

\paragraph{Restricted adversaries.}
How much security is achievable against \emph{restricted} adversaries has been studied for one-out-of-two oblivious transfer by Chailloux, Gutoski and Sikora~\cite{CGS16}, who determine the optimal cheating probabilities in a semi-honest model in which a dishonest receiver is required to learn her chosen bit perfectly. This notion restricts the adversary's correctness rather than, as in our semi-honest model or the specious model of Dupuis, Nielsen and Salvail~\cite{DNS10}, its behaviour during the protocol. Tight bounds for both classical and quantum coin flipping, related to the conditional trade-offs studied here, were proven in~\cite{haenggiwullschleger11}. Information-theoretic impossibility results and lower bounds for classical and quantum secure function evaluation are given in~\cite{CSSW06,WW14}.

\subsection{Our results}
Our main result is a separation between the security achievable by classical and quantum protocols for all-or-nothing oblivious transfer. Throughout, \emph{quantum advantage} refers to a strictly better achievable security trade-off under the same resources (noiseless communication, no trusted setup), not to any computational speed-up. For perfectly correct protocols in which the receiver obtains the bit with probability one half, quantum communication allows a better trade-off between protecting the sender's bit and hiding whether it arrived. We establish a sharp classical bound that applies even to adversaries who follow the protocol and only try to extract additional information. A known quantum protocol beats this bound even when its adversaries may deviate arbitrarily from the protocol. Thus, the separation persists when classical protocols are only secure against passive attacks while the quantum protocol is secure against malicious ones.

Our second main result is a general impossibility bound for statistically secure quantum all-or-nothing oblivious transfer. It rules out simultaneously small correctness and security errors, allowing honest players' outputs to deviate slightly from the ideal distribution. The bound already holds against \emph{purified} (quantum semi-honest) adversaries, who follow the protocol but retain quantum purifications of their operations and may choose an arbitrary final measurement. It therefore also applies against malicious adversaries. Even at perfect correctness and receipt probability one half, its consequence for guessing probabilities strengthens the earlier malicious-model lower bound of~\cite{ABPSW25}. Within the malicious model, for perfectly correct protocols with finitely many messages, a direct semidefinite-programming argument in the strategy formalism of Gutoski and Watrous~\cite{GW07} yields a product bound on the two guessing probabilities that raises the lower bound of~\cite{ABPSW25} on the cheating advantage from $\tfrac23(\sqrt7-1)\approx1.097$ to $\tfrac13(1+\sqrt7)\approx1.215$, within $0.025$ of the best known protocol.

For perfectly correct protocols with receipt probability one half, explicit protocols attain our bound on the necessary conditional security conditions within the purified model. This establishes the limit of these conditions, while the optimal guessing-security trade-off remains open. Remark~\ref{rem:scope-tightness} states the precise scope of tightness.

\paragraph{Contributions.} Alice is the sender and Bob the receiver. We denote the correctness error by $\epsC$, the receiver's guessing advantage by $\epsA$, and the sender's by $\epsB$. Unless stated otherwise, $p$ is arbitrary.
\begin{enumerate}[label=(\arabic*)]
\item \emph{Classical malicious dichotomy.} In every perfectly correct classical protocol, either the sender can force erasure or the receiver can learn the input with certainty (Theorem~\ref{thm:classical-dichotomy}).
\item \emph{Classical guessing bound.} Even against semi-honest adversaries, $2\epsA+\epsB+5\epsC\geq\min(p,1-p)$ (Lemma~\ref{lem:classical-semi-honest}). At perfect correctness and $p=\tfrac12$, the bound is sharp (Corollary~\ref{cor:separation-curves}).
\item \emph{Quantum impossibility.} A conditional trace-distance bound holds against purified adversaries with approximate correctness (Theorem~\ref{thm:quantum-impossibility}). It implies $\epsA+\epsB\geq\tfrac14$ at perfect correctness and $p=\tfrac12$ (Corollary~\ref{cor:def-level-impossibility}), and excludes statistical stand-alone simulation security with error $\eps\leq0.02$ at $p=\tfrac12$ (Corollary~\ref{cor:no-sim-secure}).
\item \emph{Operational endpoint.} At perfect correctness, zero receiver guessing advantage forces a purified sender to learn the receipt event with certainty (Theorem~\ref{thm:purified-endpoint}).
\item \emph{Conditional tightness.} For perfectly correct protocols at $p=\tfrac12$, explicit protocols attain the entire conditional trade-off within the purified class (Theorem~\ref{thm:tightness}, Corollary~\ref{cor:tightness-tradeoff}, and Theorem~\ref{thm:pi2-tightness}).
\item \emph{Classical--quantum separation.} At $p=\tfrac12$, a known quantum protocol achieves $2\epsA+\epsB=(2\sqrt2-1)/4<\tfrac12$ against malicious adversaries, below the sharp classical semi-honest bound (Theorem~\ref{thm:separation-semi-honest}). It also escapes the classical malicious dichotomy (Theorem~\ref{thm:separation-malicious}). Balancing it with trivial protocols extends the advantage from this witness point to an entire curve (Corollary~\ref{cor:advantage-curve}).
\item \emph{Malicious product bound.} At perfect correctness and $p=\tfrac12$, every protocol with finitely many messages satisfies $(\tfrac12+\epsB)(\tfrac14+\epsA)\geq\tfrac14$ against malicious adversaries (Theorem~\ref{thm:malicious-receipt-product}, Corollary~\ref{cor:malicious-product}), which raises the lower bound of~\cite{ABPSW25} on the cheating advantage to $(1+\sqrt7)/3\approx1.215$.
\end{enumerate}

\subsection{Outline of the paper}
Section~\ref{sec:preliminaries} fixes notation. Section~\ref{sec:classical-impossibility} establishes the classical bounds, and Section~\ref{sec:quantum-impossibility} develops the quantum impossibility bound, its guessing-based consequences, and the endpoint theorem. Section~\ref{sec:tightness} proves conditional tightness and analyzes the purified receiver attack. Section~\ref{sec:separation} compares classical and quantum security, and Section~\ref{sec:conclusion} discusses open questions. The appendices provide technical lemmas, the simulation-security transfer (Appendix~\ref{app:real-ideal}), the translation of the imported receiver bound (Appendix~\ref{app:translation}), the explicit protocol family with certified security evaluations (Appendix~\ref{app:theta}), and the malicious product bound at $p=\tfrac12$ (Appendix~\ref{app:malicious-guessing}).

\section{Preliminaries and Notation}\label{sec:preliminaries}

We consider finite-dimensional Hilbert spaces $\hi{}$. The norm of a vector $\ket{\psi} \in \h$ is the Euclidean norm $\norm{\ket{\psi}}:=\sqrt{\braket{\psi}{\psi}}$. $\posops{\h}$ denotes the set of positive semi-definite operators on~$\h$.
The set of quantum states $\states{\h}$ is represented by positive semi-definite operators of trace one, $\states{\h} := \{ \rho \in \posops{\h} : \tr\,\rho = 1 \}$. 
We call a state $\rho \in \states{\h}$ \emph{pure} if it has rank one. A pure state $\rho$ can be represented as a ket $\ket{\psi}$, where $\ket{\psi}$ is an element of the Hilbert space $\h$, and the associated quantum state $\rho$ is the outer product $\rho = \proj{\psi}$. A state that is not pure is called \emph{mixed}.  
We will often consider bi- or more-partite quantum states. We use indices to denote multipartite Hilbert spaces, i.e., $\hAB:=\hA\kron\hB$. Given a quantum state $\rhoAB \in \states{\hA\kron\hB}$ we denote by $\rhoA$ and $\rhoB$ its marginal states $\rhoA=\ptrace{B}{\rhoAB}$ and $\rhoB=\ptrace{A}{\rhoAB}$. The symbol $\idA$ denotes either the identity operator on $\hi{A}$ or the identity operator on $\posops{\hA}$. It should be clear from the context which one is meant.

A (classical) probability distribution $P_X$ of a random variable $X$ over $\mX$ can be represented by a quantum state $\rho_X$ using 
an orthonormal basis $\{\ket{x} \mid x\in\mX\}$ of a Hilbert space $\hi{$\mX$}$. The quantum state representing $P_X$ is  $\rho_X=\sum_{x\in\mX}P_X (x) \vecstate{x}$. The state corresponding to the uniform distribution on $\mX$ is $\tau_{\mX}:=\frac{1}{|\mX|}\sum_{x\in\mX}\vecstate{x}$.
Quantum information about a classical random variable $X$ can be represented by a classical-quantum state or cq-state $\rho_{XB}$ on $\hi{$\mX$}\kron\hi{B}$ of the form $\rho_{XB}=\sum_{x \in\mX}p_x\vecstate{x}\kron\rho_B^x$. 

A mixed state can always be seen as part of a pure state on a larger Hilbert space. More precisely, given $\rho_A$ on $\hA$, there exists a pure density operator $\rho_{AB}$ on a
joint system $\hA \kron \hB$ such that 
\begin{equation}\label{eq:purification}
    \rho_A = \ptrace{B}{\rho_{AB}}\;.
\end{equation}
A pure density operator $\rho_{AB}$ for which~\eqref{eq:purification} holds is called a purification of $\rho_A$. For a state representing a classical distribution $\rho_X=\sum_{x\in\mX}P_X (x) \vecstate{x}$, one explicit purification is represented by $\ket{\psi}_{XX'}=\sum_{x\in\mX} \sqrt{P_X (x)} \ket{x}_{X}\kron\ket{x}_{X'}$.

Any transformation of a quantum system can be represented by a trace-preserving completely positive map (TP-CPM). A \emph{measurement} $\mE$ can be seen as a TP-CPM that takes a quantum state on system $A$ and maps it to a classical register $X$, which contains the measurement result, and a system $A'$, which contains the post-measurement state. Such a measurement map is of the form $\mE(\rhoA)=\sum_x \proj{x}_X\otimes M_x \rho_{A} M_x^\dagger$, where all $\ket{x}$ are from an orthonormal basis of $\hX$ and the $M_x$ are such that $\sum_x M_x^{\dagger}M_x=\id_A$. The probability to obtain the measurement result $x$ is $\tr (  M_x \rho_{A} M_x^\dagger)$. Furthermore, the state of $A'$ after result $x$ is $M_x \rho_{A} M_x^\dagger/\tr (  M_x \rho_{A} M_x^\dagger)$. A \emph{projective} measurement is a special case of a quantum measurement where all measurement operators $M_x$ are orthogonal projectors. If the post-measurement state is not important, and we are only interested in the classical result, the measurement can be fully described by the set of operators $\{ \mE_x\}_x=\{ M_x^\dagger M_x\}_x$. Such a set is 
called a positive operator valued measure (POVM) and we call its elements $\mE_x$ \emph{elements of a measurement}. According to~\cite{Stine55}, any measurement has a Stinespring dilation, i.e., there exists a Hilbert space $\hR$, a unitary $U$ acting on $\h_{AXA'R}$ and a pure state $\sigma_{XA'R}\in \states{\h_{XA'R}}$ with $\mE(\rhoA)=\ptrace{AR}{U(\rhoA \otimes \sigma_{XA'R}) U^\dagger}$.

\subsection{Trace Distance}
\begin{definition}
The \emph{trace-distance} between two quantum states $\rho$ and $\sigma$ is 
\begin{align}
D(\rho,\sigma)&= \frac{1}{2}\| \rho-\sigma \|_1\;,
\end{align} 
where $\|A\|_1=\tr \sqrt{A^\dagger A}$. Two states $\rho$ and $\sigma$ with trace-distance at most $\delta$ are called \emph{$\delta$-close} and we write $\rho \approx_{\delta} \sigma$. 
\end{definition}
We will make use of the following properties of the trace-distance~\cite{NieChu00}: The trace-distance corresponds to the maximum distinguishing advantage in the following sense: if one receives either $\rho$ or $\sigma$ at random, can make any measurement on the state and then has to guess which one it was, then the maximum probability of being correct is 
\begin{equation}\label{eq:op-meaning-trace-distance}
   \tfrac{1}{2}\left(1+D(\rho,\sigma)\right)\;. 
\end{equation} 

For the trace distance of cq-states, the following lemma  holds (see~\cite{Renner2005} for a proof).
\begin{lemma}\label{lem:cq-trace-distance}
For $b \in \sbin$, let $\rho^b_{XB}=\sum_{x \in \mX} P_X(x)\vecstate{x}\kron\rho^{x,b}_B$ be classical-quantum states. Then it holds that
    \begin{equation}
        \dis(\rho^0_{XB},\rho^1_{XB})=\sum_{x \in \mX}P_X(x)\dis(\rho^{x,0}_{B},\rho^{x,1}_{B})\;.
    \end{equation}
\end{lemma}

Trace distance obeys the triangle inequality and is contractive under TP-CPMs. In particular, for fixed states $\rho^x$ and probability distributions $P_X,Q_X$ with $\dis(P_X,Q_X)\leq\eps$, setting $\rho:=\sum_xP_X(x)\rho^x$ gives
\begin{equation}\label{eq:appl-tpcpm-tracedistance}
    \dis\left(\sum_xQ_X(x)\rho^x,\rho\right)
    \leq\dis(Q_X,P_X)\leq\eps\;.
\end{equation}

Another measure of distance is the fidelity between two quantum states.

\begin{definition}\label{def:fidelity}
The fidelity between two operators $\rho,\tau \in \posops{\h}$ is defined as
\[F(\rho,\tau):=\norm{\sqrt{\rho}\sqrt{\tau}}_1\;.\]
\end{definition}

The fidelity can be related to the trace distance by the inequalities~\cite{FG99}
\begin{align}\label{ineq:fidelity-distance}
1- \dis(\rho,\tau)\leq F(\rho,\tau)\leq \sqrt{1-\dis(\rho,\tau)^2}
\end{align}
for any two quantum states $\rho$ and $\tau$. In the case of two pure states $\phi$ and $\psi$ the trace distance and the fidelity are completely equivalent to one another
\begin{equation}\label{eq:trace-distance-fidelity-pure-states}
    \dis(\ket{\phi},\ket{\psi}) = \sqrt{1-F(\ket{\phi}, \ket{\psi})^2}\;.
\end{equation}
\subsection{Prediction Advantage}
We denote the distribution of a random variable $X$ by $P_X(x)$. Given the distribution $P_{XY}$ over $\mX \times \mY$, the marginal distribution is denoted by $P_{X}(x) := \sum_{y \in \mY} P_{XY}(x,y)$. 

\begin{definition}[Prediction Advantage]\label{def:prediction-advantage}
For a distribution $P_{XY}$ over $\sbin \times \mY$ and any conditional distribution $P_{X'|Y}$ over $\sbin \times \mY$ the advantage of $P_{X'|Y}$ in predicting $X$ from $Y$ is defined as 
\begin{equation}
    \adv{X}{Y}{P_{X'|Y}}{}:=2\cdot\Pr[X'=X]-1\;.
\end{equation}
By maximizing over all conditional distributions $P_{X'|Y}$, the maximal prediction advantage is defined as 
\begin{equation}\label{eq:def:prediction-advantage}
    \adv{X}{Y}{}{}:=\max_{P_{X'|Y}}\adv{X}{Y}{P_{X'|Y}}{}\;.
\end{equation}
\end{definition}
Choosing a most likely value of $X$ for each $y$ is optimal, so randomization does not improve~\eqref{eq:def:prediction-advantage}, which therefore agrees with~\cite[Definition~2.1]{Holens06}.

We use the following decomposition~\cite[Lemma~2.2 and its proof, pp.~12--13]{Holens06}.
\begin{lemma}\label{lem:prediction-advantage}
Let $P_{XY}$ be any distribution over $\sbin \times \mY$. There exists a conditional distribution $P_{B|XY}$ over $\sbin$ such that 
\begin{equation}\label{eq:predit-lemma-probability}
  \Pr[B=1] = \adv{X}{Y}{}{} \;,
\end{equation}
there exists a function $g: \mY \rightarrow \sbin$ with \begin{equation}\label{eq:predit-lemma-determined}
\Pr[g(Y)=X|B=1] = 1\;,
\end{equation}
and
\begin{equation}\label{eq:predit-lemma-uniform}
    \Pr[X=0|B=0,Y=y]= \Pr[X=1|B=0,Y=y] = 1/2\;.
\end{equation}
The conditional assertions apply whenever the conditioning event has positive probability.
\end{lemma}

\section{Impossibility of Classical Protocols}\label{sec:classical-impossibility}
\subsection{Classical Security Definition}
\begin{definition}[Correctness]\label{def:classical-correctness}
We call a protocol $\RabinOT{p}{}$ $\epsC$-correct if in any execution where both players are honest and Alice has input $x \in \sbin$, the output $(C,Y)$ of Bob is $\epsC$-close to the distribution $Q_{CY|X=x}$ with $Q_{CY|X=x}(0,0)=1-p$, $Q_{CY|X=x}(1,x)=p$ and $Q_{CY|X=x}(0,1)=Q_{CY|X=x}(1,1-x)=0$.
\end{definition}
If Alice's input to $\RabinOT{p}{}$ is a random bit $X$, then Bob receives the bit with probability $p$ and, therefore, he can guess $X$ with probability $1\cdot p+\tfrac{1}{2}\cdot(1-p)=\tfrac{1}{2}(1+p)$. For a protocol to be secure, we require that Bob only has a limited advantage to guess $X$ from his state at the end of the protocol.
\begin{definition}[Security for Alice]\label{def:classical-sec-alice-ad-hoc}
Let honest Alice choose a uniformly random input $X \in \sbin$. We call a protocol $\epsA$-secure for Alice if for any strategy of dishonest Bob, the probability of Bob to guess $X$ from his view at the end of the protocol (i.e., his randomness and the transcript) is at most $\tfrac{1}{2}(1+p)+\epsA$, where the guess may be an arbitrary, possibly randomized, function of his view.
\end{definition}
\begin{definition}[Security for Bob]\label{def:classical-sec-bob-ad-hoc}
Let honest Bob have output $(C,Y)$. We call a protocol $\epsB$-secure for Bob if for any strategy of Alice the probability that Alice guesses the output $C$ of Bob from her view at the end of the protocol (i.e., her input, her randomness and the transcript) is at most $\max(p,1-p)+\epsB$, where the guess may be an arbitrary, possibly randomized, function of her view.
\end{definition}

\subsection{Protocol Model}\label{sec:classical-model}
We use the following standard model of a finite classical protocol. Alice holds her input $x \in \sbin$ and a random variable $R_A$, Bob holds a random variable $R_B$. The ranges of $R_A$ and $R_B$ are finite, $R_A$ and $R_B$ are independent, and we assume without loss of generality that every value in these ranges has positive probability. The players alternate in sending messages from finite alphabets. The $i$-th message is $m_i=f_i(x,r_A,m_1,\ldots,m_{i-1})$ if it is sent by Alice and $m_i=g_i(r_B,m_1,\ldots,m_{i-1})$ if it is sent by Bob.\footnote{Randomized behavior can be absorbed into $R_A$ and $R_B$, so deterministic next-message functions are without loss of generality.} After the last of the $n$ messages, Bob computes his output $(C,Y)=\outop(r_B,m_1,\ldots,m_n)$.

For a (partial) transcript $v=(m_1,\ldots,m_i)$, a pair $(x,r_A)$ is \emph{consistent} with $v$ if for every $j \leq i$ at which Alice sends a message, $f_j(x,r_{A},m_1,\ldots,m_{j-1})=m_j$. Let $\mC_A(v)$ denote the set of all such pairs. Analogously, $\mC_B(v)$ denotes the set of values $r_B$ consistent with $v$. We call $v$ consistent if both $\mC_A(v)$ and $\mC_B(v)$ are non-empty. Since the messages of each player are a function of their own input and randomness and of the previous messages, whether $(x,r_A)$ is consistent with $v$ does not depend on $r_B$, and vice versa. In particular, an honest execution with input $x$ and randomness $(r_A,r_B)$ produces the transcript $m$ if and only if $(x,r_A) \in \mC_A(m)$ and $r_B \in \mC_B(m)$.
The following consequences will be used repeatedly. First, the probability of a partial transcript factorizes into a contribution of each player: writing $M^i := (M_1,\ldots,M_i)$ for the first $i$ messages, we have for every partial transcript $v$ of length $i$ and every input $x$
\begin{equation}\label{eq:transcript-factorization}
    P_{M^i|X=x}(v) \;=\; \Pr\left[(x,R_A) \in \mC_A(v)\right] \cdot \Pr\left[R_B \in \mC_B(v)\right] \;=:\; a_x(v)\, b(v)\;.
\end{equation}
In particular, the views of the two players are conditionally independent given the communication: in any honest execution, $P_{X R_A R_B|M^i} = P_{X R_A|M^i}\cdot P_{R_B|M^i}$, i.e., $(X,R_A) \leftrightarrow M^i \leftrightarrow R_B$ forms a Markov chain. Second, Bob's output $(C,Y)$ is a deterministic function of $(R_B,M)$. Third, the conditional distribution of a player's view given the transcript does not depend on the strategy of the other player: the messages of honest Bob are deterministic functions of $r_B$ and the previous messages. Thus, if a (possibly dishonest) Alice generates her messages in an arbitrary way that does not depend on $R_B$, the conditional probability of $r_B$ given a transcript $v$ is proportional to $P_{R_B}(r_B)$ if $r_B \in \mC_B(v)$ and $0$ otherwise, exactly as in an honest execution. The analogous statement holds for Alice's view $(X,R_A)$ when Bob deviates. In particular, the messages and the output of the honest player after a partial transcript $v$ are distributed according to the honest conditional distributions, independently of how the messages of the dishonest player contained in $v$ were generated.

\subsection{A Bound for Semi-Honest Adversaries}\label{sec:classical-semi-honest}
A \emph{classical semi-honest} adversary follows the protocol honestly and only tries to derive additional information from its view at the end of the protocol. The view of Bob is $(R_B,M)$ and the view of Alice is $(X,R_A,M)$. We show that classical protocols cannot make both players' guessing advantages small at the same time, even if the dishonest players are semi-honest. Following the structure of the previous sections, we first prove the bound for perfectly correct protocols, where the idea of the proof is most transparent, and then extend it to protocols with a correctness error.

\begin{lemma}\label{lem:classical-semi-honest-perfect}
Let a classical protocol for $\RabinOT{p}{}$ be perfectly correct, $\epsA$-secure for Alice and $\epsB$-secure for Bob according to Definition~\ref{def:classical-sec-alice-ad-hoc} and Definition~\ref{def:classical-sec-bob-ad-hoc}. Then
\begin{equation*}
    2\epsA+\epsB \geq \min(p,1-p)\;.
\end{equation*}
The bound holds even if Definition~\ref{def:classical-sec-alice-ad-hoc} and Definition~\ref{def:classical-sec-bob-ad-hoc} are restricted to semi-honest adversaries.
\end{lemma}
\begin{proof}
Let Alice be honest with uniform input $X$, let Bob be honest, and let $M$ be the transcript. Since $X$ and $R_B$ are independent given $M$ (Section~\ref{sec:classical-model}), we have $P_{X|M R_B}=P_{X|M}$, so the view of a semi-honest Bob is no more useful for predicting $X$ than the transcript alone. By Definition~\ref{def:prediction-advantage}, the optimal guessing probability of $X$ from $M$ is $\tfrac{1}{2}\left(1+\alpha\right)$, where $\alpha := \adv{X}{M}{}{}$. Security for Alice therefore implies
\begin{equation}\label{eq:alpha-bound}
    \tfrac{1}{2}(1+\alpha) \leq \tfrac{1}{2}(1+p)+\epsA\,, \qquad \text{i.e.,} \qquad \alpha \leq p + 2\epsA\;.
\end{equation}
We apply Lemma~\ref{lem:prediction-advantage} to the distribution $P_{XM}$ and obtain a binary random variable $B$, sampled from the conditional distribution $P_{B|XM}$ independently of everything else given $(X,M)$, such that $\Pr[B=1]=\alpha$, such that $X=g(M)$ with certainty given $B=1$, and such that $X$ is uniform given $(M,B=0)$.

Since $(C,Y)$ is a deterministic function of $(R_B,M)$, since $R_B$ is independent of $(X,R_A)$ given $M$, and since $B$ is sampled independently of $R_B$ given $(X,M)$, the pairs $(C,Y)$ and $(X,B)$ are independent given $M$. Therefore, whenever the conditioning event has positive probability,
\begin{align}\label{eq:error-prob-half}
\begin{split}
    &\Pr[X \neq Y \mid M=m, C=1, B=0]\\
    &\quad= \sum_{y \in \sbin} P_{Y|M=m,C=1,B=0}(y)\cdot P_{X|M=m,B=0}(1-y)\\
    &\quad= \sum_{y \in \sbin} P_{Y|M=m,C=1,B=0}(y)\cdot \tfrac{1}{2} = \tfrac{1}{2}\;,
\end{split}
\end{align}
where we used~\eqref{eq:predit-lemma-uniform} in the second equality. Averaging over $m$ yields
\begin{equation}\label{eq:joint-error}
    \Pr[X \neq Y \wedge C=1 \wedge B=0] = \tfrac{1}{2}\Pr[C=1 \wedge B=0]\;.
\end{equation}
Perfect correctness implies $\Pr[X \neq Y \wedge C=1]=0$ and, therefore,
\begin{equation}\label{eq:c1-implies-b1}
    \Pr[C=1 \wedge B=0] = 0\;:
\end{equation}
whenever Bob receives the bit, the transcript already determines Alice's input. (This is the semi-honest analogue of Lemma~\ref{lem:hiding-erasure} below.)

A semi-honest Alice can sample $B$ from $P_{B|XM}$, since both $X$ and $M$ are part of her view, and output $B$ as her guess for $C$. Using~\eqref{eq:c1-implies-b1}, $\Pr[C=1]=p$ and~\eqref{eq:alpha-bound}, her guess is wrong with probability
\begin{equation*}
\begin{aligned}
    \Pr[B \neq C] &= \Pr[B =1 \wedge C=0]\\
    &= \Pr[B=1]-\Pr[B=1 \wedge C=1]\\
    &= \alpha - \Pr[C=1] \leq 2\epsA\;.
\end{aligned}
\end{equation*}
Security for Bob implies $1-2\epsA \leq \Pr[B=C] \leq \max(p,1-p)+\epsB$ and, therefore, $2\epsA+\epsB \geq 1-\max(p,1-p)=\min(p,1-p)$.
\qed
\end{proof}

\begin{lemma}\label{lem:classical-semi-honest}
Let a classical protocol for $\RabinOT{p}{}$ be $\epsC$-correct, $\epsA$-secure for Alice and $\epsB$-secure for Bob according to Definition~\ref{def:classical-correctness}, Definition~\ref{def:classical-sec-alice-ad-hoc} and Definition~\ref{def:classical-sec-bob-ad-hoc}. Then
\begin{equation*}
    2\epsA+\epsB+5\epsC \geq \min(p,1-p)\;.
\end{equation*}
The bound holds even if Definition~\ref{def:classical-sec-alice-ad-hoc} and Definition~\ref{def:classical-sec-bob-ad-hoc} are restricted to semi-honest adversaries.
\end{lemma}
\begin{proof}
We use the same construction and notation as in the proof of Lemma~\ref{lem:classical-semi-honest-perfect}. The derivations of~\eqref{eq:alpha-bound} and~\eqref{eq:joint-error} do not use correctness and remain unchanged. Definition~\ref{def:classical-correctness} implies that, for every input $x$, each event deviates by at most $\epsC$ from its ideal probability. In particular,
\begin{equation*}
    \Pr[X \neq Y \wedge C = 1] \leq \epsC \qquad \text{and} \qquad \Pr[C=1] \geq p - \epsC\;.
\end{equation*}
Together with~\eqref{eq:joint-error}, the first inequality implies $\Pr[C=1 \wedge B=0] \leq 2\epsC$. Alice again outputs $B$ as her guess for $C$. Using $\Pr[B=0]\geq 1-p-2\epsA$ by~\eqref{eq:alpha-bound}, her guess is correct with probability
\begin{align*}
    \Pr[B=C] &= \Pr[B=0] - \Pr[B=0 \wedge C=1]\\
    &\quad {}+ \Pr[C=1] - \Pr[B=0 \wedge C=1]\\
    &\geq (1-p-2\epsA) + (p-\epsC) - 2\cdot 2\epsC\\
    &= 1-2\epsA-5\epsC\;.
\end{align*}
Security for Bob implies $1-2\epsA-5\epsC \leq \max(p,1-p)+\epsB$, which yields the claimed bound.
\qed
\end{proof}
\begin{remark}\label{rem:classical-tightness}
For perfectly correct protocols, the bound of Lemma~\ref{lem:classical-semi-honest-perfect} is tight: when Alice sends $x$ with probability $p$ and an erasure symbol otherwise, Bob's guessing advantage is $\epsA=0$, while Alice knows $C$ with certainty and has $\epsB=\min(p,1-p)$. At $p=\tfrac12$, Protocol~\ref{prot:cks-rabin} achieves $(\epsA,\epsB)=((\sqrt2-1)/4,\tfrac14)$ against purified adversaries (Theorem~\ref{thm:separation-semi-honest}), so $2\epsA+\epsB=(2\sqrt2-1)/4<\tfrac12$. The sharp classical curve and this quantum witness are compared in Corollary~\ref{cor:separation-curves} and Figure~\ref{fig:tradeoff}.
\end{remark}

\subsection{A Dichotomy for Malicious Adversaries}\label{sec:classical-dichotomy}
We now show that perfectly correct classical protocols for $\RabinOT{p}{}$ are completely insecure against malicious adversaries: either Alice can force the erasure event with certainty, or Bob can learn Alice's input with certainty. Analogous statements for other primitives are folklore. For example, it is stated in~\cite{ABPSW25} that in any classical protocol for 1-out-of-2 oblivious transfer one of the two players can cheat perfectly. We are not aware of a published proof for all-or-nothing oblivious transfer and therefore give a self-contained proof.

In the following, we consider an honest execution in which Alice's input $X$ is uniformly distributed, and write $P(v) := P_{M^i}(v)$ for the probability that $v$ is the sequence of the first $i$ messages of this execution. For a partial transcript $v$ of length $i$, we define the set of inputs consistent with $v$ as
\begin{equation*}
    \mX(v) := \{x \in \sbin : P_{M^i|X=x}(v) > 0\}\;.
\end{equation*}
By the factorization~\eqref{eq:transcript-factorization}, $P(v)>0$ if and only if $\mX(v) \neq \emptyset$, and in this case $\mX(v) = \{x \in \sbin: a_x(v)>0\}$.

\begin{lemma}\label{lem:hiding-erasure}
Let a classical protocol for $\RabinOT{p}{}$ be perfectly correct, and let $m$ be a full transcript with $\mX(m)=\sbin$. Then, conditioned on $M=m$, honest Bob outputs $(0,0)$ with probability $1$.
\end{lemma}
\begin{proof}
Let $x \in \mX(m)$. Then $\Pr[M=m,X=x]>0$ and the conditional distribution $P_{CY|M=m,X=x}$ is well-defined. Bob's output $(C,Y)$ is a deterministic function of $(R_B,M)$, and $R_B$ is independent of $X$ given $M$ (Section~\ref{sec:classical-model}), so $P_{CY|M=m,X=x}$ does not depend on $x$. By perfect correctness, the output lies in $\{(0,0),(1,x)\}$ with probability $1$ given $X=x$, and this remains true conditioned on the positive-probability event $\{M=m,X=x\}$. Since $\mX(m)=\sbin$, the same conditional distribution assigns probability $1$ to both $\{(0,0),(1,0)\}$ and $\{(0,0),(1,1)\}$, and is therefore concentrated on $(0,0)$.
\qed
\end{proof}

\begin{theorem}\label{thm:classical-dichotomy}
For every perfectly correct classical protocol for $\RabinOT{p}{}$, at least one of the following two statements holds.
\begin{enumerate}[label=(\alph*)]
\item \label{item:dichotomy-alice} There is a strategy for malicious Alice such that honest Bob outputs $C=0$ with probability $1$.
\item \label{item:dichotomy-bob} There is a deterministic strategy for malicious Bob such that for every input $x \in \sbin$ of honest Alice, Bob can compute $x$ from the transcript with probability $1$.
\end{enumerate}
In both cases, every message sent by the dishonest player is consistent with an honest execution of the protocol.
\end{theorem}
The theorem can be viewed as an instance of Zermelo's theorem about finite two-player games with perfect information~\cite{Zermelo1913} (see~\cite{SchwalbeWalker2001} for an English translation and a discussion of its modern formulations): in our game the two players alternately extend the transcript by messages that have positive probability in an honest execution. Alice wins at a full transcript $m$ if and only if $\mX(m)=\sbin$. According to Zermelo's theorem, one of the two players must have a winning strategy. The two cases yield the two statements of the theorem. We give a self-contained proof by backward induction over the transcript, which also makes the attacks explicit.
\begin{proof}
Call a message $\bar m$ \emph{honestly possible} at a partial transcript $v$ of length $i-1$ if $P_{M_i|M^{i-1}=v}(\bar m) > 0$. In this case $P\left((v,\bar m)\right)>0$, where $(v,\bar m)$ denotes the extended transcript $(m_1,\ldots,m_{i-1},\bar m)$. We prove, by backward induction on $i = n,\ldots,0$, that for every transcript $v$ of length $i$ with $P(v)>0$, at least one of the following two statements holds.
\begin{enumerate}[label=(\Alph*), ref=(\Alph*)]
\item \label{item:ind-alice} There is a strategy for malicious Alice for the remaining $n-i$ rounds such that, in any execution whose first $i$ messages equal $v$, honest Bob outputs $(0,0)$ with probability $1$.
\item \label{item:ind-bob} There is a deterministic strategy for malicious Bob for the remaining $n-i$ rounds such that, in any execution whose first $i$ messages equal $v$, the full transcript $m$ at the end of the protocol satisfies $|\mX(m)| = 1$ with probability $1$.
\end{enumerate}
Here we use the third consequence stated in Section~\ref{sec:classical-model}: conditioned on the first $i$ messages being equal to $v$, the messages and the output of the honest player in the remaining rounds are distributed according to the honest conditional distributions, regardless of how the messages of the dishonest player contained in $v$ were generated. In particular, every message the honest player sends after $v$ is honestly possible with probability $1$, so all transcripts reached during the attacks below have positive probability $P(\cdot)>0$, and the guarantees of the inductive statements compose.

For the base case $i=n$, let $m$ be a full transcript with $P(m)>0$, so that $\mX(m) \neq \emptyset$. If $\mX(m)=\sbin$, then honest Bob outputs $(0,0)$ with probability $1$ conditioned on $M=m$ by Lemma~\ref{lem:hiding-erasure}, so~\ref{item:ind-alice} holds (there are no rounds left to play). Otherwise, $\mX(m)=\{b\}$ for some $b \in \sbin$, and~\ref{item:ind-bob} holds trivially.

For the induction step, assume that the claim holds for all transcripts of length $i$ with positive probability. Let $v$ be a transcript of length $i-1$ with $P(v)>0$. First, suppose that the $i$-th message is sent by Alice. If there is an honestly possible message $\bar m$ at $v$ such that~\ref{item:ind-alice} holds for $(v,\bar m)$, then malicious Alice sends $\bar m$ and continues with the corresponding strategy. Honest Bob then outputs $(0,0)$ with probability $1$, so~\ref{item:ind-alice} holds for $v$. Otherwise, by the induction hypothesis,~\ref{item:ind-bob} holds for $(v,\bar m)$ for \emph{every} honestly possible $\bar m$ at $v$. Since honest Alice sends an honestly possible message with probability $1$, malicious Bob can wait for her message $\bar m$ and then follow the deterministic strategy for $(v,\bar m)$. Hence,~\ref{item:ind-bob} holds for $v$, and Bob's strategy is again a deterministic function of the transcript. Second, suppose that the $i$-th message is sent by Bob. The argument is the same with the roles of the two statements exchanged: if~\ref{item:ind-bob} holds for $(v,\bar m)$ for some honestly possible $\bar m$, malicious Bob sends such a message and~\ref{item:ind-bob} holds for $v$. By choosing, say, the lexicographically smallest message, Bob's strategy remains deterministic. Otherwise,~\ref{item:ind-alice} holds for $(v,\bar m)$ for every honestly possible $\bar m$. Since honest Bob sends an honestly possible message with probability $1$, malicious Alice can continue with the corresponding strategy. Thus,~\ref{item:ind-alice} holds for $v$.

For $i=0$, the empty transcript has $P(\varnothing)=1$, and the claim yields the theorem. Statement~\ref{item:ind-alice} for the empty transcript is statement~\ref{item:dichotomy-alice}. Now assume statement~\ref{item:ind-bob} for the empty transcript, and let Alice be honest with input $x \in \sbin$. Since Alice generates her messages honestly, $a_x(v) > 0$ holds for every transcript $v$ produced during the execution. Since all produced transcripts have positive probability, the factorization~\eqref{eq:transcript-factorization} gives $b(m)>0$ and therefore $x \in \mX(m)$ for the full transcript $m$. Together with $|\mX(m)|=1$, this yields $\mX(m) = \{x\}$: the transcript determines Alice's input, and (computationally unbounded) Bob can compute it from $m$ with certainty. His strategy is deterministic and does not use his randomness $R_B$. This proves statement~\ref{item:dichotomy-bob}.

In both cases, the dishonest player only sends messages that are honestly possible at the current transcript, i.e., messages that are consistent with an honest execution of the protocol.
\qed
\end{proof}
Theorem~\ref{thm:classical-dichotomy} implies that in any perfectly correct classical protocol for $\RabinOT{p}{}$ either Alice can guess Bob's output with certainty or Bob can guess Alice's input with probability 1.
\begin{corollary}\label{cor:classical-dichotomy}
Let $0 < p <1$. For every perfectly correct classical protocol for $\RabinOT{p}{}$, it holds that
\begin{equation*}
    \epsA \geq \frac{1-p}{2} \qquad \text{or} \qquad \epsB \geq \min(p,1-p)
\end{equation*}
with respect to Definition~\ref{def:classical-sec-alice-ad-hoc} and Definition~\ref{def:classical-sec-bob-ad-hoc}. Both values are maximal: they correspond to guessing probability $1$ in the respective definition.
\end{corollary}
\begin{proof}
In case~\ref{item:dichotomy-bob} of Theorem~\ref{thm:classical-dichotomy}, Bob guesses Alice's random input $X$ with probability $1$, and Definition~\ref{def:classical-sec-alice-ad-hoc} implies $1 \leq \tfrac{1}{2}(1+p)+\epsA$, i.e., $\epsA \geq \tfrac{1}{2}(1-p)$. In case~\ref{item:dichotomy-alice}, Alice knows that $C=0$ with certainty, so she guesses $C$ with probability $1$, and Definition~\ref{def:classical-sec-bob-ad-hoc} implies $1 \leq \max(p,1-p)+\epsB$, i.e., $\epsB \geq 1-\max(p,1-p)=\min(p,1-p)$.
\qed
\end{proof}

\begin{remark}
The dichotomy is a statement about the \emph{plain model}: the protocol consists only of messages between the two players, has a fixed finite number of rounds, and there is no trusted setup. With a trusted source of public randomness, the dichotomy fails: if a trusted coin decides whether the players run the erasure protocol or the trivial protocol from the proof of Corollary~\ref{cor:separation-curves}, then neither player can cheat with probability $1$, because neither can bias the coin. The semi-honest bounds of Section~\ref{sec:classical-semi-honest}, in contrast, also hold for protocols with a trusted public coin. A semi-honest player follows the protocol, so the trusted coin can be replaced by a coin that one of the players draws from its private randomness and sends to the other player as a message. The resulting protocol is a protocol in the model of Section~\ref{sec:classical-model}, the views of both players are the same as in the protocol with the trusted coin, and Lemmas~\ref{lem:classical-semi-honest-perfect} and~\ref{lem:classical-semi-honest} apply to it.
\end{remark}
\begin{remark}
Quantum protocols are not subject to this dichotomy, not even in the malicious model: for the perfectly correct quantum protocol presented in Section~\ref{sec:tightness} (Protocol~\ref{prot:cks-rabin}), a malicious Bob can guess Alice's input with probability at most $\cos^2(\pi/8) \approx 0.854 < 1$ (shown in~\cite{ABPSW25}, restated as Fact~\ref{fact:abpsw} below) and a malicious Alice can guess $C$ with probability at most $\tfrac{3}{4} < 1$ (Lemma~\ref{lem:sender-bound} below), i.e., $\epsA = \cos^2(\pi/8)-\tfrac{3}{4} \approx 0.104 < \tfrac{1}{4}$ and $\epsB = \tfrac{1}{4} < \tfrac{1}{2}$ for $p=\tfrac{1}{2}$. Together with Theorem~\ref{thm:classical-dichotomy}, this establishes a strict separation between classical and quantum protocols for perfectly correct all-or-nothing oblivious transfer in the malicious model.
\end{remark}

\section{Impossibility of Quantum All-or-nothing-OT}\label{sec:quantum-impossibility}
We derive a quantum impossibility bound from three necessary correctness and security conditions (Condition~\ref{con:secure-rabin-ot}), rather than fixing a full security definition. The bound transfers to any definition implying these conditions. We establish the transfers to guessing-based security in Section~\ref{sec:quantum-rot-prot} and to statistical stand-alone simulation security in Appendix~\ref{app:real-ideal}.
\subsection{Quantum Protocol Model}\label{sec:quantum-model}
In the following, we consider implementations of $\RabinOT{p}{}$ by quantum protocols between two parties, Alice (who holds system A) and Bob (B). Our analysis adopts the standard model of quantum two-party computation \cite{Mayers97, Lo97, LoChau97}: The two parties have access to a noiseless quantum channel. In any round of the protocol, the parties may perform an arbitrary quantum operation on the system in their possession. The use of the quantum channel then corresponds to a party transferring a part of her system to the other party.  We assume that the total number of rounds of the protocol is bounded by some finite number. By padding the protocol with empty rounds, this corresponds to the assumption that the number of rounds is equal in every execution.

There is no trusted setup or external environment: for each fixed classical input $x$, Alice and Bob start with the input register in state $\ket{x}$ and otherwise pure local states, independent of each other. Private randomness, measurements and discarding are specified as local trace-preserving completely positive maps. A coherent implementation replaces each such map $\mathcal E$ by a Stinespring isometry $V$ satisfying $\mathcal E(\rho)=\ptrace{E}{V\rho V^\dagger}$ and retains the private environment $E$~\cite{Stine55}. Subsequent prescribed operations act on the original working registers and leave these additional environment registers untouched. This includes the final operation producing classical protocol outputs. For example, sampling $r$ with probability $P_R(r)$ is implemented as $\sum_r\sqrt{P_R(r)}\ket{r}\ket{r}$, with the first register used in the prescribed computation and the second retained. If both parties use these implementations, their joint state is pure throughout the interaction.

A noiseless classical channel from a message register $M$ to a register
$M'$ of the receiver is the completely dephasing channel
\cite[Section~2.2.3]{Watrous_2018}
\[
  \mathcal C_{M\to M'}(\rho)
  = \sum_x \langle x|\rho|x\rangle
    |x\rangle\langle x|_{M'}.
\]
Equivalently, it has a Stinespring isometry
$|x\rangle_M\mapsto |x\rangle_{M'}|x\rangle_F$, where the
environment $F$ is inaccessible to both parties \cite{Harrow2004}.

\subsection{Purified Adversaries}
Our impossibility result holds even against adversaries that follow the protocol and deviate only passively. We first make this class of adversaries precise.
\begin{definition}[Purified adversary]\label{def:semi-honest}
A \emph{purified} (or \emph{quantum semi-honest}) adversary executes a coherent implementation of their prescribed local strategy as described above, retaining all private purification registers. This includes the operations determining their protocol outputs: they need not measure those outputs before their final processing. If the adversary holds an input, they may choose it arbitrarily: they may prepare any pure state $\ket{\Gamma}_{XE} = \sum_x \gamma_x \ket{x}_X\kron\ket{e_x}_E$ and use the register $X$ in place of their input. At the end of the prescribed interaction they may apply an arbitrary quantum operation, including a measurement, to all registers in their possession. In a guessing experiment, this operation produces their guess and need not also produce their prescribed protocol output.
\end{definition}
This class is the quantum analog of the classical semi-honest adversary of Section~\ref{sec:classical-semi-honest} and coincides in spirit with the quantum honest-but-curious adversaries of~\cite{SSS09}. We also call it the \emph{quantum semi-honest} model and use the two terms interchangeably, preferring \emph{purified} in formal statements and wherever the coherent retention of the protocol outputs is essential. Purification followed by a different terminal measurement is explicitly allowed in~\cite{SSS14}. Purification is the canonical undetectable deviation: the adversary follows the prescribed operations exactly up to Stinespring dilations, and at every protocol round, including the last, it can restore the honest joint state by a local operation (Lemma~\ref{lem:semi-honest-specious} formalizes this as $0$-speciousness in the sense of~\cite{DNS10}). Compared with the classical semi-honest adversary of Section~\ref{sec:classical-semi-honest}, a purified adversary enjoys two additional freedoms: it may choose its input state, and it need not produce its prescribed classical outputs before guessing. The comparison in Section~\ref{sec:separation} is therefore model-asymmetric in the direction that strengthens the separation: the classical bound constrains the weaker classical class, while the quantum witness withstands the stronger quantum one. Whenever we refer to the state of a purified adversary at the end of the protocol, we mean all of her accessible registers \emph{before} the final operation permitted by Definition~\ref{def:semi-honest}. That operation cannot increase trace distance. Honest parties still perform their prescribed measurements. The following compatibility property distinguishes the analytical execution in which both parties purify from the security experiments in which only one party is dishonest.

\begin{lemma}[Compatibility of purification]\label{lem:purification-compatibility}
For a fixed input $x$, let $\ket{\Psi^x}_{A_hE_AB_hE_B}$ be the final state when both parties coherently implement their prescribed strategies, where $A_h,B_h$ are the original working and output registers, and $E_A,E_B$ are the retained environments. Tracing out $E_A$ recovers the execution with honest Alice and purified Bob. Tracing out $E_B$ recovers the execution with purified Alice and honest Bob. These statements hold with any fixed strategy of the other party. In particular, if $P_c$ projects onto honest Bob's output $C=c$ in $B_h$, then
\begin{equation}\label{eq:purification-conditional-compatibility}
 \frac{\ptrs{B_hE_B}\bigl((\id\otimes P_c)\vecstate{\Psi^x}(\id\otimes P_c)\bigr)}{\Pr[C=c]}
\end{equation}
is Alice's conditional state with honest Bob whenever $\Pr[C=c]>0$.
\end{lemma}
\begin{proof}
For each local operation, tracing out its fresh environment recovers the prescribed map by the defining property of its Stinespring dilation. Later prescribed operations do not act on that environment, so the partial trace can be commuted past all subsequent operations, including operations on transferred message registers. Induction over the finite interaction proves the two recovery statements, also for an arbitrary strategy of the other party. The projector $P_c$ acts on the original output registers, so it commutes with tracing out $E_B$. Projecting and normalizing therefore gives~\eqref{eq:purification-conditional-compatibility}.
\qed
\end{proof}

When Bob is purified, conditioning on his prescribed output $C$ means applying the corresponding projective measurement \emph{virtually} to his coherent state. This conditional state is not his unrestricted state in the guessing experiment. By dilating the prescribed output instrument, the outputs $(C,Y)$ can always be represented by commuting computational-basis projectors on output registers retained by purified Bob. The virtually conditioned states do not depend on the choice of coherent implementation: two Stinespring dilations of the same prescribed operation are related by an isometry acting only on the retained environments~\cite{Stine55}, which commutes with the output projectors, so the conditional states of different implementations are related by a fixed isometry and all trace distances between them are unchanged.

\subsection{Classical Communication}\label{sec:classical-communication}
For protocols using classical channels, we extend
Definition~\ref{def:semi-honest} by allowing a purified adversary to retain
a private transcript record of every classical message she sends or
receives. For each such message, she may apply the basis-copying isometry
\[
  |x\rangle_M|0\rangle_T
  \longmapsto |x\rangle_M|x\rangle_T
\]
immediately before submitting an outgoing register to the classical channel, or immediately after receiving an incoming register. The fresh register $T$ is retained until her final processing, even if the prescribed strategy later discards, overwrites, or transmits the message register. Apart from storing these records, she executes a coherent
implementation of her prescribed local strategy. This convention places no restriction on honest protocols, including the quantum states they submit to the classical channel.

Let $\Pi$ be an arbitrary protocol using noiseless quantum and classical communication. Construct a quantum-only protocol $\widehat\Pi$ by replacing each classical transmission with a computational-basis measurement of the message register by the sender, noiseless quantum transmission, and a computational-basis measurement by the receiver. Here each honest measurement is a nonselective measurement: it dephases the message register without retaining an additional outcome register. Writing $\Delta$ for this local dephasing and $\mathcal Q$ for quantum transfer, honest behavior is preserved because
\[
  \Delta_{M'}\circ\mathcal Q_{M\to M'}\circ\Delta_M
  = \mathcal C_{M\to M'}.
\]

For either choice of the purified party, every purified adversary in $\widehat\Pi$ has a corresponding adversary in $\Pi$, under the above extension, with the same final joint state of all registers, including the honest party's input and actual outputs and the adversary's complete view, up to a local isometry on the adversary's registers. In particular, all guessing probabilities and all trace distances between (conditional) states in the security experiments agree. To see this, use the basis-copying isometry as a Stinespring dilation of each added local measurement. If the sender is purified, its purifying register is exactly the permitted outgoing transcript record, while the honest receiver performs the dephasing of the classical channel. If the receiver is purified, the honest sender performs the required dephasing, and the receiver's purifying register is exactly the permitted incoming transcript record. These identities hold on arbitrary inputs entangled with reference registers and therefore extend inductively over the interaction. They preserve arbitrary coherent adversarial inputs and all registers used in the adversary's final processing, including unmeasured protocol-output registers.

Impossibility results established for the plain model therefore also apply to protocols with classical communication under this extension of the adversarial model. This applies equally to protocols with classical communication in the malicious model, where malicious adversaries may retain copies of all classical messages they send or receive.

The explicit protocols of Section~\ref{sec:tightness} and Appendix~\ref{app:theta} send their classical messages over this channel, so these messages are dephased before the other party receives them. Their security analyses let purified adversaries retain the classical messages they send or receive, as permitted by the extension.

\subsection{Security Conditions}
We formulate the conditions used in our impossibility proof in terms of trace distances and denote their parameters by $\delta$, to distinguish them from the guessing-based parameters $\eps$ of the security definitions in Section~\ref{sec:quantum-rot-prot}. The relation between the two levels is established in Lemma~\ref{lem:sec-ad-hoc} and in~\eqref{eq:op-meaning-trace-distance}.
\begin{condition}\label{con:secure-rabin-ot}
We say that a protocol for $\RabinOT{p}{}$ \emph{fulfills Condition~\ref{con:secure-rabin-ot} with parameters $(\deltaC,\deltaA,\deltaB)$} if the following three conditions hold:
\begin{enumerate}[label=(\alph*)]
 \item \label{item:cond-correctness} Correctness: Let both players be honest and Alice have input $x \in \sbin$. Let Bob's output be $(C,Y)$. Then the distribution of the erasure event must be close to the ideal one, i.e., for $x \in \sbin$,
\begin{equation}\label{eq:correctness-marginal}
    \left|\Pr[C=1|X=x]-p\right| \leq \deltaC\;,
\end{equation}
and conditioned on $C=1$ Bob's output $Y$ must be equal to $X$ except with probability $\deltaC$, i.e.,
\begin{equation}\label{eq:correctness-bob}
    \Pr[Y=X]_{\rho^{x,1}_{Y}} \geq 1-\deltaC\;,
\end{equation}
where $\rho^{x,1}_{Y}$ is the state at the end of the protocol conditioned on $C=1$.
\item \label{item:cond-security-alice} Conditional security for Alice: Let honest Alice choose her input $X \in \sbin$ uniformly at random, and let Bob be purified as in Definition~\ref{def:semi-honest}. Let $\rho_B^x$ be his complete coherent final state and $P_c$ the projector for his prescribed receipt output $C=c$. Whenever its denominator is positive, define the virtually conditioned state
\begin{equation}\label{eq:virtual-bob-state}
 \rho_B^{x,c}:=\frac{P_c\rho_B^xP_c}{\tr(P_c\rho_B^x)}\;.
\end{equation}
The required bound, whenever both erasure states are defined, is
\begin{equation}
    \dis(\rho^{0,0}_B,\rho^{1,0}_B) \leq \deltaA\;.
\end{equation}

\item \label{item:cond-security-bob} Security for Bob:
For any purified strategy of Alice (Definition~\ref{def:semi-honest}), it must hold that
\begin{equation}\label{eq:sec-cond-bob}
    \dis(\rho_{A}^0, \rho_{A}^1) \leq \deltaB\;,
\end{equation}
where $\rho_{A}^c$ is Alice's final state conditioned on honest Bob's actual output $C=c$. The requirement applies whenever both conditioning events have positive probability.
\end{enumerate}
\end{condition}
The security conditions quantify over purified adversaries, so they are also necessary for security against malicious adversaries. Their role in the matching direction is delimited in Remark~\ref{rem:scope-tightness}.

\subsection{Security Bound}
Next, we will show that any protocol for $\RabinOT{p}{}$ that fulfills the correctness condition and the security condition for Alice with small parameters can only have limited security for Bob.
\begin{theorem}\label{thm:quantum-impossibility}
Let $0<p<1$ and let $\deltaC \leq \tfrac{1}{2}$ with $\deltaC < \min(p,1-p)$. For any protocol for $\RabinOT{p}{}$ that fulfills Condition~\ref{con:secure-rabin-ot}~\ref{item:cond-correctness} and~\ref{item:cond-security-alice} with parameters $\deltaC$ and $\deltaA$, there is a purified attack by Alice such that
\begin{equation}\label{eq:thm-imposs-fidelity}
    \dis\left(\rho_A^0,\rho_A^1\right) \geq \frac{\sqrt{q_0\, q_1}}{q_0+q_1}\cdot F\left(\rho_B^{0,0},\rho_B^{1,0}\right) - \sqrt{\deltaC(1-\deltaC)}\;,
\end{equation}
where $q_x := \Pr[C=0|X=x]$ and $\rho_B^{x,c}$ are the states of Condition~\ref{con:secure-rabin-ot}~\ref{item:cond-security-alice}. In particular, the protocol can fulfill Condition~\ref{con:secure-rabin-ot}~\ref{item:cond-security-bob} with parameter $\deltaB$ only if
\begin{equation}\label{eq:thm-imposs-general}
    \deltaB \geq \frac{1-\deltaA}{2} - \sqrt{\deltaC(1-\deltaC)} - \frac{\deltaC^2}{2(1-p)^2}\;.
\end{equation}
If the protocol is perfectly correct, i.e., $\deltaC=0$, then
\begin{equation}\label{eq:thm-imposs-perfect}
    \deltaB \geq \frac{1}{2}\cdot F\left(\rho_B^{0,0},\rho_B^{1,0}\right) \geq \frac{1-\deltaA}{2}\;.
\end{equation}
\end{theorem}
\begin{proof}
We use the analytical execution in which both parties purify their prescribed strategies, and represent Bob's prescribed output $C$ by projectors $\{P_0,P_1\}$ on his retained output register. By Lemma~\ref{lem:purification-compatibility}, Bob's marginal for a fixed input is exactly his state with honest Alice, as required by~\eqref{eq:virtual-bob-state}. The same lemma identifies Alice's conditional states with those in the attack against honest Bob. Thus, no irreversible output measurement by dishonest Bob is assumed.

Let $\ket{\psi^{x}_{AB}}$ be the joint state of Alice and Bob after an execution of the purified protocol where Alice's input is fixed to $x \in \sbin$, where $A$ contains all registers held by Alice and $B$ all registers held by Bob. For $c \in \sbin$, let
\begin{equation*}
    q^x_c := \Pr[C=c|X=x]\,, \qquad \ket{\psi^{x,c}_{AB}} := \frac{(\idA \kron P_c)\ket{\psi^x_{AB}}}{\sqrt{q^x_c}}
\end{equation*}
be the probability of Bob's output being $c$ and the corresponding normalized post-measurement state, which is pure. Both conditional states are well-defined because $q^x_1 \geq p-\deltaC > 0$ and $q^x_0 \geq 1-p-\deltaC > 0$ by~\eqref{eq:correctness-marginal} and $\deltaC<\min(p,1-p)$. We abbreviate $q_x := q^x_0$. The marginals $\rho_B^{x,c}=\ptrace{A}{\vecstate{\psi^{x,c}_{AB}}}$ are exactly the states appearing in Condition~\ref{con:secure-rabin-ot}~\ref{item:cond-security-alice}.

Since the protocol fulfills Condition~\ref{con:secure-rabin-ot}~\ref{item:cond-security-alice} with parameter $\deltaA$, it holds that $\dis(\rho_B^{0,0},\rho_B^{1,0}) \leq \deltaA$. The states $\ket{\psi^{0,0}_{AB}}$ and $\ket{\psi^{1,0}_{AB}}$ are purifications of $\rho_B^{0,0}$ and $\rho_B^{1,0}$. Therefore, Uhlmann's theorem guarantees that there exists a unitary $U_A$ acting on Alice's registers such that
\begin{align}\label{eq:uhlmann-choice}
    \bra{\psi^{0,0}_{AB}}(U_A \kron \idB)\ket{\psi^{1,0}_{AB}} = F\left(\rho_B^{0,0}, \rho_B^{1,0}\right) =: F_0\;,
\end{align}
where we absorbed a global phase into $U_A$ so that the overlap is real and non-negative. By~\eqref{ineq:fidelity-distance}, we have $F_0 \geq 1-\deltaA$.

We consider the following attack of Alice, which is purified in the sense of Definition~\ref{def:semi-honest}: Alice prepares the state $\frac{1}{\sqrt{2}}\left(\ket{00}_{XX'} + \ket{11}_{XX'}\right)$ and executes the purified protocol with the register $X$ in place of her input. After the protocol has terminated, she applies the controlled unitary $\vecstate{0}_{X'}\kron \idA + \vecstate{1}_{X'}\kron U_A$, then a Hadamard transform on $X'$, and finally measures $X'$ in the computational basis. She uses the outcome $m \in \sbin$ as her guess for $C$.

Since all of Alice's protocol operations are controlled by her input register $X$, which is part of $A$, and Bob never acts on $X$, the joint state at the end of the protocol is $\frac{1}{\sqrt{2}}\sum_{x\in\sbin}\ket{x}_{X'}\kron\ket{\psi^{x}_{AB}}$. Conditioned on Bob's output being $c$, the normalized state is
\begin{equation*}
    \ket{\Phi^c} = \frac{1}{\sqrt{q^0_c+q^1_c}}\left(\sqrt{q^0_c}\,\ket{0}_{X'}\kron\ket{\psi^{0,c}_{AB}}+\sqrt{q^1_c}\,\ket{1}_{X'}\kron\ket{\psi^{1,c}_{AB}}\right)\;.
\end{equation*}
We now calculate the probability of the measurement outcome $m=0$ for a state of the form $a\ket{0}_{X'}\kron\ket{u}+b\ket{1}_{X'}\kron\ket{v}$ with $a,b \geq 0$ and $a^2+b^2=1$. Applying the controlled unitary $\vecstate{0}_{X'}\kron \idA + \vecstate{1}_{X'}\kron U_A$ results in the state
\begin{equation*}
    a\ket{0}_{X'}\kron\ket{u}+b\ket{1}_{X'}\kron\ket{v'}\;, \qquad \text{where } \ket{v'}:=(U_A\kron\idB)\ket{v}\;.
\end{equation*}
Applying the Hadamard transform to $X'$ yields
\begin{multline*}
    \frac{a}{\sqrt{2}}\left(\ket{0}+\ket{1}\right)_{X'}\kron\ket{u}+\frac{b}{\sqrt{2}}\left(\ket{0}-\ket{1}\right)_{X'}\kron\ket{v'}\\
    = \frac{1}{\sqrt{2}}\ket{0}_{X'}\kron\left(a\ket{u}+b\ket{v'}\right)+\frac{1}{\sqrt{2}}\ket{1}_{X'}\kron\left(a\ket{u}-b\ket{v'}\right)\;.
\end{multline*}
Measuring $X'$ in the computational basis therefore yields the outcome $m=0$ with probability
\begin{equation*}
\begin{aligned}
    \frac{1}{2}\norm{a\ket{u}+b\ket{v'}}^2 &= \frac{1}{2}\left(a^2+b^2+2ab\cdot\mathrm{Re}\braket{u}{v'}\right)\\
    &= \frac{1}{2}\left(1+2ab\cdot\mathrm{Re}\bra{u}(U_A\kron\idB)\ket{v}\right)\;.
\end{aligned}
\end{equation*}
Applied to $\ket{\Phi^c}$, i.e., with $a=\sqrt{q_c^0/(q_c^0+q_c^1)}$, $b=\sqrt{q_c^1/(q_c^0+q_c^1)}$, $\ket{u}=\ket{\psi^{0,c}_{AB}}$ and $\ket{v}=\ket{\psi^{1,c}_{AB}}$, this gives
\begin{equation}\label{eq:prob-outcome-conditional}
   \Pr[m=0|C=c] = \frac{1}{2}\left(1+\frac{2\sqrt{q^0_c q^1_c}}{q^0_c+q^1_c}\cdot\mathrm{Re}\bra{\psi^{0,c}_{AB}}(U_A\kron\idB)\ket{\psi^{1,c}_{AB}}\right)\;.
\end{equation}

For $c=0$, equation~\eqref{eq:uhlmann-choice} yields
\begin{equation}\label{eq:prob-c0}
   \Pr[m=0|C=0] = \frac{1}{2}+\frac{\sqrt{q_0\, q_1}}{q_0+q_1}\cdot F_0\;.
\end{equation}

For $c=1$, we first bound the overlap. The correctness condition~\eqref{eq:correctness-bob} implies that there exists a measurement on $B$ that outputs $x$ with probability at least $1-\deltaC$ given the state $\rho_B^{x,1}$. By~\eqref{eq:op-meaning-trace-distance}, this implies
\begin{equation}
   \dis\left(\rho^{0,1}_{B},\rho^{1,1}_{B}\right)\geq 1-2\deltaC\;.
\end{equation}
Since $U_A \kron \idB$ does not change the marginal state on $B$ and taking the partial trace cannot increase the trace distance, we obtain
\begin{align}\label{eq:lower-bound-trace-distance}
   \dis\left(\ket{\psi^{0,1}_{AB}},(U_A \kron \idB)\ket{\psi^{1,1}_{AB}}\right) \geq \dis\left(\rho^{0,1}_{B},\rho^{1,1}_{B}\right)\geq 1-2\deltaC\;.
\end{align}
From the equivalence of trace distance and fidelity for pure states~\eqref{eq:trace-distance-fidelity-pure-states} and $\deltaC \leq \tfrac{1}{2}$, it follows that
\begin{align}\label{eq:overlap-c1}
    \left|\bra{\psi^{0,1}_{AB}}(U_A\kron\idB)\ket{\psi^{1,1}_{AB}}\right| \leq \sqrt{1-(1-2\deltaC)^2} = 2\sqrt{\deltaC(1-\deltaC)}\;.
\end{align}
Together with $2\sqrt{q^0_1 q^1_1} \leq q^0_1+q^1_1$ and~\eqref{eq:prob-outcome-conditional}, this gives
\begin{equation}\label{eq:prob-c1}
   \Pr[m=0|C=1] \leq \frac{1}{2}+\sqrt{\deltaC(1-\deltaC)}\;.
\end{equation}

The measurement producing $m$ acts only on registers held by Alice. Therefore, the difference of the conditional probabilities~\eqref{eq:prob-c0} and~\eqref{eq:prob-c1} is a lower bound on the trace distance of Alice's states conditioned on Bob's output,
\begin{equation}
\begin{aligned}
    \dis\left(\rho_A^{0},\rho_A^{1}\right)&\geq \Pr[m=0|C=0]-\Pr[m=0|C=1]\\
    &\geq \frac{\sqrt{q_0\, q_1}}{q_0+q_1}\cdot F_0-\sqrt{\deltaC(1-\deltaC)}\;,
\end{aligned}
\end{equation}
which proves~\eqref{eq:thm-imposs-fidelity}.

To obtain~\eqref{eq:thm-imposs-general}, note that the correctness condition~\eqref{eq:correctness-marginal} implies $q_x \in [1-p-\deltaC,\,1-p+\deltaC]$ for $x \in \sbin$, an interval of positive reals because $\deltaC<1-p$. On this interval, the ratio of the geometric and the arithmetic mean of $q_0$ and $q_1$ is minimized when the two values lie at opposite endpoints, so
\begin{equation}\label{eq:gm-am-bound}
    \frac{\sqrt{q_0\, q_1}}{q_0+q_1} \geq \frac{\sqrt{(1-p)^2-\deltaC^2}}{2(1-p)} = \frac{1}{2}\sqrt{1-\left(\frac{\deltaC}{1-p}\right)^2} \geq \frac{1}{2}-\frac{\deltaC^2}{2(1-p)^2}\;.
\end{equation}
Together with $F_0 \geq 1-\deltaA$, $F_0 \leq 1$ and the fact that Condition~\ref{con:secure-rabin-ot}~\ref{item:cond-security-bob} requires $\deltaB \geq \dis(\rho_A^0,\rho_A^1)$ for the attack above, this implies~\eqref{eq:thm-imposs-general}.

If $\deltaC=0$, then $q_0=q_1=1-p$ and the prefactor in~\eqref{eq:thm-imposs-fidelity} is exactly $\tfrac{1}{2}$, which yields~\eqref{eq:thm-imposs-perfect}.
\qed
\end{proof}
\begin{remark}
The attack in the proof of Theorem~\ref{thm:quantum-impossibility} is purified: Alice follows the protocol with a purified random input and applies a local operation to her own registers only after the protocol has terminated. The bound therefore already holds in the purified model and, a fortiori, against malicious adversaries.
\end{remark}
\begin{remark}\label{rem:comparison-bounds}
It is instructive to compare Theorem~\ref{thm:quantum-impossibility} with the two closest known impossibility results. Salvail, Schaffner and Sot\'akov\'a~\cite{SSS09,SSS14} show that in any \emph{strictly correct} quantum implementation of $\RabinOT{1/2}{}$, a purified adversary necessarily holds at least $h\left(\tfrac{1}{4}\right)-\tfrac{1}{2} \approx 0.311$ bits of information about the other player's data \emph{in excess of} what the ideal outputs already provide, where $h$ denotes the binary entropy function. Their strict correctness assumption additionally restricts residual workspace information. Their bound is entropic and comes without a matching protocol. Andersson et al.~\cite{ABPSW25} prove, via Kitaev's lower bound for strong coin flipping, that in the \emph{malicious} model every quantum protocol for $\RabinOT{1/2}{}$ has a multiplicative cheating advantage of at least $\tfrac{2}{3}(\sqrt{7}-1) \approx 1.097$. In our notation, every perfectly correct protocol must fulfill
\begin{equation*}
    \epsA \geq \tfrac{1}{4}\left(2\sqrt{7}-5\right) \approx 0.073 \qquad \text{or} \qquad \epsB \geq \tfrac{1}{6}\left(2\sqrt{7}-5\right) \approx 0.049
\end{equation*}
against malicious adversaries. This bound holds only in the malicious model, and the optimal malicious trade-off remains open~\cite{ABPSW25}. Theorem~\ref{thm:malicious-receipt-product} in Appendix~\ref{app:malicious-guessing} sharpens it by applying the underlying semidefinite duality directly to the receipt event rather than through a coin-flipping reduction: $(\tfrac12+\epsB)(\tfrac14+\epsA)\geq\tfrac14$, so that $\epsA\geq\tfrac14(\sqrt7-2)\approx0.161$ or $\epsB\geq\tfrac16(\sqrt7-2)\approx0.108$; Corollary~\ref{cor:malicious-product} relates this product bound to the results of this section. Theorem~\ref{thm:quantum-impossibility}, in contrast, bounds an additive trade-off between all three parameters, holds already in the purified model and degrades explicitly with the correctness error. For perfectly correct protocols at $p=\tfrac12$, its conditional trace-distance formulation is attained with equality against purified senders (Section~\ref{sec:tightness}). The metrics, adversarial classes and correctness assumptions differ; Remark~\ref{rem:scope-tightness} delimits the scope of the equality result.
\end{remark}

\subsection{Implications for Guessing-Based Security Definitions}\label{sec:quantum-rot-prot}
We now transfer the bound to guessing-based security~\cite{CKS13,ABPSW25}. The receiver tries to guess the sender's input $X$, and the sender tries to guess the receipt event $C$. Their advantages are measured above the ideal baselines $\tfrac12(1+p)$ and $\max(p,1-p)$, respectively.
\begin{definition}[Correctness]\label{def:quantum-correctness}
We call a protocol $\RabinOT{p}{}$ $\epsC$-correct if in any execution where both players are honest and Alice has input $x \in \sbin$, the output $(C,Y)$ of Bob is $\epsC$-close to the ideal distribution $Q_{CY|X=x}$ of Definition~\ref{def:classical-correctness}.
\end{definition}
\begin{definition}[Security for Alice]\label{def:sec-alice-ad-hoc}
Let honest Alice choose a uniformly random input $X \in \sbin$. We call a protocol $\epsA$-secure for Alice if for any strategy of dishonest Bob, the probability of Bob to guess $X$ by a measurement on his registers at the end of the protocol is at most $\tfrac{1}{2}(1+p)+\epsA$.
\end{definition}
\begin{definition}[Security for Bob]\label{def:sec-bob-ad-hoc}
Let honest Bob have output $(C,Y)$. We call a protocol $\epsB$-secure for Bob if for all strategies of a dishonest Alice the probability that Alice can guess $C$ from her state is at most $\max(p,1-p)+\epsB$.
\end{definition}
These definitions relate to the necessary conditions as follows. Correctness and security for Alice translate directly into Condition~\ref{con:secure-rabin-ot}~\ref{item:cond-correctness} and~\ref{item:cond-security-alice}, with an explicit conversion of the parameters. This is the content of Lemma~\ref{lem:sec-ad-hoc}. Condition~\ref{con:secure-rabin-ot}~\ref{item:cond-security-bob}, in contrast, does not need to be invoked at all: the attack constructed in the proof of Theorem~\ref{thm:quantum-impossibility} ends with a measurement whose outcome Alice converts into a guess for $C$, so the theorem directly lower-bounds her guessing advantage and hence the parameter $\epsB$ of Definition~\ref{def:sec-bob-ad-hoc}. Combining the two steps yields an impossibility bound that refers only to the definitions of this section (Corollary~\ref{cor:def-level-impossibility}).
\begin{lemma}\label{lem:sec-ad-hoc}
Let $\epsC < \min(p,1-p)$ and let a protocol be an implementation of $\RabinOT{p}{}$ that is $\epsC$-correct according to Definition~\ref{def:quantum-correctness} and $\epsA$-secure for Alice according to Definition~\ref{def:sec-alice-ad-hoc}. Then the protocol fulfills Condition~\ref{con:secure-rabin-ot}~\ref{item:cond-correctness} and~\ref{item:cond-security-alice} with parameters
\begin{equation*}
    \deltaC = \frac{\epsC}{p-\epsC} \qquad \text{and} \qquad \deltaA=\frac{2\epsA+7\epsC}{1-p-\epsC}\;.
\end{equation*}
Moreover, the marginal condition~\eqref{eq:correctness-marginal} already holds with parameter value $\epsC$, and the statement remains valid if Definition~\ref{def:sec-alice-ad-hoc} is restricted to purified Bob.
\end{lemma}
\begin{proof}
We first consider the correctness condition. Let both players be honest and let Alice have input $x \in \sbin$. By Definition~\ref{def:quantum-correctness}, the distribution of $(C,Y)$ has statistical distance at most $\epsC$ from the ideal distribution $P_{C'Y'|X=x}$. Since the statistical distance bounds the deviation of the probability of every event, this implies
\begin{equation*}
    \left|\Pr[C=1|X=x]-p\right| \leq \epsC \quad \text{and} \quad \Pr[Y \neq x \wedge C=1|X=x] \leq \epsC\;,
\end{equation*}
so~\eqref{eq:correctness-marginal} holds with $\epsC \leq \deltaC$. Since $\Pr[C=1|X=x]\geq p-\epsC>0$, the second inequality gives
\begin{equation*}
    \Pr[Y \neq x \mid C=1, X=x] \leq \frac{\epsC}{p-\epsC} = \deltaC\;,
\end{equation*}
which is~\eqref{eq:correctness-bob} with $\deltaC$.

Next, we consider the conditional security condition for Alice. Let Alice be honest with uniformly random input $X$, and let Bob retain his full coherent final state. For the following particular guessing strategy, Bob first measures the prescribed receipt register $C$ virtually, giving
\begin{equation*}
    \rho_{XBC}=\sum_{x,c\in\sbin}P_{XC}(x,c)\vecstate{x}\kron\rho_{B}^{x,c}\kron \vecstate{c}
\end{equation*}
where $B$ retains all remaining registers, including the coherent prescribed output registers. If $C=1$, Bob performs the prescribed measurement producing $Y$ and guesses $Y$. If $C=0$, he applies the optimal measurement to guess $X$ from his virtually conditioned state. The prescribed output statistics agree with the honest execution, so correctness implies $\Pr[Y=X \wedge C=1] \geq p-\epsC$ and $P_C(0) \geq 1-p-\epsC$. This is one allowed final guessing operation. We do not claim that every optimal guessing operation first measures $C$. Let $g_0$ denote the optimal guessing probability from
\begin{equation*}
    \rho_{XB|C=0}=\sum_{x\in\sbin}P_{X|C=0}(x)\vecstate{x}\kron\rho_{B}^{x,0}\;.
\end{equation*}
Since the protocol is $\epsA$-secure for Alice, this strategy succeeds with probability at most $\tfrac{1}{2}(1+p)+\epsA$, and we obtain
\begin{equation*}
    (p - \epsC) + P_C(0)\cdot g_0 \leq \tfrac{1}{2}(1+p)+\epsA\,,
\end{equation*}
that is
\begin{equation*}
   \qquad g_0 \leq \frac{(1-p)/2+\epsA+\epsC}{P_C(0)} \leq \frac{(1-p)/2+\epsA+\epsC}{1-p-\epsC}=:p_0\;.
\end{equation*}
The state $\rho_{XB|C=0}$ is not of the form required by~\eqref{eq:op-meaning-trace-distance} because $X$ is not exactly uniform given $C=0$. Let $Q_{XC}$ be the ideal joint distribution, i.e., $Q_{XC}(x,0)=\tfrac{1-p}{2}$ and $Q_{XC}(x,1)=\tfrac{p}{2}$ for $x \in \sbin$. Correctness implies $\dis(P_{XC},Q_{XC})\leq \epsC$, so Lemma~\ref{lem:upper-bound-conditional-distance} yields $\dis(P_{X|C=0},Q_{X|C=0})\leq 2\epsC/P_C(0) \leq 2\epsC/(1-p-\epsC)$, where $Q_{X|C=0}$ is the uniform distribution. By~\eqref{eq:appl-tpcpm-tracedistance},
\begin{equation*}
    \dis\left(\rho_{XB|C=0}, \sum_{x\in\sbin}\tfrac{1}{2}\vecstate{x}\kron\rho_{B}^{x,0}\right) \leq \frac{2\epsC}{1-p-\epsC}\;.
\end{equation*}
Since the success probability of any fixed guessing measurement changes by at most the trace distance of the states, $X$ can be guessed from the state $\sum_{x}\tfrac{1}{2}\vecstate{x}\kron\rho_{B}^{x,0}$ with probability at most $p_0+2\epsC/(1-p-\epsC)$. By~\eqref{eq:op-meaning-trace-distance}, the optimal guessing probability for this state is $\tfrac{1}{2}\left(1+\dis\left(\rho_{B}^{0,0},\rho_{B}^{1,0}\right)\right)$, and we conclude
\begin{equation*}
    \dis(\rho^{0,0}_B,\rho^{1,0}_B) \leq 2p_0+\frac{4\epsC}{1-p-\epsC}-1=\frac{2\epsA+7\epsC}{1-p-\epsC}\;.
\end{equation*}
All adversarial behaviour used in this proof is purified, which proves the last claim.
\qed
\end{proof}
Combining Lemma~\ref{lem:sec-ad-hoc} with the attack of Theorem~\ref{thm:quantum-impossibility}, we obtain an impossibility bound that refers only to the guessing-based security definitions.
\begin{corollary}\label{cor:def-level-impossibility}
Let $3\epsC < p$ and $\epsC<1-p$. Every protocol for $\RabinOT{p}{}$ that is $\epsC$-correct, $\epsA$-secure for Alice and $\epsB$-secure for Bob according to Definition~\ref{def:quantum-correctness}, Definition~\ref{def:sec-alice-ad-hoc} and Definition~\ref{def:sec-bob-ad-hoc} must fulfill
\begin{equation}\label{eq:def-level-bound}
\begin{aligned}
    \epsB &\geq \frac{1}{2}+(1-p-\epsC)\left(\frac{1}{2}-\frac{\epsC^2}{2(1-p)^2}\right)\left(1-\deltaA\right)\\
    &\quad {}- (p+\epsC)\sqrt{\deltaC(1-\deltaC)} - \max(p,1-p)\;,
\end{aligned}
\end{equation}
where $\deltaA$ and $\deltaC$ are defined as in Lemma~\ref{lem:sec-ad-hoc}. In particular, every perfectly correct protocol must fulfill
\begin{equation}\label{eq:def-level-bound-perfect}
    \epsA + \epsB \geq \frac{1}{2}+\frac{1-p}{2}-\max(p,1-p)\;,
\end{equation}
which reads $\epsA+\epsB\geq\tfrac{1}{4}$ for $p=\tfrac{1}{2}$. The bounds hold even if Definition~\ref{def:sec-alice-ad-hoc} and Definition~\ref{def:sec-bob-ad-hoc} are restricted to purified adversaries. No matching operational trade-off curve is asserted.
\end{corollary}
\begin{proof}
By Lemma~\ref{lem:sec-ad-hoc}, the protocol fulfills Condition~\ref{con:secure-rabin-ot}~\ref{item:cond-correctness} and~\ref{item:cond-security-alice} with $\deltaC$ and $\deltaA$, and the marginal condition~\eqref{eq:correctness-marginal} holds with $\epsC$. Note that $3\epsC<p$ implies $\deltaC \leq \tfrac{1}{2}$. Consider the purified attack from the proof of Theorem~\ref{thm:quantum-impossibility}, where the unitary $U_A$ is chosen as in~\eqref{eq:uhlmann-choice} so that $F_0 \geq 1-\deltaA$, and let Alice guess $C=0$ if her measurement outcome is $m=0$ and $C=1$ otherwise. Since the attack is indistinguishable from honest behaviour for Bob, the distribution of his output satisfies $P_C(0) \geq 1-p-\epsC$ and $P_C(1)\leq p+\epsC$, and the bound~\eqref{eq:gm-am-bound} holds with $\epsC$ in place of $\deltaC$. Note that the standing hypothesis $\deltaC<\min(p,1-p)$ of Theorem~\ref{thm:quantum-impossibility} is not invoked: it served only to make the conditional states well-defined, which here follows from the marginal bound with $\epsC$, since $3\epsC<p$ and $\epsC<1-p$ imply $\epsC<\min(p,1-p)$. Therefore, by~\eqref{eq:prob-c0} and~\eqref{eq:prob-c1}, Alice guesses $C$ correctly with probability
\begin{align*}
    &P_C(0)\Pr[m=0|C=0]+P_C(1)\Pr[m=1|C=1]\\
    &\quad\geq P_C(0)\left(\frac{1}{2}+\left(\frac{1}{2}-\frac{\epsC^2}{2(1-p)^2}\right)F_0\right)\\
    &\qquad {}+P_C(1)\left(\frac{1}{2}-\sqrt{\deltaC(1-\deltaC)}\right)\\
    &\quad\geq \frac{1}{2}+(1-p-\epsC)\left(\frac{1}{2}-\frac{\epsC^2}{2(1-p)^2}\right)(1-\deltaA)\\
    &\qquad {}-(p+\epsC)\sqrt{\deltaC(1-\deltaC)}\;.
\end{align*}
Since the protocol is $\epsB$-secure for Bob, this probability is at most $\max(p,1-p)+\epsB$, which proves~\eqref{eq:def-level-bound}. For a perfectly correct protocol, $\epsC=\deltaC=0$, $\deltaA=2\epsA/(1-p)$ and $P_C(0)=1-p$, so~\eqref{eq:def-level-bound} becomes
\begin{equation*}
\begin{aligned}
    \epsB &\geq \frac{1}{2}+\frac{1-p}{2}\left(1-\frac{2\epsA}{1-p}\right)-\max(p,1-p)\\
    &= \frac{1}{2}+\frac{1-p}{2}-\epsA-\max(p,1-p)\;,
\end{aligned}
\end{equation*}
which is~\eqref{eq:def-level-bound-perfect}. Both the particular guessing operation in Lemma~\ref{lem:sec-ad-hoc} and the attacking Alice above are permitted by Definition~\ref{def:semi-honest}, so the bounds hold for the purified restrictions of the definitions.
\qed
\end{proof}
\begin{remark}
For $\epsC=0$, the bound~\eqref{eq:def-level-bound-perfect} becomes trivial for $p \geq \tfrac{2}{3}$. This is a property of the guessing-based Definition~\ref{def:sec-bob-ad-hoc}: if $p$ is far from $\tfrac{1}{2}$, the trivial guess of the more likely value of $C$ is already close to optimal, and the advantage of the attack over this baseline vanishes. The trace-distance formulation in Condition~\ref{con:secure-rabin-ot}~\ref{item:cond-security-bob} does not suffer from this effect, which is why Theorem~\ref{thm:quantum-impossibility} is stated in terms of it.
\end{remark}
\subsection{The Endpoint of Perfect Sender Privacy}\label{sec:purified-endpoint}
Zero receiver guessing advantage requires that there is no final measurement for the receiver that beats the ideal success probability $\tfrac12(1+p)$. Unlike the conditional requirement $\deltaA=0$, this constrains the receiver's full coherent state. Under perfect correctness, it allows a dishonest sender to learn the actual receipt event as we show next.

\begin{theorem}[Perfect sender privacy in the purified model]\label{thm:purified-endpoint}
Let $0<p<1$ and let a protocol for $\RabinOT{p}{}$ be perfectly correct according to Definition~\ref{def:quantum-correctness}. Suppose that every purified receiver guesses honest Alice's uniformly random input with probability at most $\tfrac12(1+p)$, i.e., Definition~\ref{def:sec-alice-ad-hoc} holds with $\epsA=0$ against purified receivers. For each fixed input $x\in\sbin$, there is a purified strategy of Alice and a final measurement that guesses honest Bob's actual output $C$ with probability $1$. Consequently, security for Bob against purified adversaries requires $\epsB\geq 1-\max(p,1-p)=\min(p,1-p)$, the maximal guessing advantage.
\end{theorem}
\begin{proof}
Fix coherent implementations of both prescribed strategies, and write $\ket{\Psi^x}_{AB}$ for their final joint pure state on input $x$, with all private purification registers included in $A$ and $B$. By Lemma~\ref{lem:purification-compatibility}, the marginal
\[
 \rho_B^x:=\ptrace{A}{\vecstate{\Psi^x}}
\]
is the state of this purified receiver against honest Alice. The optimal measurement distinguishing the two equally likely inputs guesses correctly with probability $\tfrac12\bigl(1+\dis(\rho_B^0,\rho_B^1)\bigr)$ by~\eqref{eq:op-meaning-trace-distance}, so the assumption $\epsA=0$ gives
\begin{equation}\label{eq:endpoint-distance-upper}
 \dis(\rho_B^0,\rho_B^1)\leq p\;.
\end{equation}

Let $P_{c,y}$ be the commuting projectors representing Bob's prescribed classical output $(C,Y)=(c,y)$ on his coherent output registers, and set $P_E:=P_{0,0}+P_{0,1}$, $P_{R,0}:=P_{1,0}$ and $P_{R,1}:=P_{1,1}$. These are orthogonal and sum to the identity. Perfect correctness implies
\begin{equation}\label{eq:endpoint-correctness-support}
 \tr(P_E\rho_B^x)=1-p,\qquad \tr(P_{R,x}\rho_B^x)=p,
 \qquad P_{R,1-x}\rho_B^x=\rho_B^xP_{R,1-x}=0\;,
\end{equation}
where the operator equality follows from positivity and the zero probability of an incorrect receipt outcome.

Set $\Delta:=\rho_B^0-\rho_B^1$ and $H:=P_{R,0}-P_{R,1}$. Since $-\id\preceq H\preceq\id$, it holds that
\[
\bigl|\operatorname{tr}(H\Delta)\bigr|\leq \|\Delta\|_1\;.
\]
This inequality, \eqref{eq:endpoint-correctness-support} and~\eqref{eq:endpoint-distance-upper} give
\[
 2p=\tr(H\Delta)\leq\norm{\Delta}_1
   =2\dis(\rho_B^0,\rho_B^1)\leq2p\;.
\]
Thus, equality holds. Write the positive and negative parts of $\Delta$ as $\Delta_+$ and $\Delta_-$, so that $\Delta=\Delta_+-\Delta_-$ and $\norm{\Delta}_1=\tr\Delta_++\tr\Delta_-$. Then
\begin{equation}\label{eq:endpoint-norm-equality}
 0=\norm{\Delta}_1-\tr(H\Delta)
  =\tr\bigl((\id-H)\Delta_+\bigr)
   +\tr\bigl((\id+H)\Delta_-\bigr)\;.
\end{equation}
Both terms are nonnegative. A zero trace product of two positive operators forces the support of one into the kernel of the other. Since $\ker(\id-H)$ is the range of $P_{R,0}$ and $\ker(\id+H)$ is the range of $P_{R,1}$, equation~\eqref{eq:endpoint-norm-equality} implies
\[
 P_E\Delta=\Delta P_E=0\;.
\]
From \eqref{eq:endpoint-correctness-support} we know that $\rho_B^{1-x}P_{R,x}=0$, which implies that $P_E\Delta P_{R,x}=P_E\rho_B^xP_{R,x}$. This gives
\begin{equation}\label{eq:endpoint-no-coherence}
 P_E\rho_B^xP_{R,x}=0=P_{R,x}\rho_B^xP_E\;.
\end{equation}
Thus, the individual states, not merely their difference, have no coherence between receipt and erasure.

Fix either input $x$. By~\eqref{eq:endpoint-no-coherence}, an eigenbasis of $\rho_B^x$ can be chosen separately in the erasure and receipt sectors. The Schmidt decomposition of its actual purification $\ket{\Psi^x}_{AB}$ can therefore be written as
\begin{equation}\label{eq:endpoint-schmidt}
 \ket{\Psi^x}_{AB}
 =\sum_i\sqrt{\lambda_i}\ket{a_i}_A\ket{e_i}_B
  +\sum_j\sqrt{\mu_j}\ket{b_j}_A\ket{r_j}_B,
\end{equation}
where $\ket{e_i}$ lies in the erasure sector, $\ket{r_j}$ lies in the receipt sector, and all of the displayed vectors $\ket{a_i},\ket{b_j}$ are mutually orthonormal. The two groups have total weights $1-p$ and $p$, both positive since $0<p<1$. Alice's normalized conditional states are, therefore, supported on orthogonal subspaces and have trace distance $1$.

Alice's attack is to use this fixed input $x$, purify her prescribed local operations, and finally measure the two orthogonal supports in~\eqref{eq:endpoint-schmidt} to guess $C$. Lemma~\ref{lem:purification-compatibility} identifies these conditional states with those against honest Bob, who actually measures his output. Her guess is therefore correct with probability $1$. This is an allowed purified attack and yields $\epsB\geq1-\max(p,1-p)=\min(p,1-p)$.
\qed
\end{proof}
\begin{remark}
The endpoint is attained for every $p$ by the classical protocol in which Alice sends $x$ with probability $p$ and an erasure symbol otherwise. It has $\epsA=0$ against purified receivers, while Alice retains a record of the receipt event and has $\epsB=\min(p,1-p)$. The theorem determines this endpoint only and does not establish a quantitative trade-off for positive $\epsA$.
\end{remark}

The bounds of this section hold against purified adversaries. For perfectly correct protocols at $p=\tfrac12$, Appendix~\ref{app:malicious-guessing} proves a product bound on the two guessing probabilities against malicious adversaries for any finite number of messages (Theorem~\ref{thm:malicious-receipt-product}). Section~\ref{sec:separation} relates this result to the bounds above.

\section{Tightness of the Conditional Trace-Distance Bound}\label{sec:tightness}
We prove tightness of Theorem~\ref{thm:quantum-impossibility} for perfectly correct protocols at $p=\tfrac12$, in the following precise sense.
\begin{remark}[Scope of the tightness results]\label{rem:scope-tightness}
Tightness concerns the necessary conditions of Condition~\ref{con:secure-rabin-ot}, which alone do not constitute a security definition. Three restrictions matter. First, the receiver states are the \emph{virtually conditioned} states of~\eqref{eq:virtual-bob-state}. Measuring the receipt flag and conditioning on erasure may remove coherence that another measurement could exploit to guess the input. Thus, input-independence in the erasure branch does not bound guessing on the full coherent state. Proposition~\ref{prop:purified-attack} gives an explicit example. Second, the sender-side bounds quantify over \emph{purified} strategies. Malicious senders can exceed them by selecting a branch in the mixtures of Corollary~\ref{cor:tightness-tradeoff}. For the boundary protocol of Theorem~\ref{thm:pi2-tightness}, they can reach conditional distance $\sqrt3/2$. Third, tightness is established only at perfect correctness and $p=\tfrac12$. In this regime, no stronger trade-off between the same conditional measures holds against purified adversaries. Stronger bounds on guessing security must exploit information beyond these measures or allow deviations beyond purification. The former direction can remain within the purified model.
\end{remark}
The witness is the protocol of~\cite{ABPSW25} built on the states of Chailloux, Kerenidis and Sikora~\cite{CKS13} (CKS), restated in our naming convention: our sender Alice is their Bob, our receiver Bob is their Alice, and their honest assertion bit equals $1-C$. Honest Bob uses a two-outcome measurement and never aborts, so $C$ remains defined when Alice is malicious. The sender-side security of the protocol is proved internally below (Lemma~\ref{lem:sender-bound}). For the receiver side we import the following bound, their Lemma~1.5, and use it without proof. Appendix~\ref{app:translation} verifies that the security experiments of~\cite{ABPSW25} agree with Definitions~\ref{def:sec-alice-ad-hoc} and~\ref{def:sec-bob-ad-hoc} under the stated translation.
\begin{fact}[{\cite[Lemma~1.5]{ABPSW25}}]\label{fact:abpsw}
In Protocol~\ref{prot:cks-rabin}, a malicious receiver guesses the sender's uniformly random input with probability at most $\cos^2(\pi/8) = \tfrac{1}{2}+\tfrac{\sqrt{2}}{4} \approx 0.854$. The value is attained.
\end{fact}
We prove the conditional trace-distance statements below. Section~\ref{sec:specious} then presents a fully purified receiver attaining the malicious guessing optimum. Its interaction is also $0$-specious. A second protocol attaining the conditional bound, with a simpler honest implementation, appears in Appendix~\ref{app:theta} (Theorem~\ref{thm:pi2-tightness}).

For $a \in \sbin$, define the two-qutrit states 
\[\ket{\phi_a}:=\tfrac{1}{\sqrt{2}}\left(\ket{aa}+\ket{22}\right)\,,\qquad \ket{\psi_a^{\pm}}:=\tfrac{1}{\sqrt{2}}\left(\ket{aa}\pm\ket{22}\right)\]
and, for $x_0,x_1 \in \sbin$, the unitary $U_{x_0,x_1} := \diag\left((-1)^{x_0},(-1)^{x_1},1\right)$.
\begin{prot}{$\RabinOT{1/2}{}$~\cite{ABPSW25}}\label{prot:cks-rabin}
\begin{enumerate}
\item Bob chooses $a \in \sbin$ uniformly at random, prepares the state $\ket{\phi_a}$, keeps the first qutrit and sends the second qutrit to Alice.
\item Alice chooses $z,t \in \sbin$ uniformly at random and sets $(x_0,x_1):=(x,z)$ if $t=0$ and $(x_0,x_1):=(z,x)$ if $t=1$, where $x$ is her input. She applies $U_{x_0,x_1}$ to the received qutrit and sends it back to Bob, together with $t$.
\item Bob performs the two-outcome measurement $\{\Pi_a:=\vecstate{\psi_a^+},\, \id-\Pi_a\}$ on the two qutrits and sets $k:=0$ for the outcome $\Pi_a$ and $k:=1$ otherwise. If $a=t$, he outputs $(1,k)$. Otherwise, he outputs $(0,0)$.
\end{enumerate}
\end{prot}
If both players are honest, the state of the two qutrits before Bob's measurement is $\tfrac{1}{\sqrt{2}}((-1)^{x_a}\ket{aa}+\ket{22})=\ket{\psi_a^{(-1)^{x_a}}}$, and since $\ket{\psi_a^-}$ is orthogonal to $\ket{\psi_a^+}$, his measurement yields $k=x_a$ with certainty. If $a=t$, then $x_a=x$ and Bob outputs $(1,x)$. Since $a$ and $t$ are uniform and independent, $\Pr[C=1]=\tfrac{1}{2}$. The protocol is therefore perfectly correct, i.e., $\epsC=0$.

The sender-side security of the protocol has a short self-contained proof, because Bob sends only a single message and his output $C$ is a function of $a$ and $t$ alone.
\begin{lemma}[Malicious sender bound]\label{lem:sender-bound}
In Protocol~\ref{prot:cks-rabin}, for every strategy of a dishonest Alice, the probability of guessing honest Bob's output $C$ is at most $\tfrac34$, i.e., $\epsB\leq\tfrac14$ in the malicious model. A computational-basis measurement of the received qutrit attains this value.
\end{lemma}
\begin{proof}
Honest Bob keeps the first qutrit of $\ket{\phi_a}$ and sends the second, whose marginal is $\rho_a=\tfrac12\bigl(\vecstate{a}+\vecstate{2}\bigr)$. He sends no further message, and his output is $C=[a=t]$, where $t$ is the classical bit in Alice's reply. Alice's complete view at the end of the protocol is therefore generated from the received qutrit by local operations that do not depend on $a$: her final state is $\Lambda(\rho_a)$ for a fixed trace-preserving completely positive map $\Lambda$, and we may assume that her view contains $t$. Guessing $C=[a=t]$ from a view containing $t$ is equivalent to guessing $a$: from a guess $c'$ for $C$ she can output $a':=t$ if $c'=1$ and $a':=1-t$ otherwise, and conversely, with $\Pr[c'=C]=\Pr[a'=a]$. By~\eqref{eq:op-meaning-trace-distance} and because trace-preserving completely positive maps cannot increase the trace distance,
\begin{equation*}
    \Pr[a'=a] \leq \tfrac12\left(1+\dis\bigl(\Lambda(\rho_0),\Lambda(\rho_1)\bigr)\right) \leq \tfrac12\left(1+\dis(\rho_0,\rho_1)\right) = \tfrac12\left(1+\tfrac12\right)=\tfrac34\;,
\end{equation*}
since $\rho_0-\rho_1=\tfrac12\left(\vecstate{0}-\vecstate{1}\right)$ has trace norm $1$. For attainability, Alice measures the received qutrit in the computational basis: the outcome is $a$ with probability $\tfrac12$, in which case she knows $a$, and $2$ with probability $\tfrac12$, in which case she guesses uniformly, giving $\tfrac12+\tfrac12\cdot\tfrac12=\tfrac34$.
\qed
\end{proof}
The same argument bounds the sender-side security of the protocol family in Appendix~\ref{app:theta}, where Alice receives the pure state $\ket{\phi_a}$ itself; see~\eqref{eq:theta-epsB}.

In the following, we denote by $\Delta_X$ the pinching in the computational basis of a register $X$, i.e., $\Delta_X(\rho) := \sum_{x\in\sbin} P_x\rho P_x$ where $P_x := \vecstate{x}_X\kron\id$. We will use the following special case of the \emph{pinching inequality}~\cite{Hayashi02}, for which we give a short direct proof. Let $Z_X:=P_0-P_1$. Writing $\rho = (P_0+P_1)\,\rho\,(P_0+P_1)$ and expanding both terms, the off-diagonal blocks cancel and we obtain the identity
\begin{equation*}
    \frac{1}{2}\left(\rho + Z_X \rho Z_X\right) = P_0\rho P_0 + P_1 \rho P_1 = \Delta_X(\rho)\;.
\end{equation*}
Since $Z_X$ is unitary and Hermitian, $Z_X \rho Z_X = Z_X \rho Z_X^{\dagger} \succeq 0$, and therefore
\begin{equation}\label{eq:pinching}
    \Delta_X(\rho) = \frac{\rho}{2} + \frac{1}{2} Z_X \rho Z_X \succeq \frac{\rho}{2}\;.
\end{equation}

\begin{theorem}\label{thm:tightness}
Protocol~\ref{prot:cks-rabin} is a perfectly correct protocol for $\RabinOT{1/2}{}$ with the following two properties.
\begin{enumerate}[label=(\roman*)]
\item \label{item:tight-eps-a} If Bob is purified, then his virtually conditioned states for $C=0$ do not depend on Alice's input, i.e., $\rho_B^{0,0} = \rho_B^{1,0}$. In particular, the protocol fulfills Condition~\ref{con:secure-rabin-ot}~\ref{item:cond-security-alice} with $\deltaA=0$.
\item \label{item:tight-eps-b} For every purified Alice, it holds that
\[\dis\left(\rho_A^0,\rho_A^1\right) = \frac{1}{2}\;.\]
\end{enumerate}
Therefore, the conditional trace-distance bound of Theorem~\ref{thm:quantum-impossibility} is attained with equality: the protocol fulfills Condition~\ref{con:secure-rabin-ot}~\ref{item:cond-security-bob}, which quantifies over purified senders, with $\deltaB = \tfrac{1}{2} = \tfrac{1}{2}\left(1-\deltaA\right)$ (see Remark~\ref{rem:scope-tightness} for the scope of this statement). In terms of the guessing-based Definition~\ref{def:sec-bob-ad-hoc}, this value corresponds to $\epsB = \tfrac{1}{2}\deltaB = \tfrac{1}{4}$ for $p=\tfrac{1}{2}$ by~\eqref{eq:op-meaning-trace-distance}; see Theorem~\ref{thm:separation-semi-honest}.
\end{theorem}
\begin{proof}
Correctness was shown above. 

We first prove~\ref{item:tight-eps-a}. A purified Bob prepares $\tfrac{1}{\sqrt{2}}\sum_{a\in\sbin}\ket{a}_R\kron\ket{\phi_a}$ and keeps the register $R$. The virtual receipt measurement acts on $R$ relative to the received message $t$: $C=1$ corresponds to the projector $\vecstate{t}_R$ and $C=0$ to $\vecstate{1-t}_R$. Let Alice be honest with input $x$ and randomness $z,t$. Conditioned on $C=0$, the register $R$ collapses to $\ket{1-t}$ and the two qutrits are in the state $\tfrac{1}{\sqrt{2}}\left((-1)^{x_{1-t}}\ket{(1-t)(1-t)}+\ket{22}\right)$ with $x_{1-t}=z$. Averaging over Alice's uniform randomness $z$ yields, for both values of $t$,
\begin{equation*}
    \rho_B^{x,0} = \vecstate{1-t}_R \kron \frac{1}{2}\left(\vecstate{(1-t)(1-t)} + \vecstate{22}\right)\;,
\end{equation*}
which is independent of $x$. A purified Bob may additionally keep the classical message $t$ and replace his measurement $\{\Pi_a,\id-\Pi_a\}$ by a Stinespring dilation. Since $t$ is uniform and independent of $x$ and the dilation is, for each value of $t$, a fixed isometry that does not depend on $x$, the resulting states remain independent of $x$. Hence, the virtual states satisfy $\rho_B^{0,0}=\rho_B^{1,0}$ and $\dis(\rho_B^{0,0},\rho_B^{1,0})=0$. This does not assert that Bob has actually performed the receipt measurement before choosing his final guessing operation.

Next, we prove~\ref{item:tight-eps-b}. A purified Alice prepares an arbitrary input state $\ket{\Gamma}_{XE}=\sum_{x\in\sbin}\gamma_x\ket{x}_X\kron\ket{e_x}_E$, where $E$ is an ancilla of arbitrary dimension, purifies her randomness $z$ as $\ket{\Phi^+}_{ZZ'}:=\tfrac{1}{\sqrt{2}}\sum_{z\in\sbin}\ket{zz}_{ZZ'}$. She samples $t$ uniformly and sends it as a classical message. Since $\ket{\psi_a^+}$ and $\ket{\psi_a^-}$ are orthogonal, Bob's measurement acts on the register that controls the phase $(-1)^{x_a}$ exactly like a measurement in the computational basis. Concretely, for fixed values of $a$ and $t$, the joint state before Bob's measurement is
\begin{equation*}
    \begin{cases}
        \;\sum_{x\in\sbin}\gamma_x\ket{x}_X\kron\ket{e_x}_E\kron\ket{\Phi^+}_{ZZ'}\kron\ket{\psi_a^{(-1)^{x}}} & \text{if } a=t\;,\\[1ex]
        \;\ket{\Gamma}_{XE}\kron\tfrac{1}{\sqrt{2}}\sum_{z\in\sbin}\ket{zz}_{ZZ'}\kron\ket{\psi_a^{(-1)^{z}}} & \text{if } a\neq t\;.
    \end{cases}
\end{equation*}
In the case $a=t$, Bob's outcome is $k=x$ and the register $X$ is dephased. In the case $a \neq t$, his outcome is $k=z$ and the register $Z$ is dephased. In both cases the state is supported on the span of $\ket{\psi_a^+}$ and $\ket{\psi_a^-}$, on which the two-outcome measurement acts exactly like the projective measurement $\{\vecstate{\psi_a^+},\vecstate{\psi_a^-}\}$. Since $C=[a=t]$ is determined by the uniform and independent values $a$ and $t$, we have $\Pr[C=0]=\tfrac{1}{2}$ independently of Alice's registers, and tracing out Bob's systems yields Alice's conditional states
\begin{equation*}
    \rho_A^1 = \Delta_X\left(\vecstate{\Gamma}\right)\kron\vecstate{\Phi^+}_{ZZ'}\,, \qquad 
    \rho_A^0 = \vecstate{\Gamma}\kron\chi_{ZZ'}\,,
\end{equation*}
where $\chi:=\tfrac{1}{2}\left(\vecstate{00}+\vecstate{11}\right)=\Delta_Z(\vecstate{\Phi^+})$. Let $P:=\vecstate{\Phi^+}$ and $Q:=\vecstate{\Phi^-}$ with $\ket{\Phi^-}:=\tfrac{1}{\sqrt{2}}(\ket{00}-\ket{11})$, so that $\chi = \tfrac{1}{2}(P+Q)$. Then
\begin{equation*}
    \rho_A^0-\rho_A^1 = \left(\frac{\vecstate{\Gamma}}{2} - \Delta_X\left(\vecstate{\Gamma}\right)\right)\kron P + \frac{\vecstate{\Gamma}}{2}\kron Q\;.
\end{equation*}
The two terms have orthogonal supports, so their trace norms add. By the pinching inequality~\eqref{eq:pinching}, the operator $\Delta_X(\vecstate{\Gamma})-\tfrac{1}{2}\vecstate{\Gamma}$ is positive semi-definite, and therefore its trace norm equals its trace, which is $\tfrac{1}{2}$. Thus,
\begin{equation*}
\begin{aligned}
    \dis\left(\rho_A^0,\rho_A^1\right) &= \frac{1}{2}\left(\norm{\Delta_X\left(\vecstate{\Gamma}\right)-\frac{\vecstate{\Gamma}}{2}}_1 + \norm{\frac{\vecstate{\Gamma}}{2}}_1\right)\\
    &= \frac{1}{2}\left(\frac{1}{2}+\frac{1}{2}\right)=\frac{1}{2}
\end{aligned}
\end{equation*}
for every input state $\ket{\Gamma}_{XE}$, which proves~\ref{item:tight-eps-b}.

Finally, by~\ref{item:tight-eps-a} and the perfect correctness, Theorem~\ref{thm:quantum-impossibility} (equation~\eqref{eq:thm-imposs-perfect} with $F(\rho_B^{0,0},\rho_B^{1,0})=1$) shows that $\dis(\rho_A^0,\rho_A^1)\geq\tfrac{1}{2}$ for the purified attack used in its proof, which matches~\ref{item:tight-eps-b}.
\qed
\end{proof}
\begin{remark}
The purified attack of Theorem~\ref{thm:quantum-impossibility} on Protocol~\ref{prot:cks-rabin} guesses $C$ correctly with probability $\tfrac{1}{2}\bigl(1+\dis(\rho_A^0,\rho_A^1)\bigr)=\tfrac{3}{4}$. This coincides with the optimal cheating probability $\tfrac{3}{4}$ of a \emph{malicious} sender (Lemma~\ref{lem:sender-bound}): for this protocol, the generic purification attack is already optimal among all malicious attacks on the receiver's privacy. Note that the Uhlmann unitary $U_A$ in the attack is not trivial even though $F(\rho_B^{0,0},\rho_B^{1,0})=1$: the conditional joint states satisfy $\ket{\psi^{1,0}_{AB}} = (\sigma_X \kron \id)\ket{\psi^{0,0}_{AB}}$, where $\sigma_X$ denotes the bit flip on Alice's input register, so $U_A=\sigma_X$.
\end{remark}
The protocol above attains the bound~\eqref{eq:thm-imposs-perfect} at the point $\deltaA=0$. By mixing it with a trivial protocol, the entire conditional trade-off curve can be attained.
\begin{corollary}\label{cor:tightness-tradeoff}
For every $\deltaA \in [0,1]$ and $\lambda:=1-\deltaA$, there exists a perfectly correct protocol for $\RabinOT{1/2}{}$ that fulfills Condition~\ref{con:secure-rabin-ot}~\ref{item:cond-security-alice} with $\dis(\rho_B^{0,0},\rho_B^{1,0})=\deltaA$ and satisfies $\dis(\rho_A^0,\rho_A^1) = \tfrac{1}{2}(1-\deltaA)$ for every purified Alice. The bound~\eqref{eq:thm-imposs-perfect} is therefore tight, within the purified class over which Condition~\ref{con:secure-rabin-ot} quantifies, for every value of $\deltaA$.
\end{corollary}
\begin{proof}
Consider the trivial protocol $\mathcal{P}'$: Alice sends the state $\ket{x}$ of a qubit to Bob. Bob chooses $c\in\sbin$ uniformly at random. If $c=1$, he measures the qubit in the computational basis and outputs $(1,Y)$ where $Y$ is the outcome. Otherwise, he outputs $(0,0)$. The protocol $\mathcal{P}'$ is perfectly correct. A purified Bob keeps the qubit and a purification of $c$. Conditioned on $C=0$ his state contains $\ket{x}$, so $\dis(\rho_B^{0,0},\rho_B^{1,0})=1$. On the other hand, Bob's output $C$ is independent of Alice's registers and, for every purified Alice with input state $\ket{\Gamma}_{XE}$, her conditional state equals $\Delta_X(\vecstate{\Gamma})$ for both values of $C$: if $c=1$ Bob measures the qubit, and if $c=0$ the qubit is traced out, which has the same effect on Alice's state. Thus, $\dis(\rho_A^0,\rho_A^1)=0$.

Now define the protocol $\mathcal{M}_\lambda$: Alice announces a bit $f$ with $\Pr[f=0]=\lambda$. If $f=0$, the players execute Protocol~\ref{prot:cks-rabin}, and if $f=1$, they execute $\mathcal{P}'$. Since $f$ is sent over the classical channel, it is dephased, and the resulting states are cq-states with classical $f$ known to both players. In both subprotocols $\Pr[C=0]=\tfrac{1}{2}$, so conditioning on $C$ does not change the distribution of $f$. By Lemma~\ref{lem:cq-trace-distance} and Theorem~\ref{thm:tightness},
\begin{align*}
    \dis\left(\rho_B^{0,0},\rho_B^{1,0}\right) &= \lambda \cdot 0 + (1-\lambda)\cdot 1 = 1-\lambda = \deltaA\;,\\
    \dis\left(\rho_A^{0},\rho_A^{1}\right) &= \lambda \cdot \tfrac{1}{2} + (1-\lambda)\cdot 0 = \tfrac{1}{2}\left(1-\deltaA\right)
\end{align*}
for every purified Alice.
\qed
\end{proof}
A malicious Alice can exceed the mixture's conditional bound by always announcing $f=0$, reaching distance $\tfrac12>\tfrac12(1-\deltaA)$ whenever $\deltaA>0$. The sender-side bound is therefore specific to purified senders.

\subsection{Purified and Specious Receiver Attacks}\label{sec:specious}
The conditional equality above does not bound the guessing probability on Bob's full coherent state. First, we relate purified strategies to specious adversaries~\cite{DNS10}. Then we show that purification alone already attains the malicious receiver optimum for Protocol~\ref{prot:cks-rabin}.

\begin{definition}[Specious adversary~\cite{DNS10}]\label{def:specious}
For an $n$-round protocol, let $\rho_i(\tilde{\mA},\rho_{\mathrm{in}})$ be the joint state of both players and an inaccessible reference after round $i$ with adversary $\tilde{\mA}$, and let $\rho_i(\mA,\rho_{\mathrm{in}})$ be the honest state on the same input. The adversary is $\eps$-specious if there are local quantum operations $\mT_1,\ldots,\mT_n$, mapping its registers to the honest registers, such that for every joint input state and every round,
\begin{equation}\label{eq:specious}
 \dis\Bigl((\mT_i\otimes\id)\rho_i(\tilde{\mA},\rho_{\mathrm{in}}),\rho_i(\mA,\rho_{\mathrm{in}})\Bigr)\leq\eps\;.
\end{equation}
The requirement includes the final prescribed operation.
\end{definition}
Requiring recoverability only at the last step defines an \emph{ultimately} $\eps$-specious adversary~\cite{BaBr15}. We require recoverability at every step. In our guessing experiments, an arbitrary measurement is applied to the complete final view of a specious interaction. This tests the information in that view: the post-measurement state need not remain specious or retain the prescribed output. Privacy of the quantum view implies privacy under every such measurement by contractivity of trace distance. Final-view privacy against purified adversaries is also considered in~\cite{BaBr15}.

The Rushing Lemma of~\cite[Appendix~D, Lemma~D.1, full version]{DNS10} concerns protocols correctly evaluating a \emph{unitary} on arbitrary quantum inputs, including reference correlations. Our correctness condition fixes classical OT output statistics. Thus, the lemma's conclusion of input-independent extra workspace does not apply.

Speciousness is defined in~\cite{DNS10} for protocols whose inputs are \emph{quantum} registers: the input state $\rho_{\mathrm{in}}$ ranges over all joint states of the two input registers and an inaccessible reference, and the adversary is compared with the honest strategy on the \emph{same} supplied input. We embed our protocols into this formalism by modelling each classical input as a quantum register whose prescribed strategy measures it in the computational basis as its first operation. This is the standard embedding of a protocol with classical inputs, and correctness is only required for computational-basis input states. The coherent implementation of this input measurement is the computational-basis copy $\ket{x}\mapsto\ket{x}\ket{x}_C$, whose retained register $C$ is orthogonal for distinct inputs. Under this embedding, the input preparation permitted by Definition~\ref{def:semi-honest} factors into an input choice and a local operation of the adversary: $\ket{\Gamma}_{XE}=W\ket{\gamma}$ for the supplied input state $\ket{\gamma}:=\sum_x\gamma_x\ket{x}$ and the map $W:=\sum_x\vecstate{x}_X\kron\ket{e_x}_E$, which is an isometry for \emph{every} choice of the vectors $\ket{e_x}$, orthogonal or not, because the orthogonality is carried by the factor $\vecstate{x}_X$. The adversary applies $W$ to the input register before the coherent input measurement. $W$ is her own processing and is not an implementation of that measurement. Selecting the input $\ket{\gamma}$ is a property of the experiment, not a deviation of the strategy: the guessing experiments let the dishonest party choose her input, and the speciousness requirement quantifies over all supplied inputs in any case. Replacing an \emph{externally fixed} input by a different state is not covered and is in general not specious. None of our attacks does so.

\begin{lemma}\label{lem:semi-honest-specious}
Under this embedding, every purified strategy, including the preparation $W$, is $0$-specious at every protocol round, including its final prescribed operation.
\end{lemma}
\begin{proof}
At each round, the recovery map is the partial trace over all registers the purified strategy retains beyond the honest ones: the register $E$ attached by $W$, the copy $C$, and the fresh environments of the dilated prescribed operations. Tracing $E$ and $C$ implements the prescribed input measurement exactly: on the component $c_{xx'}\ket{x}\bra{x'}_X$ of any joint input state, these registers carry $\ket{e_x}\bra{e_{x'}}_E\kron\ket{x}\bra{x'}_C$, and the partial trace yields the factor $\braket{e_{x'}}{e_x}\cdot\delta_{xx'}=\delta_{xx'}$ for every joint input state including the reference. The orthogonality of the copy, not of the vectors $\ket{e_x}$, eliminates the off-diagonal terms. Tracing each fresh environment recovers the corresponding prescribed map by the Stinespring recovery property, and these partial traces commute past all later prescribed operations as in Lemma~\ref{lem:purification-compatibility}, whose induction does not use the input state. The traced state therefore equals the honest joint state at every round. The transcript records permitted for classical channels (Section~\ref{sec:classical-communication}) are recovered in the same way: once the channel has dephased a message, its record is classically correlated with the transmitted symbol and uncorrelated with everything else, so tracing it out restores the honest joint state.
\qed
\end{proof}
The interaction in the attack of Theorem~\ref{thm:quantum-impossibility} is such a purified strategy run on the input state $\ket{+}=\tfrac1{\sqrt2}(\ket0+\ket1)$. Its coherent input measurement produces the entangled input preparation used in the proof. Its final view is therefore that of a $0$-specious strategy, and the theorem's guessing measurement tests the information in this view. For the matching protocol, the following receiver attack shows why conditional tightness does not imply operational tightness.

\begin{proposition}[Purified receiver attack]\label{prop:purified-attack}\label{prop:specious-attack}
In Protocol~\ref{prot:cks-rabin}, a fully purified receiver guesses honest Alice's uniformly random input with probability
\[
 \frac12\left(1+\frac1{\sqrt2}\right)=\cos^2(\pi/8).
\]
This is the optimal guessing probability obtained by measuring the final view of a purified, $0$-specious or malicious receiver. In particular, the protocol's operational receiver advantage in all three classes is $\epsA=(\sqrt2-1)/4$, rather than $0$.
\end{proposition}
\begin{proof}
Bob prepares the honest coherent state $\ket{\Omega}:=\tfrac1{\sqrt2}\sum_a\ket{a}_R\ket{\phi_a}_{Q_1Q_2}$, keeps $RQ_1$, and sends $Q_2$ to Alice. He implements his prescribed decoding and output computations coherently and retains all their registers. The associated isometries are independent of Alice's input, so a final guessing measurement can be transported through them without changing distinguishability. We may therefore calculate his state before those isometries, without performing the receipt measurement.

Define the orthonormal vectors
\[
 \ket{s_0}:=\ket{0}_R\ket{00},\quad
 \ket{s_1}:=\ket{1}_R\ket{11},\quad
 \ket{s_2}:=\tfrac1{\sqrt2}(\ket0_R+\ket1_R)\ket{22}.
\]
For the public message $t=0$, Alice's operation leaves Bob in
\[
 \tfrac{(-1)^x}{2}\ket{s_0}+\tfrac{(-1)^z}{2}\ket{s_1}+\tfrac1{\sqrt2}\ket{s_2}.
\]
Averaging over honest Alice's uniform $z$, his normalized conditional state is
\begin{equation}\label{eq:purified-receiver-matrix}
 \rho_{B|t=0}^{x}=\begin{pmatrix}
 \tfrac14&0&\tfrac{(-1)^x}{2\sqrt2}\\
 0&\tfrac14&0\\
 \tfrac{(-1)^x}{2\sqrt2}&0&\tfrac12
 \end{pmatrix}.
\end{equation}
The difference for $x=0$ and $x=1$ has eigenvalues $1/\sqrt2,0,-1/\sqrt2$. Hence, its trace distance is $1/\sqrt2$. For $t=1$ the roles of $s_0$ and $s_1$ are exchanged, giving the same distance. Since $t$ is uniform, classical and known to Bob, his full input states satisfy $\dis(\rho_B^0,\rho_B^1)=1/\sqrt2$. Equation~\eqref{eq:op-meaning-trace-distance} gives the asserted guessing probability. The interaction producing this final view is purified and therefore $0$-specious by Lemma~\ref{lem:semi-honest-specious}. The malicious upper bound in Fact~\ref{fact:abpsw} applies to both smaller classes, proving optimality in all three.
\qed
\end{proof}

\begin{remark}\label{rem:specious-reconciliation}
The explicit specious preparation $\ket\chi=\tfrac12\ket{00}+\tfrac12\ket{11}+\tfrac1{\sqrt2}\ket{22}$ is locally isometric to the coherent honest preparation: the isometry on its retained qutrit defined by $T\ket0=\ket0_R\ket0$, $T\ket1=\ket1_R\ket1$, and $T\ket2=\ket+_R\ket2$ satisfies
\begin{equation}\label{eq:specious-recovery}
 (T\otimes\id)\ket\chi=\ket\Omega.
\end{equation}
The isometry commutes with Alice's operations, so the coherent preparations have the same distinguishability. Measuring Bob's receipt flag reduces the input trace distance to $\tfrac12$ and the guessing probability to $\tfrac34$, illustrating the distinction in Remark~\ref{rem:scope-tightness}.
\end{remark}

\section{Separation Between Classical and Quantum Protocols}\label{sec:separation}
We now combine the results of the previous sections into an explicit separation between classical and quantum protocols for all-or-nothing oblivious transfer. Throughout this section, we consider perfectly correct protocols for $\RabinOT{1/2}{}$, and $\epsA$ and $\epsB$ denote the smallest values such that the protocol is $\epsA$-secure for Alice and $\epsB$-secure for Bob according to the guessing-based definitions, i.e., Definition~\ref{def:sec-alice-ad-hoc} and Definition~\ref{def:sec-bob-ad-hoc} for quantum protocols and Definition~\ref{def:classical-sec-alice-ad-hoc} and Definition~\ref{def:classical-sec-bob-ad-hoc} for classical protocols.

\begin{theorem}[Separation: semi-honest classical versus purified quantum adversaries]\label{thm:separation-semi-honest}
\begin{enumerate}[label=(\roman*)]
\item \label{item:sep-sh-classical} Every perfectly correct classical protocol for $\RabinOT{1/2}{}$ fulfills $2\epsA+\epsB\geq\tfrac12$, even against classical semi-honest adversaries.
\item \label{item:sep-sh-quantum} Protocol~\ref{prot:cks-rabin} is perfectly correct and achieves $\epsA=(\sqrt2-1)/4$ and $\epsB=\tfrac14$ against purified adversaries. Hence, $2\epsA+\epsB=(2\sqrt2-1)/4<\tfrac12$.
\end{enumerate}
\end{theorem}
\begin{proof}
The classical statement is Lemma~\ref{lem:classical-semi-honest-perfect}. Proposition~\ref{prop:purified-attack} gives the quantum receiver advantage exactly. For every purified Alice, Theorem~\ref{thm:tightness}(ii) gives conditional state distance $\tfrac12$. Honest Bob's $C$ is uniform, so her optimal guessing probability is $\tfrac12(1+\tfrac12)=\tfrac34$. Thus, $\epsB=\tfrac14$. The stated strict inequality follows.
\qed
\end{proof}

\begin{corollary}[Sharp classical trade-off]\label{cor:separation-curves}
For every $\epsA\in[0,\tfrac14]$, a perfectly correct classical protocol for $\RabinOT{1/2}{}$ attains $\epsB=\tfrac12-2\epsA$ against classical semi-honest adversaries. No smaller $\epsB$ is attainable for the same $\epsA$.
\end{corollary}
\begin{proof}
In the erasure protocol, Alice samples $d$ uniformly, sends $(d,x)$ if $d=1$ and $(d,0)$ otherwise, and Bob outputs accordingly. Its advantages are $(0,\tfrac12)$. In the trivial protocol, Alice sends $x$ and Bob independently samples $C$, giving advantages $(\tfrac14,0)$. Let Alice honestly sample and announce a public branch bit that selects the trivial protocol with probability $\lambda$. Both branches are perfectly correct with the same receipt probability, and both players know the branch, so optimal guessing probabilities average. The resulting advantages are $\epsA=\lambda/4$ and $\epsB=(1-\lambda)/2$. The lower bound is Theorem~\ref{thm:separation-semi-honest}(i).
\qed
\end{proof}

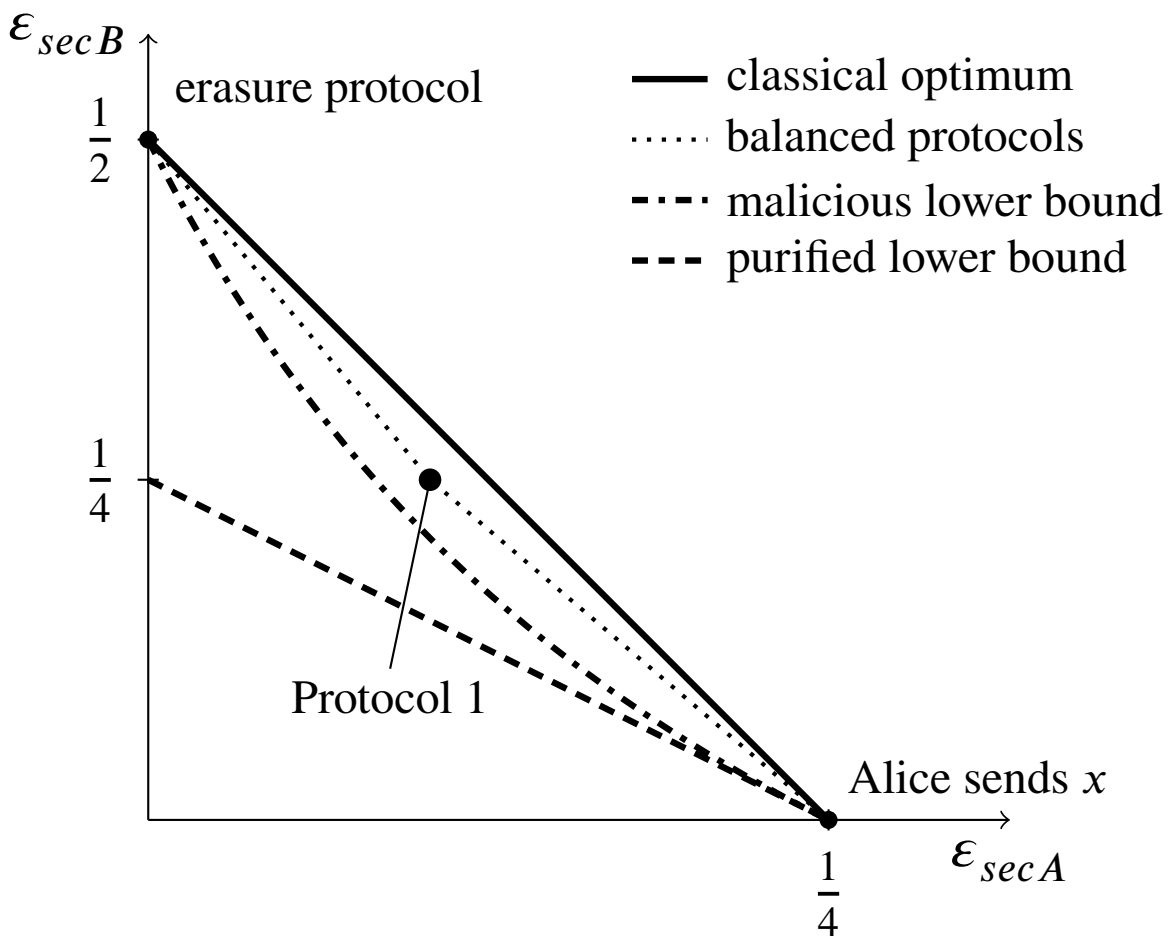
\begin{figure}[t]
\centering
\begin{tikzpicture}
\draw[->] (0,0) -- (5.7,0) node[below] {$\epsA$};
\draw[->] (0,0) -- (0,5.2) node[left] {$\epsB$};
\draw (4.5,0.07) -- (4.5,-0.07) node[below] {$\tfrac14$};
\draw (0.07,2.25) -- (-0.07,2.25) node[left] {$\tfrac14$};
\draw (0.07,4.5) -- (-0.07,4.5) node[left] {$\tfrac12$};
\draw[very thick] (0,4.5) -- (4.5,0);
\draw[very thick,densely dashed] (0,2.25) -- (4.5,0);
\draw[very thick,dash dot] plot[domain=0:0.25,samples=80] ({18*\x},{9*(1/(1+4*\x)-0.5)});
\draw[thick,dotted] (0,4.5) -- ({4.5*(sqrt(2)-1)},2.25) -- (4.5,0);
\draw[very thick] (3.2,4.9) -- (3.7,4.9) node[right,inner sep=3pt] {\small classical optimum};
\draw[thick,dotted] (3.2,4.5) -- (3.7,4.5) node[right,inner sep=3pt] {\small balanced protocols};
\draw[very thick,dash dot] (3.2,4.1) -- (3.7,4.1) node[right,inner sep=3pt] {\small malicious lower bound};
\draw[very thick,densely dashed] (3.2,3.7) -- (3.7,3.7) node[right,inner sep=3pt] {\small purified lower bound};
\node[circle,fill,inner sep=1.5pt] at ({4.5*(sqrt(2)-1)},2.25) {};
\draw[thin] ({4.5*(sqrt(2)-1)},2.25) -- (1.6,1.0) node[below,inner sep=2pt] {\small Protocol~\ref{prot:cks-rabin}};
\node[circle,fill,inner sep=1.2pt] at (0,4.5) {};
\node[anchor=south west,inner sep=2pt] at (0.1,4.6) {\small erasure protocol};
\node[circle,fill,inner sep=1.2pt] at (4.5,0) {};
\node[anchor=south west,inner sep=2pt] at (4.55,0.1) {\small Alice sends $x$};
\end{tikzpicture}
\caption{Guessing advantages at perfect correctness and $p=\tfrac12$. The solid line $2\epsA+\epsB=\tfrac12$ is the sharp classical semi-honest bound. In the malicious model, perfectly correct classical protocols satisfy $\epsA=\tfrac14$ or $\epsB=\tfrac12$ (Corollary~\ref{cor:classical-dichotomy}): one party cheats with certainty, and of the solid line only its two endpoints remain attainable. The dashed line $\epsA+\epsB=\tfrac14$ is a quantum lower bound against purified adversaries, not a claimed achievable bound. The dash-dotted curve $(\tfrac12+\epsB)(\tfrac14+\epsA)=\tfrac14$ is the product bound of Corollary~\ref{cor:malicious-product}, which holds against malicious adversaries for any finite number of messages; it connects the two classical endpoints and lies between the other two lines. Protocol~\ref{prot:cks-rabin} attains $((\sqrt2-1)/4,\tfrac14)$, strictly below the classical line. The dotted curve interpolates the witness with the two classical endpoint protocols by balancing (Corollary~\ref{cor:advantage-curve}). Its interior lies strictly below the classical line. Theorem~\ref{thm:purified-endpoint} additionally fixes the purified endpoint at $(0,\tfrac12)$.}
\label{fig:tradeoff}
\end{figure}

Figure~\ref{fig:tradeoff} compares the quantum witness with the operational lower bound. In both separation theorems, the upper bound on the witness's $\epsA$ is the imported Fact~\ref{fact:abpsw}. All other ingredients are proved internally. The separation is robust to classical correctness error: the bound $2\epsA+\epsB\geq\tfrac12-5\epsC$ remains larger than the witness value $(2\sqrt2-1)/4$ whenever
\[
 \epsC<\frac{3-2\sqrt2}{20}\approx0.00858.
\]

\begin{theorem}[Separation in the malicious model]\label{thm:separation-malicious}
\begin{enumerate}[label=(\roman*)]
\item \label{item:sep-mal-classical} For every perfectly correct classical protocol for $\RabinOT{1/2}{}$, it holds that $\epsA \geq \tfrac{1}{4}$ or $\epsB \geq \tfrac{1}{2}$. These are the maximal possible values: one of the two players can guess the other player's secret with probability $1$.
\item \label{item:sep-mal-quantum} Protocol~\ref{prot:cks-rabin} achieves
\begin{equation*}
    \epsA=\cos^2(\pi/8)-\tfrac{3}{4}=\tfrac{\sqrt{2}-1}{4}\approx 0.104 \qquad \text{and} \qquad \epsB=\tfrac{1}{4}
\end{equation*}
against malicious adversaries. In particular, $\epsA < \tfrac{1}{4}$ and $\epsB < \tfrac{1}{2}$.
\end{enumerate}
\end{theorem}
\begin{proof}
Statement~\ref{item:sep-mal-classical} is Corollary~\ref{cor:classical-dichotomy} for $p=\tfrac{1}{2}$, together with Theorem~\ref{thm:classical-dichotomy}, which shows that the corresponding player guesses with probability $1$. For statement~\ref{item:sep-mal-quantum}, a malicious receiver guesses the sender's bit with probability at most $\cos^2(\pi/8)$ (Fact~\ref{fact:abpsw}), attained already by a purified receiver (Proposition~\ref{prop:purified-attack}), and a malicious sender guesses $C$ with probability at most $\tfrac{3}{4}$ (Lemma~\ref{lem:sender-bound}), attained already by the purified attack (see the remark after Theorem~\ref{thm:tightness}). Translated into our definitions, this gives $\epsA = \cos^2(\pi/8)-\tfrac{1}{2}(1+p)$ and $\epsB=\tfrac{3}{4}-\max(p,1-p)$ for $p=\tfrac{1}{2}$.
\qed
\end{proof}

The advantage is not confined to the witness point: balancing Protocol~\ref{prot:cks-rabin} against the classical protocols from the proof of Corollary~\ref{cor:separation-curves} by unbalanced weak coin flipping traces out an entire curve of quantum advantages.
\begin{corollary}[A curve of quantum advantage]\label{cor:advantage-curve}
Let $(\epsA^*,\epsB^*)$ lie on one of the two segments connecting $(0,\tfrac12)$ to $\bigl(\tfrac{\sqrt2-1}{4},\tfrac14\bigr)$ and $\bigl(\tfrac{\sqrt2-1}{4},\tfrac14\bigr)$ to $(\tfrac14,0)$. For every $\delta>0$, there is a perfectly correct quantum protocol for $\RabinOT{1/2}{}$ that is $(\epsA^*+\delta)$-secure for Alice and $(\epsB^*+\delta)$-secure for Bob according to Definition~\ref{def:sec-alice-ad-hoc} and Definition~\ref{def:sec-bob-ad-hoc}, i.e., against malicious adversaries. Except at the curve's two endpoints $(0,\tfrac12)$ and $(\tfrac14,0)$, which are classical and lie on the frontier, $2\epsA^*+\epsB^*<\tfrac12$: the quantum advantage of Theorem~\ref{thm:separation-semi-honest} holds along the entire interior of the curve.
\end{corollary}
\begin{proof}
The endpoints are the two classical protocols from the proof of Corollary~\ref{cor:separation-curves}. Their malicious guessing advantages follow by inspection of their single message: in the erasure protocol, the message reveals $x$ exactly when $d=1$, so a dishonest receiver guesses $x$ with probability at most~$\tfrac34$, while the sender knows the erasure event, giving $(0,\tfrac12)$. In the classical trivial protocol, Alice sends $x$ and Bob samples $C$ himself. Thus, the receiver always learns $x$ and the sender receives no message, giving $(\tfrac14,0)$. The middle point is Protocol~\ref{prot:cks-rabin} with its malicious values from Theorem~\ref{thm:separation-malicious}~\ref{item:sep-mal-quantum}. In the cheating-advantage coordinates of~\cite{ABPSW25}, $\gamma_A=(\tfrac34+\epsA)/\tfrac34$ and $\gamma_B=(\tfrac12+\epsB)/\tfrac12$ the three points are $(\tfrac{2+\sqrt2}{3},\tfrac32)$ for Protocol~\ref{prot:cks-rabin}, $(1,2)$ for the erasure protocol, and $(\tfrac43,1)$ for the trivial protocol. Note that their $\gamma_A$ indexes the cheating receiver and $\gamma_B$ the cheating sender; see Appendix~\ref{app:translation} for the role translation. On each segment, the dishonest receiver strictly prefers the first protocol of the pair and the dishonest sender the second: for the pair (Protocol~\ref{prot:cks-rabin}, erasure protocol), $\tfrac{2+\sqrt2}{3}>1$ and $\tfrac32<2$ and for the pair (trivial protocol, Protocol~\ref{prot:cks-rabin}), $\tfrac43>\tfrac{2+\sqrt2}{3}$ and $1<\tfrac32$. We adapt the construction from the proof of the Balancing Lemma~\cite[Lemma~1.2]{ABPSW25} to general coin probabilities. The lemma itself states only the balanced point $\gamma_A=\gamma_B$, and its hypothesis of an equalizing coin probability in $(0,1)$ fails for the first pairing, so we spell out the argument. Fix $z\in(0,1)$ and $\varepsilon>0$. The parties run a $z$-unbalanced weak coin flip and execute the first protocol of the pair on HEADS and the second on TAILS. Protocols exist in which honest parties agree on the outcome, HEADS occurs with probability $z$, a dishonest receiver cannot force HEADS with probability greater than $z+\varepsilon$, and a dishonest sender cannot force TAILS with probability greater than $1-z+\varepsilon$~\cite{chailloux2009optimal,ABPSW25}. Honest parties agree on the coin, so the combined protocol inherits perfect correctness and receipt probability $\tfrac12$ from its branches. For any cheating strategy, condition on the honest party's coin outcome: the honest party's secrets in the selected branch are sampled fresh, independently of the coin flip, and the cheater's conditional state is one admissible input state to that branch, so the cheater's conditional guessing probability is at most the branch's optimal cheating probability. Since each party's preferred branch is exactly the one whose selection the coin flip bounds, its overall guessing probability is at most the linear interpolation $z P^{(1)} + (1-z)P^{(2)}$ of the branch optima plus $\varepsilon$. Playing the coin flip honestly and cheating optimally in the branch attains the interpolation. In the $\gamma$-coordinates, the cheating advantages thus approach $z\gamma^{(1)}+(1-z)\gamma^{(2)}$ in both coordinates as $\varepsilon\to0$. Since $\gamma_A$ and $\gamma_B$ are affine in $\epsA$ and $\epsB$, the interpolations sweep the two stated segments. Finally, $2\epsA^*+\epsB^*$ is affine along each segment. It equals $\tfrac12$ at $(0,\tfrac12)$ and $(\tfrac14,0)$ and $(2\sqrt2-1)/4<\tfrac12$ at the witness point, so it is strictly below $\tfrac12$ everywhere except at these two endpoints.
\qed
\end{proof}
\begin{remark}
The balanced protocols are attained only in the limit of optimal unbalanced weak coin flipping, which requires protocol sequences of growing complexity~\cite{ABPSW25}. The curve's endpoints are classical and lie on the classical frontier. Figure~\ref{fig:tradeoff} shows the curve. Whether it is optimal is open: the operational frontier is only known to lie between this curve and the lower bound of Corollary~\ref{cor:def-level-impossibility} and, in the malicious model, the product bound of Corollary~\ref{cor:malicious-product} below.
\end{remark}

\paragraph{Product bound in the malicious model.} Corollary~\ref{cor:def-level-impossibility} and Theorem~\ref{thm:purified-endpoint} hold against purified adversaries. Against malicious adversaries, Appendix~\ref{app:malicious-guessing} proves a stronger bound by a direct semidefinite-programming argument in the strategy formalism of Gutoski and Watrous~\cite{GW07}: the dishonest receiver runs a different protocol, so the attack is not purified. In the notation of this section, Theorem~\ref{thm:malicious-receipt-product} reads as follows.
\begin{corollary}[Malicious product bound]\label{cor:malicious-product}
Every perfectly correct quantum protocol for $\RabinOT{1/2}{}$ with finitely many messages satisfies, against malicious adversaries,
\begin{equation}\label{eq:malicious-product}
 \Bigl(\tfrac12+\epsB\Bigr)\Bigl(\tfrac14+\epsA\Bigr)\geq\tfrac14\;,
\end{equation}
equivalently $\epsB\geq1/(1+4\epsA)-\tfrac12$ for $\epsA\in[0,\tfrac14]$.
In the cheating-advantage coordinate $\gamma=\max\{(\tfrac34+\epsA)/\tfrac34,(\tfrac12+\epsB)/\tfrac12\}$ of~\cite{ABPSW25}, this gives $\gamma\geq(1+\sqrt7)/3\approx1.2153$.
\end{corollary}
\begin{proof}
Theorem~\ref{thm:malicious-receipt-product} with $p_R=\tfrac34+\epsA$ and $p_S=\tfrac12+\epsB$.
\qed
\end{proof}
The product bound relates to the other bounds of this paper as follows.
\begin{enumerate}[label=(\roman*)]
\item \emph{Improvement over the known malicious bound.} Andersson et al.~\cite{ABPSW25} obtain $\gamma\geq\tfrac23(\sqrt7-1)\approx1.097$ by reducing Rabin oblivious transfer to strong coin flipping and invoking Kitaev's bound (Remark~\ref{rem:comparison-bounds}). In our coordinates, $\epsA\geq\tfrac14(2\sqrt7-5)$ or $\epsB\geq\tfrac16(2\sqrt7-5)$. In product form their bound reads $p_S(1+p_R)\geq1$, whereas Theorem~\ref{thm:malicious-receipt-product} gives $p_S(4p_R-2)\geq1$, which is stronger for every $p_R<1$. Corollary~\ref{cor:malicious-product} applies the same duality directly to the receipt event and gives $\epsA\geq\tfrac14(\sqrt7-2)\approx0.161$ or $\epsB\geq\tfrac16(\sqrt7-2)\approx0.108$. Together with the balancing curve, the infimum of the cheating advantage in the malicious model lies in $[1.2153,1.2397]$, compared with $[1.097,1.239]$ in~\cite{ABPSW25}.
\item \emph{Comparison with the purified bound.} On $[0,\tfrac14]$, the function $\epsA\mapsto1/(1+4\epsA)-\tfrac12$ is convex, equals $\tfrac12$ at $\epsA=0$ and $0$ at $\epsA=\tfrac14$, and has slope $-1$ at $\epsA=\tfrac14$. Hence it lies on or above the line $\tfrac14-\epsA$ of Corollary~\ref{cor:def-level-impossibility}, with equality only at $(\tfrac14,0)$, and on or below the classical line $\tfrac12-2\epsA$, with equality only at the two endpoints. In the malicious model, the product bound therefore dominates~\eqref{eq:def-level-bound-perfect}. Corollary~\ref{cor:def-level-impossibility} is not superseded: it holds against purified adversaries, where no product bound is known.
\item \emph{Endpoints.} At $\epsA=0$ the product bound gives $\epsB\geq\tfrac12$, the value that Theorem~\ref{thm:purified-endpoint} establishes already against purified senders. Both classical endpoint protocols from the proof of Corollary~\ref{cor:separation-curves} attain~\eqref{eq:malicious-product} with equality, so the bound is tight at $(0,\tfrac12)$ and $(\tfrac14,0)$. The interior of the balancing curve lies strictly above it: along each segment, the left side of~\eqref{eq:malicious-product} is a concave quadratic that equals $\tfrac14$ at the classical endpoints and $\tfrac34\cdot\tfrac{\sqrt2}{4}=\tfrac{3\sqrt2}{16}\approx0.265$ at the witness point.
\end{enumerate}

\section{Conclusion}\label{sec:conclusion}
We have established a separation between classical and quantum protocols for all-or-nothing oblivious transfer. A known quantum protocol beats the sharp classical guessing-security bound even when quantum adversaries are malicious and classical adversaries are restricted to following the protocol. Balancing extends this advantage to an entire curve of protocols (Corollary~\ref{cor:advantage-curve}). We have also derived a general quantum impossibility bound that allows statistical correctness and security errors and holds already against purified adversaries. At perfect correctness and receipt probability one half, the conditional bound is tight within the scope of Remark~\ref{rem:scope-tightness}. For perfectly correct protocols at every receipt probability, the endpoint theorem gives a stronger operational restriction: zero receiver guessing advantage forces a purified sender to learn the receipt event with certainty.

The principal open question is the optimal trade-off between the two parties' guessing advantages, both in the purified and in the malicious model: the operational frontier lies between the balancing curve of Corollary~\ref{cor:advantage-curve} and the lower bound of Corollary~\ref{cor:def-level-impossibility}. In the malicious model, the product bound of Corollary~\ref{cor:malicious-product} narrows the gap to $\gamma\in[1.2153,1.2397]$ in the cheating-advantage coordinate of~\cite{ABPSW25}. Stronger guessing bounds must go beyond the conditional measures, potentially while remaining within the purified model. The endpoint result fixes one extremal point, but does not determine the trade-off for positive receiver advantage. A natural next step is to quantify its stability: does a small receiver guessing advantage force the sender's success probability to be close to one, and how does this conclusion change when correctness is only approximate? Such bounds could help determine whether improved impossibility arguments or better protocols are needed to close the remaining gap.

Further questions concern receipt probabilities other than one half, where tightness of the conditional bound remains open, and the optimal dependence of the bounds on correctness error. On the constructive side, it remains to determine how much security explicit protocols can achieve without weak coin flipping. The protocol family in Appendix~\ref{app:theta} offers a setting for this investigation: its malicious receiver security is characterized exactly by channel discrimination. Primal--dual certificates establish the reported values at selected parameters. Optimizing over the continuous family remains open.

\begin{credits}
\subsubsection*{Use of AI tools.}
We used Claude Fable 5.1 and 5.2 (Anthropic) and ChatGPT Astra 6.2 (OpenAI) to search the literature and to obtain feedback on successive drafts through simulated peer review.
We also used Claude Fable to help implement the semidefinite programs, the certificate generator, and the solver-independent certificate checker described in Appendix~\ref*{app:theta-tradeoff}.
We assessed the feedback, reviewed the code, and validated the implementation and computational results. We established all results and developed the proofs in this paper, and we take full responsibility for its content.
\end{credits}

\bibliographystyle{splncs04}
\bibliography{references}
\begin{appendix}
\renewcommand{\theHsection}{\Alph{section}}

\section{Technical Lemmas}
\begin{lemma}\label{lem:upper-bound-conditional-distance}
Let $X$ and $X'$ be binary random variables and let $Y$ and $Y'$ be random variables with joint distributions $P_{XY}$ and $P_{X'Y'}$ respectively. If $\dis\left(P_{XY},P_{X'Y'}\right) \leq \eps$, then
\[\dis\left(P_{Y|X=0},P_{Y'|X'=0}\right) \leq 2\eps/P_X(0)\;.\]
\end{lemma}
\begin{proof}
Applying Lemma~\ref{lem:cq-trace-distance} and the triangle inequality, we obtain that
\begin{align}
\begin{split}
    &P_X(0)\cdot\dis\left(P_{Y|X=0},P_{Y'|X'=0}\right)+P_X(1)\cdot \dis\left(P_{Y|X=1},P_{Y'|X'=1}\right)\\
    &\quad=\dis\left(P_XP_{Y|X},P_XP_{Y'|X'}\right)\\
    &\quad\leq\dis\left(P_XP_{Y|X},P_{X'}P_{Y'|X'}\right)+\dis\left(P_{X'}P_{Y'|X'},P_XP_{Y'|X'}\right)\\
    &\quad\leq \dis\left(P_{XY},P_{X'Y'}\right) + \dis\left(P_{X'},P_{X}\right)\\
    &\quad\leq 2\eps\;.
\end{split}
\end{align}
This implies that $\dis\left(P_{Y|X=0},P_{Y'|X'=0}\right) \leq 2\eps/P_X(0)\;.$
\end{proof}
\section{Simulation-Based Security}\label{app:real-ideal}
In this section, we show that the conditions used in our impossibility results follow from a standard stand-alone simulation-based security definition in the malicious model. Our impossibility results therefore also apply to protocols that are secure according to such a definition. Stand-alone definitions of this form are in turn implied by composable security definitions for the same functionality: a composable definition quantifies over arbitrary outer protocols or environments, of which the stand-alone experiment below is the simplest instance; see~\cite{FS09} for such a sequentially composable security framework for quantum protocols implementing classical two-party functionalities. The impossibility results below therefore extend a fortiori to composable frameworks, complementing the reduction-based composable impossibility discussed in the introduction.

The ideal functionality for all-or-nothing oblivious transfer is defined as follows.
\begin{definition}[Ideal functionality]\label{def:ideal-functionality}
The functionality $\mF_p$ receives an input $x \in \sbin$ from the sender. It samples $C \in \sbin$ with $\Pr[C=1]=p$, sets $Y:=x$ if $C=1$ and $Y:=0$ otherwise, and sends $(C,Y)$ to the receiver. The sender receives no output. In particular, she does not learn $C$.
\end{definition}
We consider the following statistical, stand-alone security definition. For simplicity, we state it for the case where honest Alice's input is chosen uniformly at random, which is all that is needed in the following. The definition is implied by the standard formulation that quantifies over all inputs.
\begin{definition}[$\eps$-secure implementation]\label{def:simulation-security}
A protocol is an \emph{$\eps$-secure implementation} of $\RabinOT{p}{}$ in the malicious model if the following three conditions hold.
\begin{enumerate}[label=(\roman*)]
\item \label{item:sim-correctness} \emph{Correctness:} If both players are honest and Alice has input $x \in \sbin$, the distribution of Bob's output $(C,Y)$ has statistical distance at most $\eps$ from the output distribution of $\mF_p$ on input $x$.
\item \label{item:sim-sec-alice} \emph{Security for Alice:} For every adversary $\mB$ taking the role of Bob, there exists a simulator $\mS_{\mB}$ that interacts with $\mF_p$ as the receiver such that, for uniform input $X$ of honest Alice,
\begin{equation*}
    \dis\left(\rho_{X B}, \sigma_{X \tilde{B}}\right) \leq \eps\;,
\end{equation*}
where $\rho_{XB}$ is the joint state of the input register $X$ and the output $B$ of $\mB$ in the real protocol, and $\sigma_{X\tilde B}$ is the corresponding state with the output $\tilde B$ of $\mS_{\mB}$ in the ideal setting. Since $\mS_{\mB}$ receives $x$ if $C=1$ and an erasure symbol $\perp$ if $C=0$, the ideal state has the form
\begin{equation}\label{eq:ideal-state-bob}
    \sigma_{X\tilde B}=\sum_{x\in\sbin}\tfrac{1}{2}\vecstate{x}\kron\left(p\cdot\sigma^{x}+(1-p)\cdot\sigma^{\perp}\right)\;,
\end{equation}
where $\sigma^{x}$ denotes the output state of $\mS_{\mB}$ upon receiving $x$, and $\sigma^{\perp}$, its output state upon receiving $\perp$, does not depend on $x$.
\item \label{item:sim-sec-bob} \emph{Security for Bob:} For every adversary $\mA$ taking the role of Alice, there exists a simulator $\mS_{\mA}$ that interacts with $\mF_p$ as the sender such that
\begin{equation*}
    \dis\left(\rho_{A C}, \sigma_{\tilde A \tilde C}\right) \leq \eps\;,
\end{equation*}
where $\rho_{AC}$ is the joint state of the output $A$ of $\mA$ and honest Bob's output bit $C$ in the real protocol, and $\sigma_{\tilde A\tilde C}$ is the corresponding ideal state. Since $\mF_p$ samples $\tilde C$ itself and sends nothing to the sender, the ideal state is of product form,
\begin{equation}\label{eq:ideal-state-alice}
    \sigma_{\tilde A \tilde C} = \sigma_{\tilde A} \kron \sum_{c \in \sbin} Q_C(c)\vecstate{c} \qquad \text{with } Q_C(1)=p\;.
\end{equation}
\end{enumerate}
\end{definition}

\begin{lemma}\label{lem:real-ideal}
Let $\eps < p$ and let a protocol be an $\eps$-secure implementation of $\RabinOT{p}{}$ in the malicious model. Then Condition~\ref{con:secure-rabin-ot} is fulfilled with parameters
\begin{equation*}
    \deltaC=\frac{\eps}{p-\eps}\,,\qquad \deltaA=\frac{10\,\eps}{1-p}\,, \qquad \deltaB=\frac{2\,\eps}{\min(p,1-p)}\;,
\end{equation*}
and the marginal condition~\eqref{eq:correctness-marginal} already holds with parameter value $\eps$.
\end{lemma}
\begin{proof}
\emph{Correctness.} By Definition~\ref{def:simulation-security}~\ref{item:sim-correctness}, the probability of every event concerning $(C,Y)$ deviates by at most $\eps$ from its ideal value. As in the proof of Lemma~\ref{lem:sec-ad-hoc}, this implies $\left|\Pr[C=1|X=x]-p\right|\leq\eps$ and $\Pr[Y\neq x\mid C=1,X=x]\leq \eps/(p-\eps)=\deltaC$, which establishes Condition~\ref{con:secure-rabin-ot}~\ref{item:cond-correctness}.

\emph{Security for Alice.} Let Bob purify his prescribed strategy. As his final processing, he measures the prescribed receipt register $C$. Only if $C=1$ does he measure the prescribed bit output $Y$, while for $C=0$ he outputs a dummy bit $Y=0$ and retains all other coherent registers. Write the resulting output as $(C,B)$, with $B$ containing $Y$ and all remaining registers. Its erasure-branch state is exactly the state of~\eqref{eq:virtual-bob-state}, together with a fixed dummy bit. Let $\rho_{XCB}$ be the real state and $\sigma_{XCB}$ the ideal state of the form~\eqref{eq:ideal-state-bob} supplied by Definition~\ref{def:simulation-security}~\ref{item:sim-sec-alice}. The distribution of $(C,Y)$ is obtained from the honest one by resetting $Y$ to $0$ on erasure. This map leaves the ideal distribution invariant and cannot increase statistical distance. Hence, correctness gives
\begin{equation}\label{eq:real-correctness-facts}
    \Pr\nolimits_{\rho}[C=1 \wedge Y=X]\geq p-\eps \qquad\text{and}\qquad \Pr\nolimits_{\rho}[C=1]\leq p+\eps\;,
\end{equation}
and, since $\dis(\rho,\sigma)\leq\eps$, the same holds for $\sigma$ with $\eps$ replaced by $2\eps$. We now show that the simulator (almost) never outputs $C=0$ when the bit was delivered. Let
\begin{equation*}
\begin{aligned}
    s_1 &:= \frac{1}{2}\sum_{x\in\sbin}\Pr\nolimits_{\sigma^x}[C=1]\,,\qquad t_1 := \Pr\nolimits_{\sigma^\perp}[C=1]\,,\\
    a &:= \frac{1}{2}\sum_{x\in\sbin}\Pr\nolimits_{\sigma^x}[C=1 \wedge Y=x]\;,
\end{aligned}
\end{equation*}
and note that $a \leq s_1$. Since $\sigma^\perp$ does not depend on $x$ and $X$ is uniform, $\Pr_{\sigma^\perp}[C=1 \wedge Y=X]=\tfrac{1}{2}t_1$. Decomposing the two statements of~\eqref{eq:real-correctness-facts} for $\sigma$ according to~\eqref{eq:ideal-state-bob} yields
\begin{equation*}
    p\cdot a+(1-p)\cdot\tfrac{1}{2}t_1 \geq p-2\eps
    \qquad\text{and}\qquad
    p\cdot s_1+(1-p)\cdot t_1 \leq p+2\eps\;.
\end{equation*}
Multiplying the first inequality by two and subtracting the second gives $2p\cdot a - p\cdot s_1 \geq p-6\eps$ and, using $a\leq s_1$,
\begin{equation}\label{eq:simulator-pinning}
    p\cdot\left(1-s_1\right) \leq 6\eps\;,
\end{equation}
i.e., the weight of the states $\sigma^x$ on $C=0$ is at most $6\eps$ in total.

Let
\[
    \rhot_{XCB} := \sum_{x\in\sbin}\tfrac{1}{2}\vecstate{x}\kron\left((1-p)\vecstate{0}\kron\rho_{B}^{x,0}+p\,\vecstate{1}\kron\rho_{B}^{x,1}\right)
\]
be the state obtained from $\rho$ by replacing the distribution of $C$ with the ideal one while keeping the conditional states. Since the distribution of $C$ given $X=x$ deviates from the ideal distribution by at most $\eps$ for every $x\in\sbin$ (Definition~\ref{def:simulation-security}~\ref{item:sim-correctness}), Lemma~\ref{lem:cq-trace-distance} yields $\dis(\rhot,\rho)\leq\eps$ and, therefore, $\dis(\rhot,\sigma)\leq2\eps$. Projecting both states onto $C=0$ cannot increase the trace distance. The projection of $\rhot$ is $(1-p)\cdot\bar\rho$, where $\bar\rho:=\sum_{x}\tfrac{1}{2}\vecstate{x}\kron\rho_{B}^{x,0}$ is normalized, and the projection of $\sigma$ equals $\tau_{\sbin}\kron(1-p)\,\omega$ up to a component of trace at most $6\eps$ by~\eqref{eq:simulator-pinning}, where $\omega$ is the (subnormalized) projection of $\sigma^{\perp}$ onto $C=0$. Thus,
\begin{equation*}
    \frac{1}{2}\norm{\bar\rho - \tau_{\sbin}\kron\omega}_1 \leq \frac{2\eps+3\eps}{1-p} = \frac{5\eps}{1-p}\;.
\end{equation*}
Since both states are classical on $X$ with uniform marginal, the trace distance decomposes as in Lemma~\ref{lem:cq-trace-distance}, so $\tfrac{1}{2}\sum_x\dis(\rho_{B}^{x,0},\omega)\leq 5\eps/(1-p)$, and the triangle inequality yields
\begin{equation*}
    \dis\left(\rho_{B}^{0,0},\rho_{B}^{1,0}\right) \leq \frac{10\,\eps}{1-p} = \deltaA\;,
\end{equation*}
which establishes Condition~\ref{con:secure-rabin-ot}~\ref{item:cond-security-alice}.

\emph{Security for Bob.} Let Alice follow an arbitrary strategy and let
\[
    \rho_{AC}=\sum_{c\in\sbin}P_C(c)\vecstate{c}\kron\rho_A^c
\]
be the real state. By Definition~\ref{def:simulation-security}~\ref{item:sim-sec-bob} and~\eqref{eq:ideal-state-alice}, there exists a state $\sigma_{\tilde A}$ with $\dis(\rho_{AC},\sigma_{\tilde A}\kron Q_C)\leq\eps$. Since the trace distance decomposes over the classical register $C$,
\begin{equation*}
\begin{aligned}
    \eps &\geq \sum_{c\in\sbin}\frac{1}{2}\norm{P_C(c)\,\rho_A^c-Q_C(c)\,\sigma_{\tilde A}}_1\\
    &\geq \sum_{c\in\sbin}\left(Q_C(c)\dis\left(\rho_A^c,\sigma_{\tilde A}\right)-\frac{1}{2}\left|P_C(c)-Q_C(c)\right|\right)\;.
\end{aligned}
\end{equation*}
Since taking the marginal on $C$ cannot increase the trace distance, $\dis(P_C,Q_C)\leq\eps$, and therefore
\begin{equation*}
    \sum_{c\in\sbin}Q_C(c)\dis\left(\rho_A^c,\sigma_{\tilde A}\right) \leq 2\eps\;.
\end{equation*}
By the triangle inequality, $\dis(\rho_A^0,\rho_A^1)\leq \dis(\rho_A^0,\sigma_{\tilde A})+\dis(\rho_A^1,\sigma_{\tilde A}) \leq 2\eps/\min(p,1-p) = \deltaB$, which establishes Condition~\ref{con:secure-rabin-ot}~\ref{item:cond-security-bob}.
\qed
\end{proof}
Combining Lemma~\ref{lem:real-ideal} with Theorem~\ref{thm:quantum-impossibility} yields a constant lower bound on the achievable simulation-based security.
\begin{corollary}\label{cor:no-sim-secure}
Let $3\eps<p$ and $\eps/(p-\eps)<\min(p,1-p)$. For every quantum protocol that is an $\eps$-secure implementation of $\RabinOT{p}{}$ in the malicious model, it must hold that
\begin{equation*}
    \frac{2\eps}{\min(p,1-p)} \geq \frac{1}{2}\left(1-\frac{10\eps}{1-p}\right)-\sqrt{\deltaC\left(1-\deltaC\right)}-\frac{(\deltaC)^2}{2(1-p)^2}\;,
\end{equation*}
where $\deltaC=\eps/(p-\eps)$. In particular, for $p=\tfrac{1}{2}$, there is no $\eps$-secure quantum protocol for $\RabinOT{1/2}{}$ with $\eps \leq 0.02$.
\end{corollary}
\begin{proof}
By Lemma~\ref{lem:real-ideal}, Condition~\ref{con:secure-rabin-ot} is fulfilled with $(\deltaC,\deltaA,\deltaB)$. The assumption $3\eps<p$ implies $\deltaC\leq\tfrac{1}{2}$, and $\deltaC<\min(p,1-p)$ holds by assumption. Theorem~\ref{thm:quantum-impossibility} therefore applies with these parameters, and~\eqref{eq:thm-imposs-general} yields
\begin{equation*}
    \deltaB \geq \frac{1-\deltaA}{2}-\sqrt{\deltaC(1-\deltaC)}-\frac{(\deltaC)^2}{2(1-p)^2}\;.
\end{equation*}
Inserting the values of $\deltaA$ and $\deltaB$ gives the claimed inequality. For $p=\tfrac{1}{2}$, it reads
\begin{equation*}
    4\eps \geq \frac{1}{2}\left(1-20\eps\right)-\sqrt{\deltaC(1-\deltaC)}-2(\deltaC)^2 \qquad \text{with } \deltaC=\frac{2\eps}{1-2\eps}\;,
\end{equation*}
and a direct calculation shows that this inequality is violated for all $\eps \leq 0.02$ (the threshold is $\approx 0.0209$).
\qed
\end{proof}

\section{Translation of the Imported Receiver Bound}\label{app:translation}
This appendix verifies that the receiver bound imported in Fact~\ref{fact:abpsw} refers to the same protocol and the same security quantity as Definition~\ref{def:sec-alice-ad-hoc}. The source is the Rabin oblivious transfer protocol of~\cite{ABPSW25} obtained from the 1-out-of-2 protocol of~\cite{CKS13}, together with the Rabin OT security definitions of~\cite{ABPSW25}. The imported statement is their Lemma~1.5. The correspondence of names is as follows.
\begin{center}
\begin{tabular}{@{}l|l@{}}
this paper & \cite{ABPSW25} \\\hline
sender Alice with input $x$ & Bob with uniformly random data bit $y$ \\
receiver Bob & Alice \\
Bob's basis bit $a$ and randomization $z$ & $a$ and $z$ \\
classical message $t$ & permutation bit $p$ \\
output $C=1$ (receipt) & assertion of receipt \\
output $C=0$ (erasure) & assertion of \textsc{null}
\end{tabular}
\end{center}
Under this renaming, their protocol is syntactically Protocol~\ref{prot:cks-rabin}: the same states $\ket{\phi_a}$, the same unitaries $U_{x_0,x_1}$, the same two-outcome measurement $\{\vecstate{\phi_a},\id-\vecstate{\phi_a}\}$ (note $\ket{\phi_a}=\ket{\psi_a^+}$), and the assertion rule $a=p$, which is our $C=[a=t]$. The only difference is that their receiver measures before receiving the permutation bit, ours after. The measurement commutes with receiving a classical message it does not act on. Their completeness requirement that neither party aborts, and the honest receiver asserts receipt of $y$ with probability $\tfrac12$ and \textsc{null} otherwise is our perfect correctness at $p=\tfrac12$. No abort branch exists for either party. Their cheating-receiver quantity is the maximal probability, over all strategies, with which the dishonest receiver learns the uniformly random data bit. Under the renaming this is the guessing probability of Definition~\ref{def:sec-alice-ad-hoc}, with their baseline $\tfrac34$ equal to our $\tfrac12(1+p)$ at $p=\tfrac12$, so their value $\cos^2(\pi/8)$ gives $\epsA=\cos^2(\pi/8)-\tfrac34=(\sqrt2-1)/4$. Their cheating-sender quantity is the maximal probability of guessing the honest receiver's assertion bit. Since the honest assertion bit equals $1-C$ and guessing $1-C$ is equivalent to guessing $C$, it is the guessing probability of Definition~\ref{def:sec-bob-ad-hoc}, with their baseline $\tfrac12$ equal to our $\max(p,1-p)$. Their value $\tfrac34$ for this quantity coincides with the internal bound of Lemma~\ref{lem:sender-bound}, which is an independent consistency check of the translation. Our results import only the receiver bound.

\section{An Explicit Protocol Family Without Coin Flipping}\label{app:theta}
The balanced protocol of~\cite{ABPSW25} achieves the smallest known cheating advantage in the malicious model, $\gamma = (8-2\sqrt{2})/(7-2\sqrt{2}) \approx 1.2397$, by combining their CKS13-based protocol with a trivial protocol via \emph{unbalanced weak coin flipping}. This combination is only attained in the limit of a sequence of weak coin-flipping protocols, which are complex and inefficient. It is therefore natural to ask whether a comparable trade-off between the security for Alice and the security for Bob can be realized by an \emph{explicit} protocol family without any coin flipping. In this appendix we define and analyze such a family, parametrized by a parameter $\theta$ of the states and unitaries used. Our findings are the following:
\begin{enumerate}[label=(\roman*)]
\item An exact channel-discrimination reduction and primal--dual semidefinite programs (SDPs) characterize malicious receiver security for every $\theta$. Independently verified certificates establish the values in the table. At the listed parameters, balancing is strictly better except at the degenerate trivial point.
\item At $\theta=0$, the certificates give cheating advantage $\gamma \approx 1.311$ for a simple two-message protocol without coin flipping. This improves on the trivial protocols and the unbalanced protocols of~\cite{ABPSW25}. It gives the smallest cheating advantage among the listed parameter values. Global optimality within the continuous family remains open.
\item The boundary member $\theta = \tfrac{\pi}{2}$ is a \emph{second} protocol attaining the conditional trace-distance bound of Theorem~\ref{thm:quantum-impossibility} with equality (Theorem~\ref{thm:pi2-tightness}). In contrast to Protocol~\ref{prot:cks-rabin}, the honest parties need neither entanglement nor quantum memory during the transmission.
\end{enumerate}
Throughout this appendix, $p = \tfrac{1}{2}$, all protocols are perfectly correct, and $\epsA$ and $\epsB$ denote the guessing-based security parameters, with the conventions of Section~\ref{sec:separation}.

\subsection{The Family of Protocols}
Let $\theta \in [0,\tfrac{\pi}{2}]$ and define the four unitaries by $U_{0,0}=U_{1,0}:=\id$ and
\begin{equation*}
U_{0,1}:=\diag\left(-1,e^{i\theta},e^{-i\theta}\right)\,,\qquad U_{1,1}:=\diag\left(e^{i\theta},-1,e^{-i\theta}\right)\,.
\end{equation*}
We choose qutrit states $\ket{\phi_0}$ and $\ket{\phi_1}$ such that $\ket{\phi_t}$ and $U_{t,1}\ket{\phi_t}$ are orthogonal. Writing $\ket{\phi_0} = \alpha\ket{0}+\beta\ket{1}+\gamma\ket{2}$, the condition
\[
\braket{\phi_0}{U_{0,1}\,\phi_0} = -|\alpha|^2 + e^{i\theta}|\beta|^2 + e^{-i\theta}|\gamma|^2 = 0
\]
forces $|\beta| = |\gamma|$ and $|\alpha|^2 = 2|\beta|^2\cos\theta$ (for $\theta \neq 0$). We take
\begin{equation}\label{eq:theta-states}
\begin{aligned}
\ket{\phi_0} &:= \sqrt{\tfrac{c}{1+c}}\,\ket{0} + \sqrt{\tfrac{1}{2(1+c)}}\left(\ket{1}+\ket{2}\right)\,,\\
\ket{\phi_1} &:= \sqrt{\tfrac{c}{1+c}}\,\ket{1} + \sqrt{\tfrac{1}{2(1+c)}}\left(\ket{0}+\ket{2}\right)\,,
\end{aligned}
\end{equation}
where $c := \cos\theta$. Such states exist only for $\cos\theta \geq 0$, which is why we restrict to $\theta \in [0,\tfrac{\pi}{2}]$. At $\theta = \tfrac{\pi}{3}$ the construction degenerates: $\ket{\phi_0} = \ket{\phi_1} = \tfrac{1}{\sqrt{3}}(\ket{0}+\ket{1}+\ket{2})$.

Let $\ket{v_t}$ be the state orthogonal to both $\ket{\phi_t}$ and $U_{t,1}\ket{\phi_t}$. We define $W_{t,0} := \id$ and $W_{t,1}$ as the reflection that acts as the identity on $\mathrm{span}\{\ket{\phi_t}, U_{t,1}\ket{\phi_t}\}$ and maps $\ket{v_t} \mapsto -\ket{v_t}$.

\begin{prot}{$\theta$-parametrized $\RabinOT{1/2}{}$}\label{prot:theta}
\begin{enumerate}
\item Bob chooses $a \in \sbin$ uniformly at random, prepares the qutrit $\ket{\phi_a}$ and sends it to Alice.
\item Alice chooses $z,t \in \sbin$ uniformly at random. She first applies $U_{t,x}$ and then $W_{t,z}$ to the received qutrit and sends it back to Bob, together with $t$.
\item If $a \neq t$, Bob outputs $(0,0)$. If $a = t$, he performs the two-outcome measurement $\{\Pi_a := \vecstate{\phi_a},\, \id-\Pi_a\}$ on the returned qutrit and outputs $(1,k)$, where $k:=0$ for the outcome $\Pi_a$ and $k:=1$ otherwise.
\end{enumerate}
\end{prot}
If both players are honest and $a=t$, the returned qutrit is $W_{a,z}U_{a,x}\ket{\phi_a}$. Since $W_{a,z}$ acts as the identity on $\ket{\phi_a}$ and on $U_{a,1}\ket{\phi_a}$, this state equals $\ket{\phi_a}$ for $x=0$ and the orthogonal state $U_{a,1}\ket{\phi_a}$ for $x=1$. Bob therefore outputs $k=x$ with certainty, so the protocol is perfectly correct with $\Pr[C=1]=\tfrac{1}{2}$.

\subsection{The Trade-Off and Comparison with Balancing}\label{app:theta-tradeoff}
\paragraph{Security for Bob.} A dishonest Alice receives the pure state $\ket{\phi_a}$, and guessing $C$ is equivalent to guessing $a$ (she knows $t$). As in Lemma~\ref{lem:sender-bound}, her complete final view is generated from the received qutrit by operations that do not depend on $a$, so her optimal guessing probability over all strategies is $\tfrac{1}{2}(1+\dis(\phi_0,\phi_1))$ by~\eqref{eq:op-meaning-trace-distance}, and
\begin{equation}\label{eq:theta-epsB}
\begin{aligned}
\epsB(\theta) &= \frac{1}{2}\,\dis\!\left(\vecstate{\phi_0},\vecstate{\phi_1}\right) = \frac{1}{2}\sqrt{1 - \left|\braket{\phi_0}{\phi_1}\right|^2}\,,\\
    \braket{\phi_0}{\phi_1} &= \frac{1+2\sqrt{2c}}{2(1+c)}\,.
\end{aligned}
\end{equation}
\paragraph{Security for Alice.} The receiver's optimal malicious strategy is exactly a single-use channel-discrimination strategy with a private reference system. This gives an exact characterization for every member of the family, followed below by certified evaluations at the parameters in the table.
\begin{proposition}[Exact reduction to channel discrimination]\label{prop:theta-channel-discrimination}
Fix $\theta\in[0,\pi/2]$. Define channels from the transmitted qutrit $Q$ to the returned qutrit $Q'$ and the classical announcement register $T$ by
\begin{equation}\label{eq:theta-channels}
 \mathcal E_x^\theta(\rho)
 :=\frac14\sum_{t,z\in\sbin}\vecstate{t}_T\kron
 W_{t,z}U_{t,x}\rho U_{t,x}^{\dagger}W_{t,z}^{\dagger}.
\end{equation}
Let $d_\theta:=\norm{\mathcal E_0^\theta-\mathcal E_1^\theta}_\diamond$. The optimal success probability of a malicious Bob in guessing honest Alice's uniformly random input is
\begin{equation}\label{eq:theta-exact-guessing}
 P_{\mathrm{guess}}^{B,*}(\theta)=\frac12+\frac{d_\theta}{4},
 \qquad \epsA(\theta)=\frac{d_\theta-1}{4}.
\end{equation}
An optimal attack can be implemented with a pure preparation on $Q\kron R$, where $\dim R=3$, followed by a joint binary measurement on $TQ'R$.
\end{proposition}
\begin{proof}
Before receiving any message from Alice, a malicious Bob sends a qutrit $Q$ and retains an arbitrary private system $R$. His preparation, including all private randomness, is a state $\rho_{QR}$ independent of Alice's input. Honest Alice samples $t,z$ independently and uniformly. Her complete reply, including the public $t$ but excluding the private $z$, therefore leaves Bob in
\[
 \sigma_x=(\mathcal E_x^\theta\otimes\id_R)(\rho_{QR}).
\]
There are no further messages to Alice. Any operations on Bob's memory while Alice processes $Q$ can be deferred until the reply, and all subsequent processing can be absorbed into a binary measurement on $TQ'R$. This includes strategies that never produce the prescribed output $(C,Y)$. By~\eqref{eq:op-meaning-trace-distance}, the optimal guessing probability for this preparation is $\tfrac12+\tfrac14\norm{\sigma_0-\sigma_1}_1$.

Optimizing over preparations and private systems gives $d_\theta$, by the characterization of the diamond norm through entanglement-assisted channel discrimination~\cite{SiddhuTayur2022,Watrous_2018}. For completeness, a mixed preparation can be purified on Bob's side without reducing his success probability. A pure state on $Q\kron R$ has Schmidt rank at most $3$, so its support in $R$ can be identified with a three-dimensional reference. The objective is continuous on this finite-dimensional compact set, so the optimum is attained. Conversely, every such probe and final measurement is an allowed malicious receiver strategy in Protocol~\ref{prot:theta}. This proves equality, rather than just an upper bound. Subtracting the ideal baseline $\tfrac34$ gives~\eqref{eq:theta-exact-guessing}.

The probe is chosen before $t$ is announced. Thus, the optimization concerns the full channels~\eqref{eq:theta-channels}. Independently optimizing the probe for each $t$ would give Bob additional power.
\qed
\end{proof}

\paragraph{Primal and dual semidefinite programs.}
Use the unnormalized Choi convention
\[
 J_\theta:=\sum_{i,j=0}^{2}
 (\mathcal E_0^\theta-\mathcal E_1^\theta)(\ket i\!\bra j)
 \kron\ket i\!\bra j,
\]
on $(TQ')\kron Q$, with output dimension $6$ and input dimension $3$. Since $T$ is classical, write $J_\theta=\bigoplus_{t=0}^1 J_{\theta,t}$ with $9\times9$ Hermitian blocks. The Hermiticity-preserving specialization of the diamond-norm SDP~\cite{Watrous_2013} gives the following primal and dual, both with optimum $d_\theta$:
\begin{equation}\label{eq:theta-primal-sdp}
\begin{aligned}
 \text{maximize}\quad &\sum_t\tr(J_{\theta,t}H_t)\\
 \text{subject to}\quad &\rho\succeq0,\quad\tr\rho=1,\\
 &-\id_3\kron\rho\preceq H_t\preceq\id_3\kron\rho
 \quad(t=0,1),
\end{aligned}
\end{equation}
where $\rho$ is $3\times3$ and the $H_t$ are $9\times9$ Hermitian matrices, and
\begin{equation}\label{eq:theta-dual-sdp}
\begin{aligned}
 \text{minimize}\quad &\mu\\
 \text{subject to}\quad &Z_t\succeq J_{\theta,t},\quad
 Z_t\succeq-J_{\theta,t}\quad(t=0,1),\\
 &\sum_t\ptrs{Q'}Z_t\preceq\mu\id_3,
\end{aligned}
\end{equation}
where the $Z_t$ are Hermitian and $\mu$ is real. The same $\rho$ is used in both primal blocks. Pinching the SDP variables in $T$ preserves feasibility and the objective, which justifies the block form. For a fixed $\rho$, trace-norm duality identifies the primal objective with the best measurement on the output obtained from the probe $(\id_3\kron\sqrt\rho)\sum_i\ket{ii}$. Optimizing $\rho$ therefore recovers Proposition~\ref{prop:theta-channel-discrimination}. The displayed dual follows by introducing positive multipliers for the two matrix inequalities. Strict feasibility holds with $\rho=\id_3/3$ and $H_t=0$, and with $Z_t$ sufficiently large scalar identities and $\mu$ larger still. Hence, strong duality holds.

\paragraph{Certified evaluations.}
We certify numerical candidates for both SDPs by independently checking primal and dual feasibility for the exact channels. The checker uses outward-rounded interval arithmetic, including enclosures of the trigonometric coefficients, so the resulting bounds do not rely on solver tolerances. At every parameter listed below, the certified gap for $d_\theta$ is less than $4\cdot10^{-7}$, giving an interval of width less than $10^{-7}$ for $\epsA$. Both endpoints round to the displayed three-decimal value. A security guarantee uses the upper endpoint. The analytic sender formula~\eqref{eq:theta-epsB} and the balancing row are checked by the same interval arithmetic. The supplementary package contains the SDP implementation, certificates, an independent checker, and a documented verification argument (\texttt{code/README.md}).

\begin{center}
\begin{tabular}{c|ccccccc}
$\theta/\pi$ & $0$ & $1/8$ & $1/4$ & $1/3$ & $3/8$ & $7/16$ & $1/2$\\\hline
$\epsB$ & $0.145$ & $0.128$ & $0.072$ & $0$ & $0.053$ & $0.169$ & $\sqrt{3}/4 \approx 0.433$\\
$\epsA$ & $0.233$ & $0.237$ & $0.247$ & $0.250$ & $0.249$ & $0.238$ & $0.104$\\
$\epsA^{\mathrm{bal}}$ & $0.165$ & $0.175$ & $0.208$ & $0.250$ & $0.219$ & $0.151$ & $0.028$
\end{tabular}
\end{center}

Here $\epsA^{\mathrm{bal}}$ is the value of $\epsA$ at the same $\epsB$ on the \emph{balancing curve} of Corollary~\ref{cor:advantage-curve}: applying the Balancing Lemma of~\cite{ABPSW25} to Protocol~\ref{prot:cks-rabin} (with malicious cheating values $(\epsA,\epsB) = \bigl(\tfrac{\sqrt{2}-1}{4},\tfrac{1}{4}\bigr)$, Fact~\ref{fact:abpsw} and Lemma~\ref{lem:sender-bound}) and a trivial protocol yields, in the limit of optimal unbalanced weak coin flipping, the \emph{linear} interpolation of the cheating probabilities. Mixing with the classical trivial protocol from the proof of Corollary~\ref{cor:separation-curves}, in which Alice sends $x$ (malicious values $(\tfrac{1}{4},0)$), covers $\epsB \in [0,\tfrac{1}{4}]$, and mixing with the trivial protocol in which Alice samples the erasure event herself and announces it (malicious values $(0,\tfrac{1}{2})$) covers $\epsB \in [\tfrac{1}{4},\tfrac{1}{2}]$.

The certified values lie strictly above the balancing curve at every listed parameter except $\theta=\pi/3$, where the family reaches the trivial point $(\tfrac14,0)$. At $\theta=0$, the certificates give $1.31061720<\gamma<1.31061725$, where $\gamma=\max\bigl((3/4+\epsA)/(3/4),(1/2+\epsB)/(1/2)\bigr)$. This is the smallest cheating advantage among the listed parameters and is strictly below $4/3$. Neither dominance by balancing throughout the continuous interval nor global optimality of $\theta=0$ follows from these pointwise certificates. Both remain to be established.

A purified receiver can also obtain substantial information in the virtual erasure branch. For example, at $\theta=0$ the conditional states have distance $\dis(\rho_B^{0,0},\rho_B^{1,0})\approx0.85$ numerically. The randomization $W_{t,z}$ leaves the subspace $\mathrm{span}\{\ket{\phi_t},U_{t,1}\ket{\phi_t}\}$ unchanged, allowing input-dependent coherence to survive in that branch. Thus, this member does not provide input-independent receiver states conditioned on erasure.

This observation alone does not determine the usefulness of the family in the purified model. Such an assessment requires comparing both parties' optimal guessing advantages with those of other protocols. Substantial receiver leakage can coexist with better protection of the receiver's receipt event. The optimal trade-off within the purified model is not established here. The boundary member $\theta=\pi/2$ has the additional property that its virtually conditioned erasure states are independent of the input, as the following theorem shows.

\subsection{The Boundary Protocol: Conditional Tightness Without Entanglement}\label{app:pi2}
At $\theta = \tfrac{\pi}{2}$, the states~\eqref{eq:theta-states} become $\ket{\phi_0} = \tfrac{1}{\sqrt{2}}(\ket{1}+\ket{2})$ and $\ket{\phi_1} = \tfrac{1}{\sqrt{2}}(\ket{0}+\ket{2})$, with $U_{0,1} = \diag(-1,i,-i)$ and $U_{1,1} = \diag(i,-1,-i)$. Since $\ket{\phi_t}$ has no component on $\ket{t}$, the reflections become diagonal: $\mathrm{span}\{\ket{\phi_0},U_{0,1}\ket{\phi_0}\} = \mathrm{span}\{\ket{1},\ket{2}\}$, so $W_{0,1} = \diag(-1,1,1)$ and, analogously, $W_{1,1} = \diag(1,-1,1)$.

The missing amplitudes play the same role here as in the CKS states of Protocol~\ref{prot:cks-rabin}. On erasure, averaging over the random sign on $\ket{t}$ removes the relative phase between $\ket{t}$ and $\ket{2}$ that carries $x$. On receipt, $\ket{\phi_t}$ has zero amplitude on $\ket{t}$, so the relative phase Bob uses to decode $x$ survives. For $0\leq\theta<\pi/2$, both preparations have nonzero amplitude on all three basis states. At fixed $t$, diagonal randomization independent of $a$ and $x$ acts on each pair of basis states in the same way in both branches, so suppressing every input-dependent coherence on erasure would also suppress it on receipt.

\begin{theorem}\label{thm:pi2-tightness}
At $\theta = \tfrac{\pi}{2}$, Protocol~\ref{prot:theta} is perfectly correct for $\RabinOT{1/2}{}$ and has the following two properties.
\begin{enumerate}[label=(\roman*)]
\item \label{item:pi2-eps-a} If Bob is purified, his virtually conditioned states for $C=0$ do not depend on Alice's input, i.e., $\rho_B^{0,0} = \rho_B^{1,0}$. The protocol fulfills Condition~\ref{con:secure-rabin-ot}~\ref{item:cond-security-alice} with $\deltaA = 0$.
\item \label{item:pi2-eps-b} For every purified Alice, $\dis\left(\rho_A^0,\rho_A^1\right) = \tfrac{1}{2}$.
\end{enumerate}
In particular, the conditional trace-distance bound of Theorem~\ref{thm:quantum-impossibility} is attained with equality within the purified class (Remark~\ref{rem:scope-tightness}), as in Theorem~\ref{thm:tightness}, but by a protocol in which the honest parties prepare no entangled states and hold no quantum memory while the qutrit is in transmission.
\end{theorem}
\begin{proof}
Correctness was shown above. Throughout, we treat $t=0$. The case $t=1$ follows by exchanging the roles of the basis states $\ket{0}$ and $\ket{1}$, which maps $\phi_0 \leftrightarrow \phi_1$, $U_{0,1} \leftrightarrow U_{1,1}$ and $W_{0,1} \leftrightarrow W_{1,1}$.

We first prove~\ref{item:pi2-eps-a}. A purified Bob prepares $\tfrac{1}{\sqrt{2}}\sum_{a}\ket{a}_R\kron\ket{\phi_a}$, keeps the qubit $R$ and sends the qutrit. His virtual receipt projectors act on $R$ relative to $t$ as in the proof of Theorem~\ref{thm:tightness}. Conditioned on $C=0$, the register $R$ collapses to $\ket{1}$ and the returned qutrit is in the state $W_{0,z}U_{0,x}\ket{\phi_1}$ with $\ket{\phi_1}$ supported on $\{\ket{0},\ket{2}\}$. Up to a global phase,
\begin{equation}\label{eq:pi2-hidden-states}
W_{0,z}U_{0,x}\ket{\phi_1} \doteq \frac{1}{\sqrt{2}}\left(\omega_{x,z}\ket{0} + \ket{2}\right)\,,\qquad \omega_{x,z} := (-1)^z(-i)^x\,.
\end{equation}
Averaging over Alice's uniform randomness $z$ eliminates the off-diagonal term, since $\mathbb{E}_z\left[\omega_{x,z}\right] = 0$ for both $x$, and we obtain $\rho_B^{x,0} = \vecstate{1}_R \kron \tfrac{1}{2}\left(\vecstate{0}+\vecstate{2}\right)$, independent of $x$. As in Theorem~\ref{thm:tightness}, keeping $t$ and replacing the final measurement by a Stinespring dilation does not introduce any dependence on $x$.

Next, we prove~\ref{item:pi2-eps-b}. A purified Alice holds an arbitrary input state $\ket{\Gamma}_{XE} = \sum_x \gamma_x\ket{x}_X\kron\ket{e_x}_E$, the purified randomness $\ket{\Phi^+}_{ZZ'}$, and samples $t$ classically. Fix $t = 0$ and condition on Bob's $a$.

If $a = 0$ ($C=1$): $W_{0,z}$ acts as the identity on the span of the two possible states $U_{0,x}\ket{\phi_0}$, so the registers $ZZ'$ remain in $\ket{\Phi^+}$, unentangled with the rest. Since $\ket{\phi_0}$ and $U_{0,1}\ket{\phi_0}$ are orthogonal, Bob's measurement acts on the register $X$ exactly as a measurement in the computational basis, and Alice's conditional state is
\begin{equation*}
\rho_A^1 = \Delta_X\left(\vecstate{\Gamma}\right)\kron\vecstate{\Phi^+}_{ZZ'}\,.
\end{equation*}

If $a = 1$ ($C=0$): by~\eqref{eq:pi2-hidden-states}, the joint state of Alice and the returned qutrit is $\sum_{x,z}\tfrac{\gamma_x}{\sqrt{2}}\ket{x}_X\ket{e_x}_E\ket{zz}_{ZZ'}\kron(-i)^x\tfrac{1}{\sqrt{2}}\left(\omega_{x,z}\ket{0}+\ket{2}\right)$. Tracing out the qutrit, the overlaps $\tfrac{1}{2}(1+\bar{\omega}_{x',z'}\omega_{x,z})$ split Alice's state into two orthogonal pure components: using $(-i)^x\omega_{x,z} = (-1)^{x+z}$,
\begin{equation}\label{eq:pi2-rho0}
\begin{aligned}
\rho_A^0 &= \frac{1}{2}\vecstate{\xi} + \frac{1}{2}\vecstate{\eta}\,,\\
\ket{\xi} &:= \left(P\,\ket{\Gamma}\right)\kron\ket{\Phi^+}\,,\quad
\ket{\eta} := \left(Z_X\ket{\Gamma}\right)\kron\ket{\Phi^-}\,,
\end{aligned}
\end{equation}
where $P := \diag(1,-i)$ acts on $X$, $Z_X := \diag(1,-1)$ acts on $X$, and $\ket{\Phi^-} := \tfrac{1}{\sqrt{2}}(\ket{00}-\ket{11})$. Moreover, $\Pr[C=0] = \tfrac{1}{2}$ independently of Alice's registers.

Since $\ket{\Phi^+} \perp \ket{\Phi^-}$, the trace norms of the two blocks of $\rho_A^0 - \rho_A^1$ add:
\begin{equation*}
\dis\left(\rho_A^0,\rho_A^1\right) = \frac{1}{2}\left(\norm{\Delta_X\left(\vecstate{\Gamma}\right)-\frac{P\vecstate{\Gamma}P^{\dagger}}{2}}_1 + \norm{\frac{Z_X\vecstate{\Gamma}Z_X}{2}}_1\right)\,.
\end{equation*}
The second term equals $\tfrac{1}{2}$. For the first, note that $P$ is diagonal in the computational basis of $X$, so $\Delta_X(\vecstate{\Gamma}) = \Delta_X(P\vecstate{\Gamma}P^{\dagger})$, and by the pinching inequality~\eqref{eq:pinching} the operator $\Delta_X(\vecstate{\Gamma}) - \tfrac{1}{2}P\vecstate{\Gamma}P^{\dagger}$ is positive semi-definite with trace $\tfrac{1}{2}$. Hence, $\dis(\rho_A^0,\rho_A^1) = \tfrac{1}{2}\left(\tfrac{1}{2}+\tfrac{1}{2}\right) = \tfrac{1}{2}$ for every input state $\ket{\Gamma}_{XE}$.
\qed
\end{proof}

\begin{remark}
The boundary protocol shares the conditional parameters $\deltaA=0$ and $\deltaB=\tfrac12$ of Protocol~\ref{prot:cks-rabin}, with the scope of Remark~\ref{rem:scope-tightness}. A fully purified receiver retains $R$ coherently. For $t=0$, use the orthonormal vectors $\ket{f_0}:=\ket1_R\ket0$, $\ket{f_1}:=\ket0_R\ket1$, and $\ket{f_2}:=\ket+_R\ket2$. His state before the final decoding isometries is $\tfrac12(-1)^{x+z}\ket{f_0}+\tfrac12 i^x\ket{f_1}+\tfrac1{\sqrt2}(-i)^x\ket{f_2}$. Averaging over $z$ removes the first vector's cross terms and leaves the input-dependent entry $(-1)^x/(2\sqrt2)$ between $f_1$ and $f_2$. The input trace distance is therefore $1/\sqrt2$ and his guessing probability is $\cos^2(\pi/8)$. The case $t=1$ is symmetric. On the sender's side, a malicious Alice receives $\ket{\phi_a}$ and has $\epsB=\sqrt3/4$ by~\eqref{eq:theta-epsB}, rather than $\tfrac14$ for the entangled CKS witness. The boundary protocol remains a simpler honest implementation of conditional tightness. The purified attack supplies an analytic lower bound on the malicious optimum characterized by Proposition~\ref{prop:theta-channel-discrimination}.
\end{remark}

\section{Malicious Guessing at Receipt Probability One Half}\label{app:malicious-guessing}

Write $p_R$ for malicious Bob's optimal probability of guessing honest Alice's uniform input $X$, and $p_S$ for malicious Alice's optimal probability of guessing honest Bob's output $C$. Thus the least admissible parameters in Definitions~\ref{def:sec-alice-ad-hoc} and~\ref{def:sec-bob-ad-hoc} are $\epsA=p_R-3/4$ and $\epsB=p_S-1/2$. Following~\cite{ABPSW25}, put $\gamma=\max\{2p_S,4p_R/3\}$.

Both guessing probabilities include every execution of the protocol. In the experiment defining $p_S$, honest Bob always outputs $C$, with $C=1$ for receipt and $C=0$ for erasure. When both parties are honest, perfect correctness (Definition~\ref{def:quantum-correctness}) guarantees that whenever Bob reports receipt, his output bit $Y$ equals Alice's input $X$. If Alice deviates, Bob may report receipt with an incorrect bit. Alice's guess $C=1$ then succeeds because she has correctly predicted Bob's receipt assertion, regardless of the value of $Y$. A rule that conditions the guessing probability on $C=1$ or on $Y=X$, or that introduces a separate abort outcome, would define a different experiment.

Theorem~\ref{thm:malicious-receipt-product} improves the bound $\gamma\geq\tfrac23(\sqrt7-1)$ of~\cite{ABPSW25}, which is derived from Kitaev's bound for strong coin flipping through a reduction. Corollary~\ref{cor:malicious-product} in Section~\ref{sec:separation} relates this product bound to the bounds of the main text.

We consider protocols with finitely many messages in the quantum protocol model of Section~\ref{sec:quantum-model}, with finite-dimensional spaces as fixed in Section~\ref{sec:preliminaries}, and no shared setup. The proof uses only the honest correctness conditions $\Pr[C=1]=1/2$ and $\Pr[C=1,Y\ne X]=0$. Perfect correctness at $p=1/2$ guarantees these conditions for each input separately. Classical communication may be implemented as in Section~\ref{sec:classical-communication}.

\paragraph{The strategy formalism.} We use the representation of interactive quantum strategies of Gutoski and Watrous~\cite{GW07}, which we summarize for readers unfamiliar with it. Fix the message spaces of a protocol with finitely many rounds. The complete behaviour of the party who receives the first message and sends the last one is a \emph{strategy}: a sequence of channels, each acting on the incoming message and a private memory and producing the outgoing message and the updated memory, optionally followed by a measurement of the final memory. A \emph{co-strategy} is the behaviour of the other party, who prepares the first message and measures last. Composing the channels of a strategy into a single map from all incoming to all outgoing messages and taking its Choi operator gives a positive semidefinite operator $Q$ on the tensor product of all message spaces. A co-strategy is represented in the same way up to a transpose. The operators arising from strategies are characterized by positivity and a chain of partial-trace constraints, one per round, which encode that a message sent in round $k$ cannot depend on messages received later~\cite[Theorem~6]{GW07}. The sets of strategies and of co-strategies are therefore compact and convex and cut out by linear constraints~\cite[Corollary~8]{GW07}; in particular, the maxima defining $p_R$ and $p_S$ are attained. A strategy that ends with a measurement is represented by a family of positive operators $\{Q_a\}$, one per outcome $a$, whose sum is the operator of the non-measuring strategy obtained by discarding the outcome. Conversely, every decomposition of a strategy into positive operators arises in this way. This converse is stated without proof in~\cite[Section~3]{GW07}; since the proof of Theorem~\ref{thm:malicious-receipt-product} relies on it, we include the short argument there. When a strategy $\{Q_a\}$ interacts with a co-strategy $\{R_b\}$, the outcome pair $(a,b)$ occurs with probability $\langle Q_a,R_b\rangle=\tr(Q_aR_b)$~\cite[Theorem~5]{GW07}, which is linear in each argument. These are all the facts about the formalism that we use. In a protocol, Bob's entire behaviour, including his final output $(C,Y)$, is a measuring strategy or a measuring co-strategy, depending on who sends first, and Alice's behaviour is the complementary object.

\paragraph{Proof idea.} The tool behind Theorem~\ref{thm:malicious-receipt-product} is the maximum-output-probability theorem~\cite[Theorem~9]{GW07}: for an outcome $a$ of a measuring strategy $\{Q_a\}$,
\begin{equation}\label{eq:gw-max-output}
 \max_{R}\,\langle Q_a,R\rangle=\min\{p\ge0:\ Q_a\preceq pQ\ \text{for some strategy }Q\}\;,
\end{equation}
where the maximum is over all co-strategies $R$. The inequality $\le$ is elementary: if $Q_a\preceq pQ$ then $\langle Q_a,R\rangle\le p\langle Q,R\rangle=p$, since a strategy interacting with a co-strategy produces some outcome with probability one. The content of the theorem is the converse, namely that a strategy $Q$ attaining the minimum exists. It is proved by convex duality. Since $Q_a\succeq0$, the maximum on the left is the support function of the set of operators dominated by a co-strategy, and the minimum on the right is the gauge function of the set of operators dominated by a strategy. The polar of the former set consists of the Hermitian operators dominated by a strategy~\cite[Lemma~12]{GW07}, and the support function of a closed convex set containing the origin equals the gauge function of its polar~\cite[Proposition~2]{GW07}. Equivalently, \eqref{eq:gw-max-output} is strong duality for the semidefinite program on the left. The same theorem yields Kitaev's bound for strong coin flipping in the presentation of~\cite[Section~5]{GW07}. Andersson et al.~\cite{ABPSW25} obtain their lower bound from Kitaev's bound through a reduction to coin flipping. We apply the theorem directly to the protocol instead. The event that honest Bob reports receipt is an outcome of his measuring strategy, represented by $D=R_0+R_1$. Let $s=\max_S\langle D,S\rangle$ be the maximum receipt probability over all sender strategies $S$. Alice can use a strategy attaining $s$ and always guess $C=1$. Her guess is then correct with probability $s$, so $p_S\ge s$. The theorem supplies a receiver strategy $T$ for a cheating Bob with $D\preceq sT$: the positive decomposition $\{R_0/s,R_1/s,T-D/s\}$ of $T$ is a measuring strategy. Against honest Alice it reports a correct bit with probability $1/(2s)$ and a wrong bit with probability zero, so $p_R\ge1/2+1/(4s)$. The single number $s$ bounds both cheating probabilities. Eliminating it gives the product bound.

\begin{theorem}\label{thm:malicious-receipt-product}
Let a perfectly correct protocol for $\RabinOT{1/2}{}$ with finitely many messages be given in the quantum protocol model of Section~\ref{sec:quantum-model}. Let $p_R$ and $p_S$ be the optimal guessing probabilities of a malicious receiver and a malicious sender, as defined above. Then $p_S(p_R-1/2)\ge 1/4$. This implies
$\gamma\ge(1+\sqrt7)/3\approx1.2153$.
\end{theorem}
\begin{proof}
Use the strategy representation of Gutoski and Watrous~\cite{GW07}. Let $R_y$ represent honest Bob's outcome $(C,Y)=(1,y)$, and put $D=R_0+R_1$. For a non-measuring sender strategy $S$ (a strategy or a co-strategy, depending on who sends first, with all her private outcomes summed), $\langle D,S\rangle=\tr(DS)$ is the probability of receipt. Put $s=\max_S\langle D,S\rangle$. The honest uniform mixture gives $s\ge1/2$. A sender attaining $s$ can always guess receipt, so $s\le p_S$.

By~\eqref{eq:gw-max-output}, some non-measuring receiver strategy $T$ satisfies $D\preceq sT$. Theorem~9 of~\cite{GW07} is stated for a measuring strategy against co-strategies. As remarked there, it holds likewise for a measuring co-strategy. So it applies with either party sending first. Since $D\preceq sT$, the three operators
\[
     R_0/s,\qquad R_1/s,\qquad T-D/s
\]
are positive and sum to $T$. As remarked in~\cite[Section~3]{GW07}, they are therefore the outcome operators of a single receiver strategy, namely of the strategy that implements $T$ and ends with a suitable measurement on its final private memory. We verify this as follows. Denote the three operators, in this order, by $T_a$ with $a\in\{1,2,3\}$. Fix an implementation of $T$ by isometries with final memory $Z$ as in~\cite[Section~3]{GW07}. The vector $\ket{\psi}:=\mathrm{vec}(B)$ of the composed isometry $B$ satisfies $\ptrs{Z}\vecstate{\psi}=T$, and following the same isometries by a measurement $\{P_a\}$ on $Z$ gives the measuring strategy with outcome operators $\ptrs{Z}\big((P_a\kron\id)\vecstate{\psi}\big)$. It therefore suffices to induce the decomposition $\{T_a\}$ by a measurement on the purifying system $Z$. Write $T=\sum_i\lambda_i\vecstate{w_i}$ with $\lambda_i>0$, so that $\ket{\psi}=\sum_i\sqrt{\lambda_i}\,\ket{z_i}\kron\ket{w_i}$ for orthonormal vectors $\ket{z_i}\in Z$. Let $T^{-1/2}$ denote the inverse square root on the support of $T$, and define $P_a$ on $\mathrm{span}\{\ket{z_i}\}$ by
\[
 \bra{z_j}P_a\ket{z_i}:=\bra{w_i}T^{-1/2}T_aT^{-1/2}\ket{w_j}\;,
\]
adding the projector onto the orthogonal complement of $\mathrm{span}\{\ket{z_i}\}$ to $P_3$. Each $P_a$ is the transpose of a positive operator and hence positive, and $\sum_aP_a=\id$ because $\sum_aT_a=T$. Since $T_a\preceq T$, the support of $T_a$ lies in the support of $T$, and a direct computation gives
\begin{align*}
 \ptrs{Z}\big((P_a\kron\id)\vecstate{\psi}\big)
 &=\sum_{i,j}\sqrt{\lambda_i\lambda_j}\,\bra{z_j}P_a\ket{z_i}\,\ket{w_i}\bra{w_j}\\
 &=\sum_{i,j}\bra{w_i}T_a\ket{w_j}\,\ket{w_i}\bra{w_j}=T_a\;.
\end{align*}

Against honest Alice with input $x$, the outcome $1-x$ still has probability zero, since its original probability is scaled by $1/s$. Averaged over $x$, the first two outcomes have total probability $1/(2s)$. Bob outputs their label and guesses a uniformly random bit on the third outcome. This gives $p_R\ge 1/2+1/(4s)$ in an unconditional run of the new strategy. The product bound follows. Substituting $p_S\le\gamma/2$ and $p_R\le3\gamma/4$ gives $3\gamma^2-2\gamma-2\ge0$.
\qed
\end{proof}

\paragraph{Example: two messages.} Suppose Bob sends a probe on $A$, possibly entangled with his memory, and Alice returns $B$. In the input-first convention the Choi matrix $J$ of a sender channel satisfies $\ptr{B}J=\id_A$. The receipt tester $D$ then gives the primal and dual expressions
\[
 s=\max_{J\succeq0,\ \ptr{B}J=\id_A}\tr(DJ)
  =\min_{H=H^\dagger,\ H\kron\id_B\succeq D}\tr H .
\]
Both programs are strictly feasible. A minimizing $H$ is positive semidefinite, since $\ptr{B}(H\kron\id_B)\succeq\ptr{B}D\succeq0$, and has trace $s$. Bob can prepare a probe whose transmitted marginal is $(H/s)^{\mathsf T}$, purified on his memory, and use a tester whose effects sum to $(H/s)\kron\id_B$~\cite[Theorem~1]{Ziman08}. This is the normalization $T$ above. It allows the new probe to differ from the honest one.

\end{appendix}
\newpage
\end{document}